\documentclass[aps,prl,reprint,groupedaddress,nofootinbib,nobibnotes,floatfix,raggedbottom]{revtex4-2}
\usepackage[T1]{fontenc}
\usepackage{lmodern}
\usepackage{amsmath,amssymb,graphicx,tikz}
\usetikzlibrary{arrows.meta,calc}
\usepackage[colorlinks=true,linkcolor=blue!50!black,citecolor=blue!50!black,urlcolor=blue!50!black]{hyperref}
\hypersetup{pdftitle={Multi-Copy Inversion of an Unknown Qubit Unitary},pdfauthor={Yu-Ao Chen}}
\newcommand{\SU}{\mathrm{SU}(2)}
\newcommand{\ii}{\mathrm{i}}
\newcommand{\ket}[1]{\lvert #1\rangle}

\newcommand{\npq}{n_{\mathcal P}}
\newcommand{\nfq}{n_{\mathcal F}}
\newcommand{\head}[2]{\par\smallskip\pdfbookmark[1]{#1}{#2}\noindent\emph{#1.---}\ignorespaces}
\definecolor{spinblue}{RGB}{34,62,114}
\definecolor{spinred}{RGB}{148,54,19}
\hypersetup{linkcolor=black,citecolor=black,urlcolor=black}
\newcommand{\mg}{\mathfrak{g}}
\newcommand{\mh}{\mathfrak{h}}
\newcommand{\mainspacing}{%
  \setlength{\abovedisplayskip}{6pt plus 1.5pt minus 1.5pt}%
  \setlength{\belowdisplayskip}{6pt plus 1.5pt minus 1.5pt}%
  \setlength{\abovedisplayshortskip}{3pt plus 1pt minus 1pt}%
  \setlength{\belowdisplayshortskip}{5pt plus 1pt minus 1pt}%
  \setlength{\jot}{3pt}%
  \setlength{\textfloatsep}{13pt plus 2pt minus 3pt}%
  \setlength{\intextsep}{11pt plus 2pt minus 2pt}%
}

\begin{document}
\title{Multi-Copy Inversion of an Unknown Qubit Unitary}
\author{Yu-Ao Chen}
\email{chenyuao@buaa.edu.cn}
\affiliation{School of Software, Beihang University}
\date{December 23, 2026}
\begin{abstract}
Given only forward access to an unknown qubit unitary \(U\in\mathrm{SU}(2)\), we study the exact and deterministic implementation of \((U^\dagger)^{\otimes n}\).
We prove that for circuits in fixed causal order with all \(n\) inputs available together, the minimum worst-case number of forward queries is \(n+\ln n+\Theta((\ln n)^{1/3})\).
The optimal query cost per copy thus tends to one, compared with three when each output must be delivered before the next input arrives under a fixed query schedule.
On the fully symmetric subspace, any exact inversion circuit can be made covariant without additional queries, and the state between queries is then a superposition of partial inversions.
Building on this structure, we design a recursive algorithm in which a quantum walk allows these components to interfere.
We control this interference by explicitly constructing the weight distribution at each step and deriving the relative phases that realize it.
Conversely, we bound the mean progress of each query in an arbitrary covariant realization.
Treating the queries separately yields the logarithmic overhead, while requiring consecutive queries to share the same intermediate weight distribution forces the additional cube-root term.
\end{abstract}
\maketitle
\mainspacing
\raggedbottom
\pdfbookmark[1]{Introduction}{introduction}
Suppose an experiment requires \(U^\dagger\), but we have
only forward access to the unknown unitary \(U\). With enough
quantum memory, we can group the corresponding inverse gates
across \(n\) independent runs into a single layer
\((U^\dagger)^{\otimes n}\) and implement them jointly.

Even for a single inverse gate, the query cost depends on
whether we can process the output of one query before making the next.
The quantum comb framework of Chiribella et al.~\cite{Comb,Network}
describes such circuits with memory.
Quintino et al.~\cite{Q1,Q2} gave heralded protocols for exact
inversion in arbitrary dimension and showed that no finite number
of parallel queries can guarantee success. For deterministic inversion
at fixed dimension, Quintino and Ebler~\cite{QE} subsequently
established an exponential advantage of adaptive over parallel queries
in reducing the average infidelity.
By interleaving four queries with known gates,
Yoshida et al.~\cite{YSM} gave the first exact deterministic
inversion of an unknown qubit unitary, with an optional
fifth query to reset the ancillas. Mo et al.~\cite{Mo}
halved the ancilla count from six to three in both versions.

In earlier joint work~\cite{QURA}, we introduced
duality-based amplitude amplification to achieve the first
exact deterministic inversion in arbitrary dimension \(d\)
using \(O(d^2)\) queries. Odake et al.~\cite{Odake} proved
a lower bound of \(d^2\), establishing the optimal scaling in \(d\)
and the optimality of the four-query protocol~\cite{YSM} for qubits.
K.~Chen et al.~\cite{CYZ} showed that the quadratic dependence
persists even at small constant diamond-norm error.

We fix \(d=2\) to isolate the effect of batch size.
Repeating the four-query circuit of Yoshida et al.~\cite{YSM}
costs \(4n\) queries. Its first query, however, prepares a
catalyst that the other three queries return intact after
applying \(U^\dagger\). Reusing this catalyst reduces
the total to \(3n+1\) queries~\cite{Odake}.

This cost is optimal if each round has a preset number of query slots and
must deliver its output before the next input arrives.
The first round requires at least four queries~\cite{Odake}.
For each subsequent round, fixing the earlier inputs
turns the retained memory into a program prepared
with finitely many forward queries, independently of the
new input. In our work on catalytic
transposition~\cite{SU3}, we extended the differential method
of Odake et al.~\cite{Odake} to prove that inversion requires
at least \(d^2-1\) further queries even if the program may be consumed.
Each subsequent round therefore costs at least three queries,
giving a total of at least \(4+3(n-1)=3n+1\).

The same processing lower bound rules out exact deterministic
inversion when all queries must precede the arrival of the inputs.
Under this restriction, Bisio et al.~\cite{Bisio} maximized the
average channel fidelity for multi-copy inversion.
In our opening example, by contrast,
all \(n\) inputs are available from the first query.
How many of the \(3n+1\) queries can we save by processing
them jointly?

\begingroup\interlinepenalty=10000
\head{Main result}{model}
We consider finite quantum circuits in fixed causal order
that access \(U\) only through uncontrolled forward calls.
The initial ancilla state and all nonquery
operations are independent of \(U\). We count the maximum number of
queries over all computation branches.\par
\endgroup

\par\smallskip\noindent\textbf{Theorem.}
For \(n\ge1\), consider circuits that implement the channel of
\((U^\dagger)^{\otimes n}\) exactly and deterministically for
every \(U\in\SU\). Let \(Q(n)\) be the minimum number of forward
queries among such circuits. Then, as \(n\to\infty\),
\begin{align}
 Q(n)&\le n+\ln n+(9\pi^2\ln n)^{1/3}+O(\ln\ln n),\label{eq:upper}\\
 Q(n)&\ge n+\ln n+\tfrac13(\ln n)^{1/3}-\tfrac32\ln\ln n-O(1).\label{eq:lower}
\end{align}

\begingroup\clubpenalty=10000
With all inputs available together, the optimal cost per
copy \(Q(n)/n\) tends to one, compared with three under
the sequential delivery conditions above.\par
\endgroup

To illustrate this saving, consider a single-qubit version
of the protocol of Hu et al.~\cite{Hu}. In each run,
we apply \(U^\dagger ZU\) to one half of a Bell pair
and measure the pair in the Bell basis to sample the squared Pauli coefficients
of \(U^\dagger ZU\). Across \(n\) runs, we group the inverse gates
following \(Z\) into a single layer while leaving all other operations
unchanged. This reproduces the exact joint distribution with
\(n+Q(n)\) forward queries, or \(2+o(1)\) per run,
approaching the original cost of one forward and one inverse call.

\head{Symmetry and covariance}{covariance}
To understand the two overhead terms in Eqs.~\eqref{eq:upper} and~\eqref{eq:lower},
we examine how much progress a single query can make toward
inversion and how closely a circuit can sustain this progress over
many queries. To quantify progress,
we first exploit the fact that \((U^\dagger)^{\otimes n}\)
commutes with every permutation of the input qubits.
Write \(V_a\) for the \((a+1)\)-dimensional symmetric subspace of
\(a\) qubits and \(D_a(U)\) for the restriction of \(U^{\otimes a}\)
to \(V_a\). Thus \(V_a\) carries spin \(a/2\), and Schur--Weyl
duality gives
\begin{equation}\label{eq:schur-main}
 (U^{\dagger})^{\otimes n}\cong\bigoplus_{a=n,n-2,\ldots}
 D_a(U^{\dagger})\otimes I_{\mathcal M_a},
\end{equation}
where \(\mathcal M_a\) is the multiplicity space of spin
\(a/2\) and the sum ends at \(0\) or \(1\) according to the parity
of \(n\). Since every circuit must implement
\(D_n(U^\dagger)\), a lower bound on \(V_n\) applies to the
full problem. For the upper bound, all the smaller spins
already occur on \(n-2\) qubits, so they can share a
recursive inversion while the multiplicity registers bypass it.

A second symmetry lets us track partial inversions on \(V_n\).
Inversion exchanges the roles of the input and output bases,
\((\mg^\dagger U\mh)^\dagger=\mh^\dagger U^\dagger\mg\)
for group elements \(\mg,\mh\in\SU\). We put the queries in fixed slots,
routing unused calls to fresh ancillas. Following earlier work
on covariant networks~\cite{Cov,Clone} and inversion~\cite{QE,YSM},
we average the comb over these basis changes, using the same
pair in every slot and compensating at the input and output
of the inverse gate.
The average is invariant and still exact, so the realization
theorem of Grinko et al.~\cite{GYMO} gives a covariant circuit
at the same cost (Appendix~A.1).

In this realization, the registers at the cut after
\(c\) queries
decompose into copies of \(V_L\otimes V_R\), with \(\mg\)
acting on the left and \(\mh\) on the right.
We group all copies with the same labels into a \emph{node}
\((L,R)\). For a fixed copy within this node, let
\(W(U)\colon V_n\to V_L\otimes V_R\) denote the map from the
symmetric input sector to that copy at the cut.

Following the channel reconstruction argument given by Quintino and
Ebler~\cite{QE} and its coherent formulation for transposition~\cite{SU3},
we determine \(W(U)\) from its value at the identity. The covariance
of the circuit gives (Appendix~A.2)
\[
 W(U)D_n(\mg)=\bigl(D_L(\mg)\otimes D_R(\mh)\bigr)
 W(\mg^\dagger U\mh).
\]
Setting \(U=I\) and \(\mh=\mg\) leaves every query unchanged
and yields
\begin{equation}\label{eq:diagonal-main}
 W(I)D_n(\mg)=\big(D_L(\mg)\otimes D_R(\mg))W(I).
\end{equation}
Thus \(W(I)\) \emph{intertwines} the rotations,
meaning that rotating the input before \(W(I)\) is equivalent
to rotating both factors afterwards.
By the Clebsch--Gordan rule, \(V_L\otimes V_R\) contains exactly one
copy of \(V_n\) when \(|L-R|\le n\le L+R\) and \(L+R-n\) is even,
and none otherwise. Thus for each legal pair we have
\(W(I)=\alpha A_n^{L,R}\), with a complex amplitude
\(\alpha\) and a fixed isometric embedding
\(A_n^{L,R}\colon V_n\to V_L\otimes V_R\).

For general \(U\), setting \(\mg=I\) and \(\mh=U^\dagger\)
instead reduces the query argument to \(UU^\dagger=I\),
leaving all dependence on \(U\) in the right factor. Thus
\begin{equation}\label{eq:node-main}
 \medmuskip=2mu \thickmuskip=3mu
 W(U)=(I\otimes D_R(U^\dagger))W(I) =\alpha(I\otimes D_R(U^{\dagger}))A_n^{L,R}.
\end{equation}
We use this substitution only to analyze the circuit,
whose queries all run forward.

Each copy within a node has its own amplitude \(\alpha\) in
Eq.~\eqref{eq:node-main}. Summing the squared moduli of these amplitudes gives the
\emph{weight} of the node at cut \(c\),
\[
 w_c(L,R)=\sum_{\text{copies}}|\alpha|^2,\qquad
 \sum_{L,R}w_c(L,R)=1.
\]
These weights are independent of the input and \(U\), and
their normalization follows from the orthogonality of the
copies and the fact that the circuit up to the cut is an isometry.

Equation~\eqref{eq:node-main} describes a \emph{partial
inversion} of the encoded input, with \(D_R(U^\dagger)\) acting
on the right factor and the left factor unchanged.
When \(L+R=n\), the embedding \(A_n^{L,R}\) simply splits
the symmetric input into two groups, so \(R\) qubits
have already been inverted and \(L\) remain. Even when \(L+R>n\),
inverting the left factor completes the inversion on \(V_n\).
Indeed, combining Eqs.~\eqref{eq:diagonal-main}
and~\eqref{eq:node-main} with \(\mg=U^\dagger\) gives
\begin{equation}\label{eq:exit}
 \big(D_L(U^\dagger)\otimes I\big)W(U)=W(I)D_n(U^\dagger).
\end{equation}
Thus, completing the inversion on the left factor yields
the same \(D_n(U^\dagger)\) before every embedding, allowing
us to recover the desired output by undoing the known encoding.

\head{Recursive algorithm}{algorithm}
Equations~\eqref{eq:node-main} and~\eqref{eq:exit} suggest
using two small recursive inversions, one on the right factor at
the entrance and the other on the left factor at the exit.
Since \(L+R\ge n\), no single node can make both inversions
small. We therefore introduce a quantum walk between the two
recursive calls. Starting from a superposition of nodes with small
\(R\), the walk transfers the weight to nodes with small \(L\).

On \(V_n\), we choose entrance and exit sizes
\(\npq,\,\nfq\) of the same parity
with \(0<\npq<\nfq\le2\npq<n\).
To construct the entrance encoding, we choose a normalized
superposition of the embeddings \(A_n^{L,R}\)
into orthogonal node spaces with \(R=\npq,\npq-2,\ldots\).
Starting from \((n-\npq,\npq)\), an ideal walk
decreasing \(L\) by one per query would reach
\(L=\npq\) in \(n-2\npq\) queries.
Our walk uses the same query budget but
allows the exit labels \(L=\nfq,\nfq-2,\ldots\),
leaving at most \(\nfq\) qubits for the final inversion.

\begingroup\interlinepenalty=10000
To preserve coherence across spin sectors, we use
\emph{clean} circuits \(C_a\) that restore their ancillas
as in~\cite{GST}, with the additional requirement that the
phase factor be one,
\begin{equation}\label{eq:clean}
 C_a(U)(I\otimes\ket{0})=(U^\dagger)^{\otimes a}\otimes\ket{0}
 \qquad(U\in\SU),
\end{equation}
where \(\ket{0}\) is the initial ancilla state.\endgroup{}
Let \(a+\delta_a\) be the fixed number of forward queries in
\(C_a\), so that \(Q(a){}-a\le\delta_a\) for \(a\ge1\).
Replacing \(U\) by \(-U\) in Eq.~\eqref{eq:clean} gives
\((-1)^{a+\delta_a}=(-1)^a\), so the overhead \(\delta_a\) is
necessarily even. For the base cases, we take
\(\delta_0=0\) and, for small \(a>0\), add a reset query
and a fixed phase correction to the catalytic protocol~\cite{YSM},
giving \(3a+2\) queries and hence \(\delta_a=2a+2\) (Appendix~C.2).

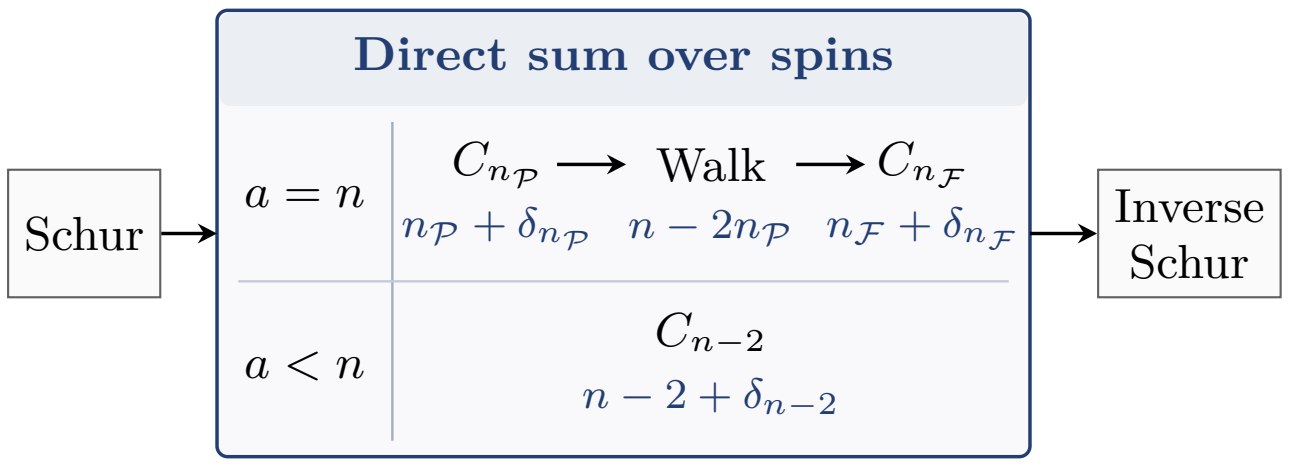
\begin{figure}[!htb]
\centering
\begin{tikzpicture}[x=1pt,y=1pt,font=\small,
  flow/.style={line width=.65pt,-{Stealth[length=3.6pt,width=3.7pt]}},
  basis/.style={draw=black!62,fill=black!2,minimum height=24pt,inner sep=3pt,align=center},
  cost/.style={font=\footnotesize,text=spinblue,inner sep=0pt}]
\node[basis] (schur) at (17,0) {Schur};
\node[basis] (inv) at (225,0) {Inverse\\Schur};
\draw[draw=spinblue,line width=.65pt,rounded corners=2pt,fill=spinblue!3]
  (42,-42) rectangle (195,42);
\fill[spinblue!9,rounded corners=2pt] (42.5,24) rectangle (194.5,41.5);
\node[text=spinblue,font=\small\bfseries] at (118.5,33) {Direct sum over spins};
\node at (58.5,7) {\(a=n\)};
\node at (58.5,-25) {\(a<n\)};
\draw[spinblue!42,line width=.45pt] (75,21)--(75,-39);
\draw[spinblue!27,line width=.45pt] (46,-9)--(191,-9);
\node at (95,13) {\(C_{\npq}\)};
\node at (135,13) {Walk};
\node at (175,13) {\(C_{\nfq}\)};
\draw[flow] (106,13)--(119,13);
\draw[flow] (151,13)--(164,13);
\node[cost] at (95,1) {\(\npq+\delta_{\npq}\)};
\node[cost] at (135,1) {\(n-2\npq\)};
\node[cost] at (175,1) {\(\nfq+\delta_{\nfq}\)};
\node at (135,-19) {\(C_{n-2}\)};
\node[cost] at (135,-31) {\(n-2+\delta_{n-2}\)};
\draw[flow] (schur.east)--(42,0);
\draw[flow] (195,0)--(inv.west);
\end{tikzpicture}
\caption{The circuit applies \(D_a(U^\dagger)\) to each
\(V_a\) and leaves \(\mathcal M_a\) unchanged.
The two branches share the same query slots, and the numbers below
the operations count forward calls to \(U\).
The known entrance encoding before \(C_{\npq}\) and exit
decoding after \(C_{\nfq}\) are omitted.}
\label{fig:full}
\end{figure}

For larger \(n\), the Schur transform~\cite{BCH}
routes \(V_n\) to one branch and all lower spins
to the other (Fig.~\ref{fig:full}).
To combine the two branches coherently, we exploit the
invariance of the singlet \((\ket{01}-\ket{10})/\sqrt2\)
under \(U\otimes U\). Since all lower-spin labels \(a\)
have the same parity as \(n-2\), padding with singlets allows
these sectors to share \(C_{n-2}\).
With singlet padding at both ends of the walk,
\(C_{\npq}\) inverts the right factors at the entrance
and \(C_{\nfq}\) inverts the left factors at the exit.
By Eq.~\eqref{eq:exit}, the exit circuit
completes the inversion on every occupied node, after
which we undo the known exit encoding (Appendix~C.1).

The same invariance lets us match the query counts of the
two branches. As the overheads are even and
\(\npq\equiv\nfq\pmod2\), both counts have parity \(n\).
We can therefore fill each pair of spare slots by querying
both halves of a singlet and undoing its preparation.
The spin label then controls which qubit enters the common
query port at each step, while \(U\) is applied unconditionally.
After the inverse Schur transform, the resulting clean circuit
uses the larger of the two query counts. Subtracting \(n\)
gives its overhead (Appendix~C.2)
\begin{equation}\label{eq:cost}
 \delta_n=\max\{\delta_{n-2}-2,\,
 \nfq-\npq+\delta_{\npq}+\delta_{\nfq}\}.
\end{equation}
The second entry is the overhead of the \(V_n\) branch
before padding, comprising the allowed lag \(\nfq-\npq\)
and the overheads of the two recursive
inversions.

\head{Two-row quantum walk}{walk}
To understand how a forward query advances the inversion,
we separate the query qubit \(V_1\) from the memory.
While \((L,R)\) labels a node of the combined system,
we use \((l,r)\) to label a \emph{memory block} \(V_l\otimes V_r\).
The query qubit couples to the right factor before the query
and to the left factor afterwards. By the Clebsch--Gordan
rule, the node labels therefore satisfy
\[
 \begin{aligned}
 L&=l,      & R&=r\pm1 &&\text{before the query},\\
 L&=l\pm1,  & R&=r      &&\text{after the query}.
 \end{aligned}
\]
Our walk uses blocks with \(l+r=n+1\) and \(l,r\ge1\),
so the minus and plus signs correspond to the low row
\(L+R=n\) and the high row \(L+R=n+2\), respectively
[Fig.~\ref{fig:walk}(a)].

On the low row, both \(R\) and \(n-L\) count the qubits
already inverted. We use their average \((n+R-L)/2\)
as the \emph{progress} of a node on either row, giving \(R\)
on the low row and \(R-1\) on the high row.

To pass from the two inputs of a block to its two outputs,
we use the Clebsch--Gordan transform, which takes
\(D_{r-1}(U^\dagger)\oplus D_{r+1}(U^\dagger)\)
to \(U^\dagger\otimes D_r(U^\dagger)\).
A single forward query shared across all blocks cancels
the exposed \(U^\dagger\), after which we recouple the
query qubit to \(V_l\). Using one copy of each memory block,
we denote the input and output amplitudes by
\(\alpha_{L,R}\) and \(\alpha'_{L,R}\), respectively.
With the phase convention of Appendix~A.3, recoupling gives
\begin{equation}\label{eq:mix}
 \begin{pmatrix}\alpha'_{l-1,r}\\ \alpha'_{l+1,r}\end{pmatrix}={}
 \begin{pmatrix}
 \sqrt{1-\beta}&-\sqrt{\beta}\\
 \sqrt{\beta}&\sqrt{1-\beta}
 \end{pmatrix}
 \begin{pmatrix}\alpha_{l,r-1}\\ \alpha_{l,r+1}\end{pmatrix},
\end{equation}
where \(\beta=\frac{n+2}{(l+1)(r+1)}\).
When only the low input is occupied, a fraction \(1-\beta\)
of its weight advances from \(r-1\) to \(r\) on the low row,
while the remaining fraction \(\beta\) moves to the high row
without advancing.
With both inputs occupied, we can control this splitting
by adjusting their relative phase.
This gives a scattering quantum walk~\cite{FH} with fixed mixing
angles and adjustable relative phases.

Within the walk, we reset the query count \(c\) to zero
at the entrance. In the ten-qubit example
of Fig.~\ref{fig:walk}(b), the occupied nodes
form a train of alternating low and high cars, each carrying
\(165w_c(L,R)\) units of weight, with the scale chosen
to make all entries integers (Appendix~E). As each query redistributes
the load, a new car appears at the front while destructive
interference empties the rear, advancing both ends by
one position.

In the first step, the rear block sends all
\(15+18=33\) units to \((9,1)\). To empty the rear
again, the inputs to block \((9,2)\) must have opposite
phases and a high-to-low weight ratio of
\(\beta/(1-\beta)=2/3\) [Eq.~\eqref{eq:mix}]. The first step
must therefore also place \(33\cdot2/3=22\) units at \((9,3)\).

\begingroup\clubpenalty=10000
Since \((9,3)\) is the high output of block
\((8,3)\), where \(\beta=1/3\), the relative
phase \(\theta\) between its inputs must satisfy
\begin{equation}\label{eq:cancel}
 22=\left|\sqrt{\frac{18}{3}}+
 e^{\ii\theta}\sqrt{\frac{2\cdot16}{3}}\right|^2
 =\frac{50}{3}+16\cos\theta.
\end{equation}
\begingroup\interlinepenalty=10000
Choosing \(\theta=\arccos(1/3)\) gives the required
\(22\) units at \((9,3)\). Before the second query, we apply
a known phase shift at this node so that its amplitude is
opposite in phase to that at \((9,1)\). The second query then
sends all \(55\) units
to \((8,2)\) (Appendix~E).\par\endgroup
\endgroup

\par\medskip\noindent
\begin{minipage}{\columnwidth}
\makeatletter\def\@captype{figure}\makeatother
\centering
\begingroup
\parindent=0pt
\definecolor{tailInk}{RGB}{7,104,94}
\definecolor{walkBlue}{RGB}{31,83,155}
\definecolor{walkOrange}{RGB}{184,81,18}
\definecolor{walkSteel}{RGB}{98,106,118}
\definecolor{walkInk}{RGB}{31,38,47}
\tikzset{walkArrow/.style={-{Stealth[length=3.25pt,width=3.1pt]},
  line width=.63pt, line join=round, line cap=round},
  walkBreak/.style={preaction={draw=white,line width=2.35pt,-}},
  walkDash/.style={dash pattern=on 1.65pt off 1.45pt},
  walkRail/.style={draw=walkSteel!85,line width=.44pt}}
\def\walkDot{\fill[walkBlue] (0,0) circle[radius=1.29pt];}
\def\walkDiamond{\fill[walkOrange] (0,1.56)--(1.72,0)--(0,-1.56)--(-1.72,0)--cycle;}
\def\walkCar#1#2#3#4#5#6{%
  \begin{scope}
  \ifnum#2=1 \colorlet{bodyInk}{walkOrange}\else\colorlet{bodyInk}{walkBlue}\fi
  \ifnum#4=1 \colorlet{glass}{bodyInk!14}\def\pen{.76pt}\else
    \colorlet{glass}{bodyInk!5}\def\pen{.52pt}\fi
  \foreach \s in {-1,1}{
    \fill[walkSteel] ({.61*#1*\s},-9.1) circle[radius=1.46pt];
    \fill[white] ({.61*#1*\s},-9.1) circle[radius=.54pt];
  }
  \path[draw=bodyInk,fill=glass,line width=\pen]
    (-#1,-7.75)--(-#1,5.7) .. controls (-#1,7.1) and ({-#1+.6},7.75) .. ({-#1+2.1},7.75)
    \ifnum#3=1
      --(1.75,7.75) .. controls (10,7.75) and (#1,2.9) .. (#1,-4.6)
    \else
      --({#1-2.1},7.75) .. controls ({#1-.6},7.75) and (#1,7.1) .. (#1,5.7)
    \fi
    --(#1,-7.75)--cycle;
  \ifnum#3=1
    \fill[bodyInk] (4.1,6.1) .. controls (7.8,5.9) and (10.5,3.8) .. (11.2,1.4)
      --(6.5,1.4)--cycle;
  \fi
  \draw[bodyInk,line width=.96pt,line cap=butt] ({-#1+.3},-6.1)--({#1-.3},-6.1);
  \begin{scope}[shift={(0,5.25)}]
    \ifnum#2=1 \walkDiamond\else\walkDot\fi
  \end{scope}
  \node at (0,-1.2) {#5};
  \ifnum#4=1 \def\tagFill{tailInk!9}\else\def\tagFill{white}\fi
  \node[fill=\tagFill,inner xsep=.7pt,inner ysep=.5pt] at (0,13.25) {#6};
  \end{scope}%
}
\def\walkBracket#1#2#3#4#5{%
  \draw[walkInk!85,line width=.53pt] (#1,{#3+#4})--(#1,#3)--(#2,#3)--(#2,{#3+#4});
  \node[fill=white,inner xsep=3pt] at ({(#1+#2)/2},#3) {\(#5\)};
}
\noindent\makebox[\linewidth][c]{%
\begin{tikzpicture}[x=1pt,y=1pt,font=\footnotesize,
  every node/.style={inner sep=0pt},line join=round,line cap=round]
\path[use as bounding box] (0,0) rectangle (244,-347);
\node[anchor=west,font=\small\bfseries] at (0,-5) {(a) One query on adjacent blocks, \(l+r=n+1\)};
\node[anchor=west] at (0,-20) {Progress};
\foreach \col/\tick in {0/{r-1},1/{r},2/{r+1},3/{r+2}}{
  \node at ({58.5+52.5*\col},-20) {\(\tick\)};
}
\draw[walkSteel!40,line width=.36pt] (33,-26)--(242,-26);
\walkBracket{37}{132.5}{-34}{-3}{L=l}
\walkBracket{142}{237.5}{-34}{-3}{L=l-2}
\node[anchor=west] at (0,-58) {Input};
\node[anchor=west] at (0,-109) {Output};
\foreach \Y in {-58,-109}{
  \draw[walkRail] (35,{\Y-10.62})--(239.5,{\Y-10.62});
  \draw[walkSteel!85,line width=.75pt] (58.5,{\Y-6})--(216,{\Y-6});
}
\def\paircoord#1{\ifnum\i=1 \((#1)\)\else\((#1)\)\fi}
\foreach \i/\lowin/\highin/\highout/\lowout in {
  0/{l,r{-}1}/{l,r{+}1}/{l{+}1,r}/{l{-}1,r},
  1/{l{-}2,r{+}1}/{l{-}2,r{+}3}/{l{-}1,r{+}2}/{l{-}3,r{+}2}}{
  \begin{scope}[shift={({58.5+105*\i},-58)}]
  \walkCar{22.75}{0}{0}{0}{Low}{\paircoord{\lowin}}
  \begin{scope}[shift={(52.5,0)}]
    \walkCar{22.75}{1}{0}{0}{High}{\paircoord{\highin}}
  \end{scope}
  \begin{scope}[shift={(0,-51)}]
    \walkCar{22.75}{1}{0}{0}{High}{\paircoord{\highout}}
  \end{scope}
  \begin{scope}[shift={(52.5,-51)}]
    \walkCar{22.75}{0}{0}{0}{Low}{\paircoord{\lowout}}
  \end{scope}
  \draw[walkArrow,walkOrange] (-5,-13)--(-5,-31.5);
  \draw[walkArrow,walkBlue] (57.5,-13)--(57.5,-31.5);
  \draw[walkArrow,walkOrange] (47.5,-13)
    .. controls (47.5,-19.44) and (5,-25.06) .. (5,-31.5);
  \draw[walkArrow,walkBlue,walkBreak] (5,-13)
    .. controls (5,-19.44) and (47.5,-25.06) .. (47.5,-31.5);
  \end{scope}
}
\node[anchor=west] at (0,-128.5) {Next query};
\walkBracket{89.5}{185}{-128.5}{3.2}{L=l-1}
\begin{scope}[shift={(0,-142)}]
  \node[anchor=west,font=\small\bfseries] at (0,-5)
  {(b) Two steps for \(n=10\), \(n_{\mathcal P}=4\), \(n_{\mathcal F}=8\)};
\node[anchor=west] at (0,-22) {Progress};
\def\pitch{27.5}
\def\xstart{37}
\def\ystart{-52}
\def\gap{61}
\foreach \p in {0,...,6}{
  \node at ({\xstart+\pitch*\p},-22) {\(\p\)};
  \draw[walkSteel!37,line width=.35pt,dash pattern=on .65pt off 2.05pt]
    ({\xstart+\pitch*\p},-29)--({\xstart+\pitch*\p},-188);
}
\draw[walkSteel!55,line width=.38pt] (0,-29)--(244,-29);
\draw[walkSteel!55,line width=.38pt] (217,-16)--(217,-188);
\node[text=tailInk,font=\footnotesize\bfseries] at (231,-22) {Tail};
\foreach \c/\weights/\total in {0/{15,18,18,16,98}/33,1/{33,22,12,28,70}/55,2/{55,12,28,20,50}/67}{
  \node[anchor=west,fill=white] at (0,{\ystart-\gap*\c}) {\(c=\c\)};
  \node[text=tailInk,font=\normalsize\bfseries] at (231,{\ystart-\gap*\c}) {\total};
  \begin{scope}[shift={({\xstart+\pitch*\c},{\ystart-\gap*\c})}]
    \fill[tailInk!9,rounded corners=1.8pt] (-13.65,-13.7) rectangle (41.15,18.6);
    \draw[walkRail] (-13.3,-10.62)--(123.3,-10.62);
    \draw[walkSteel,line width=.75pt] (0,-6)--(110,-6);
    \foreach \weight [count=\j from 0] in \weights {
      \begin{scope}[shift={({\pitch*\j},0)}]
        \pgfmathtruncatemacro{\upperrow}{mod(\j,2)}
        \pgfmathtruncatemacro{\leftlabel}{10-\c-\j+\upperrow}
        \pgfmathtruncatemacro{\rightlabel}{\c+\j+\upperrow}
        \def\isloco{0}\ifnum\j=4 \def\isloco{1}\fi
        \def\strong{0}\ifnum\j<2 \def\strong{1}\fi
        \walkCar{11.85}{\upperrow}{\isloco}{\strong}{\small\ifnum\strong=1 \bfseries\fi\weight}{\((\leftlabel,\rightlabel)\)}
      \end{scope}
    }
    \draw[tailInk,line width=.95pt] (-13.15,-10.7)--(-13.15,-13.2)--(40.65,-13.2)--(40.65,-10.7);
  \end{scope}
}
\foreach \step/\inc in {0/22,1/12}{
  \begin{scope}[shift={({\xstart+\pitch*\step},{\ystart-\gap*\step})}]
    \node[draw=walkSteel,walkDash,line width=.47pt,fill=white,circle,minimum size=11pt]
      at (0,-61) {\(0\)};
    \draw[walkArrow,walkSteel,walkDash] (-3.4,-16)--(-3.4,-53.1);
    \draw[walkArrow,walkSteel,walkDash] (24.1,-16)
      .. controls (24.1,-26) and (3.4,-32) .. (3.4,-53.1);
    \draw[walkArrow,walkBlue] (30.9,-16)--(30.9,-40.6);
    \draw[walkArrow,walkBlue,walkBreak] (3.4,-16)
      .. controls (3.4,-25) and (24.1,-31.6) .. (24.1,-40.6);
    \begin{scope}[shift={(55,0)}]
      \draw[walkArrow,walkOrange] (-3.4,-14)--(-3.4,-40.6);
      \draw[walkArrow,walkBlue] (30.9,-14)--(30.9,-40.6);
      \draw[walkArrow,walkOrange] (24.1,-14)
        .. controls (24.1,-23.5) and (3.4,-31.1) .. (3.4,-40.6);
      \draw[walkArrow,walkBlue,walkBreak] (3.4,-14)
        .. controls (3.4,-23.5) and (24.1,-31.1) .. (24.1,-40.6);
    \end{scope}
    \draw[walkArrow,walkOrange] (106.6,-14)--(106.6,-40.6);
    \draw[walkArrow,walkBlue,line width=.78pt] (113.4,-14)
      .. controls (113.4,-23.5) and (137.5,-31.1) .. (137.5,-40.6);
  \end{scope}
  \draw[tailInk!80,walkArrow] (231,{\ystart-\gap*\step-9})--(231,{\ystart-\gap*\step-51})
    node[midway,fill=white,text=tailInk,inner ysep=2.7pt]{\(\boldsymbol{+\inc}\)};
}
\begin{scope}[shift={(0,-200.5)}]
  \begin{scope}[shift={(2,0)}]\walkDot\end{scope}
  \node[anchor=west] at (6,0) {Low \(L{+}R{=}n\)};
  \begin{scope}[shift={(63,0)}]\walkDiamond\end{scope}
  \node[anchor=west] at (67,0) {High \(L{+}R{=}n{+}2\)};
  \draw[walkArrow,walkSteel,walkDash] (135,0)--(148,0);
  \node[anchor=west] at (151,0) {Cancellation};
  \draw[tailInk,line width=.85pt] (201,1.8)--(201,-1.5)--(210,-1.5)--(210,1.8);
  \node[anchor=west,text=tailInk] at (213,0) {\(\widehat h_c{}\ge3\)};
\end{scope}
\end{scope}
\end{tikzpicture}%
}\par
\endgroup
\par
\caption{Two-row quantum walk. Each car represents a node \((L,R)\)
positioned according to its progress \((n+R-L)/2\). Arrows
from each car show how its amplitude contributes to the
outputs at the next cut.
(a) Each
\(2\times2\) block has a low input on the left and a high input
on the right, with the order reversed at the output. For \(l\ge3\),
the two inner outputs of adjacent blocks \((l,r)\) and \((l-2,r+2)\)
share \(L=l-1\). If the walk continues, they form the
two inputs to block \((l-1,r+1)\).
(b) The Tail column gives the total weight of the two
rearmost cars, at lags \(4\) and \(3\)
[Eq.~\eqref{eq:lag}], in units of \(1/165\). At each step,
this weight moves entirely into the new rear car, so the
increase in Tail equals the new weight at lag \(3\).}
\label{fig:walk}
\end{minipage}\par\medskip

Returning to general \(n\), we now quantify how far each
node lags behind the front of the train.
Since the front starts at progress \(\npq\) and advances by
one position per query, we define the \emph{lag} of a node
\((L,R)\) at cut \(c\) as
\begin{equation}\label{eq:lag}
 \widehat h_c(L,R)=
 \underbrace{\npq+c}_{\text{front progress}}
 -\underbrace{\frac{n+R-L}{2}}_{\text{node progress}}.
\end{equation}
In the train analogy, the lag simply \emph{numbers the cars
from the front, starting at zero}. For instance, the car marked
\(22\) in Fig.~\ref{fig:walk}(b) has weight \(w_1(9,3)=22/165\)
and lag \(\widehat h_1(9,3)=5-2=3\).

We use nodes with \(L\equiv n-\npq-c\pmod2\), giving even
lags on the low row and odd lags on the high row.
At lag \(x\) the entrance has \(R=\npq-2\lfloor x/2\rfloor\)
and the exit has \(L=\npq+2\lceil x/2\rceil\).
Since \(\nfq-\npq\) is even, confining the lag to
\([0,\nfq-\npq]\) meets both
endpoint requirements, with \(\nfq\le2\npq\) ensuring
\(R\ge0\) at the entrance.

The low output keeps pace with the front
[Fig.~\ref{fig:walk}(a)] and thus retains the low input's
even lag \(h=\widehat h_c(l,r-1)\). The high input lies one
position ahead at lag \(h-1\), whereas the high output lies
one position behind at lag \(h+1\). Thus the front block
has no high input weight and the rear must cancel its high
output. Between queries, we can adjust the phase at each
occupied node without changing its weight (Appendix~D.2).
Since each query conserves the total weight within
a block, specifying the high output weight
also fixes the low output weight.

\begingroup\clubpenalty=10000
As in Eq.~\eqref{eq:cancel}, we vary the relative phase
between the two amplitudes contributing to the high output
[Fig.~\ref{fig:walk}(a)]. Their sum can attain
the desired modulus exactly when the following lengths
satisfy the triangle inequalities,
\begin{equation}\label{eq:triangle-main}
 \underbrace{\sqrt{\beta w_c(l{,}r{-}1)},\,
 \sqrt{(1{-}\beta)w_c(l{,}r{+}1)}}_{\text{two contributions}},
 \,
 \underbrace{\sqrt{w_{c+1}(l{+}1{,}r)}}_{\text{target modulus}}.
\end{equation}
Since each node feeds only one block at the next step,
we can choose these phases independently across blocks
(Appendix~D.2).\par
\endgroup

\head{Upper bound}{width}
It remains to construct weight distributions that satisfy
these conditions at every step while keeping the maximum lag
\(\nfq-\npq\) small.

\par\smallskip\noindent
\textbf{Lemma (Weight construction).}
For every sufficiently large \(n\), there exist integers
\(\npq,\nfq\) of the same parity with \(0<\npq<\nfq\le2\npq<n\),
\(\nfq=O((\ln n)^3)\), and
\begin{equation}\label{eq:walk-gap}
 \nfq-\npq<\ln n+(9\pi^2\ln n)^{1/3}+8 .
\end{equation}
For these sizes, there exists a sequence of probability distributions
\((w_c)_{c=0}^{n-2\npq}\), independent of \(U\) and the input state.
At each cut \(c\), the support of \(w_c\) satisfies
\[
 \begin{gathered}
  L+R\in\{n,n+2\},\qquad L\equiv n-\npq-c\pmod2,\\
  0\le\widehat h_c(L,R)\le\nfq-\npq.
 \end{gathered}
\]
Every consecutive pair \(w_c,w_{c+1}\) satisfies weight
conservation and the triangle inequalities
of Eq.~\eqref{eq:triangle-main} in every block.

\par\smallskip
Our explicit construction in Appendix~D.3--D.6 uses
the total weight of nodes with lag at least \(x\),
\[
 S_c(x)=\sum_{\widehat h_c(L,R)\ge x}w_c(L,R).
\]
Among the nodes allowed by the lemma, each lag
\(x=\widehat h_c(L,R)\) identifies a unique node at cut \(c\),
so differences in lag recover the input weights.
Following Montero~\cite{Montero}, we obtain the high output
weight by differencing in time, since only this output carries
weight past the even lag \(h=\widehat h_c(l,r-1)\). Thus,
\[
 \begin{aligned}
 w_c(L,R)&{}=S_c(x)-S_c(x+1),\\
 w_{c+1}(l+1,r)&{}=S_{c+1}(h+1)-S_c(h+1).
 \end{aligned}
\]
For instance, the Tail column in Fig.~\ref{fig:walk}(b) gives
\(165S_c(3)\), whose first increment yields
\(165w_1(9,3)=55-33=22\).

We construct \(S_c(x)\) by sampling the tails of
a density that drifts toward larger lags. In the central region,
the density is proportional to \(\cos^4(\pi z/\lambda)\), where
\(z\) measures displacement from the center and \(\lambda\)
controls the width. Its exponential tails allow us to match
the exact weight ratios required at
the front and rear of the train. We choose the sampling times
to conserve weight in each block (Appendix~D.3--D.4).

At the front, successive sampling times differ by
\(-\ln(1-\beta)\). Summing these intervals gives
\(2\ln[(n-\npq+1)/(\npq+1)]\le2\ln n\).
With a drift speed of \(v=1/2+2\pi^2/(3\lambda^2)+1/\ln n\),
the width and displacement of the density together give a lag
window of length
\(\lambda+2v\ln n+O(1)={}\ln n+\lambda+4\pi^2\ln n/(3\lambda^2)+O(1)\).
Minimizing the two width-dependent terms gives \(\lambda^3=8\pi^2\ln n/3\)
and hence the cube-root term in Eq.~\eqref{eq:walk-gap}.
For this choice of parameters, we verify the triangle
inequalities in Eq.~\eqref{eq:triangle-main} in Appendix~D.4--D.6.

Applying the size bounds in the lemma to the recurrence
in Eq.~\eqref{eq:cost} gives \(\delta_a=O(\ln(a+2))\) by
induction (Appendix~C.3).
Since \(\npq,\nfq=O((\ln n)^3)\), the combined overhead is
\(\delta_{\npq}+\delta_{\nfq}=O(\ln\ln n)\).

Adding \(n\) to the second entry of Eq.~\eqref{eq:cost}
thus gives a branch cost of \(n+(\nfq-\npq)+O(\ln\ln n)\).
Unrolling the first entry expresses
\(n+\delta_n\) as the maximum of these branch costs over
sizes \(n,n-2,\ldots\) and one base cost. By
Eq.~\eqref{eq:walk-gap}, a single increasing upper bound of the
form in Eq.~\eqref{eq:upper} covers all these costs for sufficiently
large \(n\). Since \(Q(n)\le n+\delta_n\), this proves
Eq.~\eqref{eq:upper}.

\head{Lower bound}{lower}
Now consider any exact deterministic inversion circuit on
\(V_n\) with \(k\) query slots in its covariant realization.
Since a general circuit can occupy more than two rows,
we adapt the notion of lag in Eq.~\eqref{eq:lag}. The resulting
mean height increases with each query, while its final value is
bounded in terms of the overhead \(k-n\).

Each block \((l,r)\) couples the legal inputs \((l,r\pm1)\) to the legal
outputs \((l\pm1,r)\). Amplitudes can now be vectors, and
contributions from distinct blocks to the same node lie in
orthogonal memory subspaces, so their weights add.

Here \(c\) counts queries from the start of the full circuit.
Since \(R\) starts at zero and changes by one per query, \(R\le c\).
The final environment may depend
on \(U\), so the endpoint need not be \((0,n)\). Conditional
on any occupied \(L\), exactness and covariance give final
weights proportional to \(R+1\) for
\(R=|n-L|,|n-L|+2,\ldots,n+L\) (Appendix~A.4).
These weights increase with \(R\) over a range centered at
\(\max(n,L)\), so \(\mathbb E_{w_k}R\ge n\), and the
presence of \(R=n+L\) forces \(L\le k-n\).

Although interference can empty one output of a block,
weight conservation gives every occupied node an occupied
successor with \(L'=L\pm1\). Since only \(k-c\) queries remain
at cut \(c\), every occupied node satisfies
\[
 R\le c,\qquad L\le(k-n)+(k-c)=2k-n-c.
\]

Extending our measure of progress to all rows would give
a lag of \(c-\frac{n+R-L}{2}=c-R+\frac{L+R-n}{2}\).
To limit the contribution of higher rows, we replace the last term
by the corresponding harmonic number and define the \emph{raw height}
\begin{equation}\label{eq:height}
 h_c^{(0)}(L,R)=c-R+\operatorname{LN}\!\left(\frac{L+R-n}{2}\right),
\end{equation}
where \(\operatorname{LN}(x)=\sum_{i=1}^x1/i\) denotes the
\(x\)th harmonic number, with \(\operatorname{LN}(0)=0\).
This change makes the row contribution grow logarithmically.
The superscript distinguishes the raw height from its corrected
version in Appendix~B.3.
Since \(\operatorname{LN}(x)=x\)
for \(x=0,1\), the height at local cut \(c\) of the two-row walk
equals the lag in Eq.~\eqref{eq:lag} plus the entrance overhead,
\[
 h_{\npq+\delta_{\npq}+c}^{(0)}(L,R)
 =\widehat h_c(L,R)+\delta_{\npq}.
\]

For the full circuit, the mean height under \(w_c\) starts at
zero. At the end, \((L+R-n)/2\le L\le k-n\), so
\[
 \mathbb E h_k^{(0)}\le k-n+\operatorname{LN}(k-n).
\]

To turn this estimate into a lower bound on \(k\), we
examine how much each query increases the mean height.

In each occupied block \((l,r)\), let \(m=(l+r+1-n)/2\),
a nonnegative integer.
Our two-row walk corresponds to \(m=1\).
More generally, the low inputs and outputs lie on the row
\(L+R=n+2m-2\) and the high ones on \(L+R=n+2m\).
The recoupling parameter of
Eq.~\eqref{eq:mix} takes the form
\[
 \beta=\frac{m(n+1+m)}{(l+1)(r+1)}.
\]
For \(m\ge1\), let \(p_{\mathrm{in}}\) and
\(p_{\mathrm{out}}\) denote the fractions of the block's
weight in the high input and output, respectively.
At \(m=\min(l,r)+1\), only one channel remains on each side,
with \(\beta=1\) and \((p_{\mathrm{in}},p_{\mathrm{out}})=(1,0)\)
or \((0,1)\) (Appendix~A.3).

\par\medskip\noindent
\begin{minipage}{\columnwidth}
\makeatletter\def\@captype{figure}\makeatother
\centering
\begingroup
\parindent=0pt
\definecolor{tailInk}{RGB}{7,104,94}
\definecolor{walkBlue}{RGB}{31,83,155}
\definecolor{walkOrange}{RGB}{184,81,18}
\definecolor{walkSteel}{RGB}{98,106,118}
\definecolor{walkInk}{RGB}{31,38,47}
\tikzset{walkArrow/.style={-{Stealth[length=3.25pt,width=3.1pt]},
  line width=.63pt, line join=round, line cap=round},
  walkBreak/.style={preaction={draw=white,line width=2.35pt,-}},
  walkDash/.style={dash pattern=on 1.65pt off 1.45pt},
  walkRail/.style={draw=walkSteel!85,line width=.44pt}}
\def\walkDot{\fill[walkBlue] (0,0) circle[radius=1.29pt];}
\def\walkDiamond{\fill[walkOrange] (0,1.56)--(1.72,0)--(0,-1.56)--(-1.72,0)--cycle;}
\def\walkCar#1#2#3#4#5#6{%
  \begin{scope}
  \ifnum#2=1 \colorlet{bodyInk}{walkOrange}\else\colorlet{bodyInk}{walkBlue}\fi
  \ifnum#4=1 \colorlet{glass}{bodyInk!14}\def\pen{.76pt}\else
    \colorlet{glass}{bodyInk!5}\def\pen{.52pt}\fi
  \foreach \s in {-1,1}{
    \fill[walkSteel] ({.61*#1*\s},-9.1) circle[radius=1.46pt];
    \fill[white] ({.61*#1*\s},-9.1) circle[radius=.54pt];
  }
  \path[draw=bodyInk,fill=glass,line width=\pen]
    (-#1,-7.75)--(-#1,5.7) .. controls (-#1,7.1) and ({-#1+.6},7.75) .. ({-#1+2.1},7.75)
    \ifnum#3=1
      --(1.75,7.75) .. controls (10,7.75) and (#1,2.9) .. (#1,-4.6)
    \else
      --({#1-2.1},7.75) .. controls ({#1-.6},7.75) and (#1,7.1) .. (#1,5.7)
    \fi
    --(#1,-7.75)--cycle;
  \ifnum#3=1
    \fill[bodyInk] (4.1,6.1) .. controls (7.8,5.9) and (10.5,3.8) .. (11.2,1.4)
      --(6.5,1.4)--cycle;
  \fi
  \draw[bodyInk,line width=.96pt,line cap=butt] ({-#1+.3},-6.1)--({#1-.3},-6.1);
  \begin{scope}[shift={(0,5.25)}]
    \ifnum#2=1 \walkDiamond\else\walkDot\fi
  \end{scope}
  \node at (0,-1.2) {#5};
  \ifnum#4=1 \def\tagFill{tailInk!9}\else\def\tagFill{white}\fi
  \node[fill=\tagFill,inner xsep=.7pt,inner ysep=.5pt] at (0,13.25) {#6};
  \end{scope}%
}
\noindent\makebox[\linewidth][c]{%
\begin{tikzpicture}[x=1pt,y=1pt,font=\footnotesize,
 every node/.style={inner sep=0pt},line cap=round,line join=round,
 mix/.style={-{Stealth[length=3.8pt,width=3.4pt]},line width=.78pt},
 heightline/.style={walkSteel!52,dash pattern=on 1.2pt off 1.7pt,line width=.42pt}]
\path[use as bounding box] (0,0) rectangle (244,-151);
\node[anchor=west,font=\small\bfseries] at (0,-5) {One query in a block \((l,r)\), \(1\le m\le\min(l,r)\)};
\node[anchor=west] at (0,-22) {Height};
\node at (76,-22) {Input at cut \(c\)};
\node at (208,-22) {Output at cut \(c+1\)};
\draw[walkSteel!55,line width=.38pt] (0,-29)--(244,-29);
\draw[walkSteel,walkArrow] (43,-149)--(43,-33);
\foreach \level/\txt in {-48/{1/m},-85/{0},-137/{-(2-\tfrac{1}{m})}}{
  \draw[heightline] (43,\level)--(242,\level);
  \draw[walkSteel,line width=.55pt] (41,\level)--(45,\level);
  \node[anchor=east] at (37,\level) {\(\txt\)};
}
\foreach \xposn/\yposn/\chan/\tagpair/\mass/\colink in {
  76/-85/Low/{l,r{-}1}/{1-p_{\rm in}}/walkBlue,
  76/-137/High/{l,r{+}1}/{p_{\rm in}}/walkOrange,
  209/-85/Low/{l{-}1,r}/{1-p_{\rm out}}/walkBlue,
  209/-48/High/{l{+}1,r}/{p_{\rm out}}/walkOrange}{
    \node[fill=white,text=\colink,inner xsep=2.1pt,inner ysep=1pt] at (\xposn,\yposn)
      {\textbf{\chan} \((\tagpair)\)};
    \node[fill=white,text=walkInk] at (\xposn,{\yposn-10.3}) {\(\mass\)};
}
\draw[mix,walkOrange] (110,-83) .. controls (133,-83) and (150,-46) .. (173,-46);
\draw[mix,walkBlue] (110,-139) .. controls (133,-139) and (150,-87) .. (173,-87);
\draw[mix,walkOrange] (110,-135) .. controls (134,-135) and (149,-50) .. (173,-50);
\draw[mix,walkBlue,walkBreak] (110,-85)--(173,-85);
\foreach \xx in {106.6,177}{
   \fill[walkBlue] (\xx,-85) circle[radius=1.85pt];
}
\foreach \xx/\yy in {106.6/-137,177/-48}{
  \begin{scope}[shift={(\xx,\yy)}]
    \fill[walkOrange] (0,2.3)--(2.3,0)--(0,-2.3)--(-2.3,0)--cycle;
  \end{scope}
}
\end{tikzpicture}%
}\par
\endgroup
\par
\caption{Low and high refer to the two values of \(L+R\).
The vertical axis shows height relative to the common height
of the low input and output, \(c-r+1+\operatorname{LN}(m-1)\).
Arrows indicate how the input amplitudes contribute to each output.}
\label{fig:height}
\end{minipage}\par\medskip

As Fig.~\ref{fig:height} illustrates, moving from the
low to the high row increases the harmonic term in
Eq.~\eqref{eq:height} by \(1/m\) on both sides of the query,
whereas \(R\) increases by two only on the input side.
The high input therefore lowers the mean input height, while
the high output raises the mean output height. Both contribute
to the mean height gain within the block,
\begin{equation}\label{eq:conditional-increase}
 \Delta h^{(0)}=\left(2-\frac1m\right)p_{\mathrm{in}} +\frac{p_{\mathrm{out}}}{m} \ge \left(1-\frac1{2m}\right)\frac{\beta}{m}.
\end{equation}
Even complete cancellation of the high output, as at the
rear of the train in Fig.~\ref{fig:walk}(b), requires weight
in the high input. More generally, recoupling gives
\(\sqrt{p_{\mathrm{in}}}+\sqrt{p_{\mathrm{out}}}\ge\sqrt\beta\),
from which the inequality follows by weighted
Cauchy--Schwarz (Appendices~A.3 and B.2).

For \(m\ge1\), the harmonic increment \(1/m\) cancels the factor
\(m\) in \(\beta\). Since \(1-1/(2m)\ge1/2\) and \(n+1+m\ge n\),
Eq.~\eqref{eq:conditional-increase} gives
\(\Delta h^{(0)}\ge n/[2(l+1)(r+1)]\).
The same bound holds for \(m=0\), where only the high input
and output occur and the gain is two.
Applying the node constraints to the input and output of
query \(c+1\) gives \(l\le2k-n-c\) and \(r\le c+1\).
Averaging over blocks with their respective weights and
summing over queries yields \(\mathbb E h_k^{(0)}\ge B\), where
\begin{equation}\label{eq:baseline}
 \begin{aligned}
 B&=\sum_{c=0}^{k-1}\frac{n}{2(c+2)(2k-n-c+1)}\\
  &=\ln n-\tfrac12\ln(k-n+1)+O(1).
 \end{aligned}
\end{equation}
The expansion follows by partial fractions for
\(k-n\le2\ln n\) (Appendix~B.1). Larger budgets
already satisfy Eq.~\eqref{eq:lower}.
For \(m\ge2\), the prefactor \(1-1/(2m)\) is at least
\(3/4\) instead of \(1/2\). Together with the gain of two
for \(m=0\), this shows that for \(m\ne1\) the gain is at
least \(3/2\) times the corresponding summand of \(B\) (Appendix~B.2).

Consecutive queries share the node weights at their common
cut, so changes in the mean of a test function
telescope. We construct a complex test function whose mean
changes from \(8\) to \(O(B^{-2/3})\) yet varies little when a
query nearly attains its individual lower bound. We choose the scale
\(B^{-1/3}\) so that the cubic errors sum to at most
\(2B(B^{-1/3})^3=2\). Summing the one-step estimates of
Lemma~B.3 gives (see Appendices~B.3--B.4 for details)
\begin{equation}\label{eq:excess}
 8-O(B^{-2/3})\le 2+
 \bigl(18+O(B^{-1/3})\bigr)\frac{\mathbb E h_k^{(0)}-B}{B^{1/3}} .
\end{equation}
Hence the excess \(\mathbb E h_k^{(0)}-B\) is at least
\(\tfrac{8-2}{18}B^{1/3}-O(1)\).
Using \(B^{1/3}=(\ln n)^{1/3}+o(1)\) and the final
height bound gives
\begin{equation}\label{eq:combine}
 k-n\ge\ln n+\tfrac13(\ln n)^{1/3}
             -\tfrac32\ln(k-n+1)-O(1).
\end{equation}
The coefficient \(3/2\) combines \(1/2\) from
Eq.~\eqref{eq:baseline} with \(1\) from subtracting
\(\operatorname{LN}(k-n)\). Taking \(k=Q(n)\) and using
\(k-n\le2\ln n\) proves Eq.~\eqref{eq:lower}.

Although our two-row walk uses only \(m=1\) blocks by design,
the \(3/2\) bound following Eq.~\eqref{eq:baseline} shows that
near-optimal covariant circuits must also concentrate their weight
on these blocks in a weighted average over queries.
For a covariant inversion on \(V_n\) with
\(k=n+\ln n+O((\ln n)^{1/3})\), the fraction of weight
in other blocks, averaged over queries with the summands of
\(B\) as weights, is at most
\begin{equation}\label{eq:concentration}
 \thinmuskip=1.5mu \medmuskip=1.6mu \thickmuskip=2.5mu
 \frac{\mathbb E h_k^{(0)}-B}{B/2}
 \le \frac{k-n+\operatorname{LN}(k-n)-B}{B/2}
 =O((\ln n)^{-2/3}).
\end{equation}

\head{Discussion}{discussion}
For exact qubit inversion in fixed causal order, the optimal cost
per copy approaches one forward query even as the total overhead
\(Q(n)-n\) grows logarithmically.
Since \(U^{\mathsf T}=YU^\dagger Y\) for
\(U\in\SU\), inversion and transposition have the same
optimal query cost for every \(n\).
For a single qutrit gate, however, inversion requires
at least nine queries~\cite{Odake}, whereas seven
suffice for transposition. Grinko et al.~\cite{GYMO} identified
this seven-query cost numerically, and our analytic construction~\cite{SU3}
achieves it with three queries to prepare a catalyst and four to
process the input.

For exact gate transformations with finite single-copy cost,
subadditivity implies that the optimal cost per copy
converges to its infimum over batch sizes.
Joint processing, however, need not reduce this cost.
For complex conjugation in dimension \(d\), Adhikari et al.~\cite{AQS}
showed that it remains exactly \(d-1\) for every
batch size, even with adaptive access.

Complex conjugation preserves the order of multiplication,
whereas inversion reverses it. The former property guarantees the
optimality of parallel queries at every fixed batch size~\cite{QE,AQS}.
More generally, which properties of a gate transformation determine
whether joint processing can reduce its exact query cost per copy?

\begingroup
\rightskip=0pt plus 1em
\interlinepenalty=10000
\begin{acknowledgments}
\head{Acknowledgments}{acknowledgments}
This work was supported by Quantum Science and Technology-National Science and Technology Major Project (No.~2025ZD0300600 and 2025ZD0300603). This work was also supported by the Fundamental Research Funds for the Central Universities (Grant No.~KG16-4773-01).

We used OpenAI Codex (GPT-6 Astra and 6.3 Astra) to help draft and revise the manuscript,
prepare the figures, and check calculations in the examples.
We take full responsibility for the content of this work.
\end{acknowledgments}

\endgroup
\makeatletter
\@beginparpenalty=10000
\makeatother
\renewcommand{\bibsection}{%
  \par\addvspace{1.25\baselineskip}\nobreak
  \pdfbookmark[1]{References}{references}%
  \noindent\makebox[\linewidth][c]{\small\bfseries REFERENCES}\par
  \nobreak\vskip.65\baselineskip\nobreak}

\makeatletter
\let\auto@bib@innerbib\@empty
\let\write@bibliographystyle\relax
\makeatother
\setlength{\bibsep}{0pt}

\small
\makeatletter
\@ifundefined{set@marry@skip}{}{\set@marry@skip}
\makeatother

\begin{thebibliography}{99}
\rightskip=0pt plus 1fil
\interlinepenalty=10000
\bibitem{Comb}
G. Chiribella, G. M. D'Ariano, and P. Perinotti, Quantum circuit architecture,
\href{https://doi.org/10.1103/PhysRevLett.101.060401}{Phys. Rev. Lett. \textbf{101}, 060401 (2008)}.
\bibitem{Network}
G. Chiribella, G. M. D'Ariano, and P. Perinotti, Theoretical framework for quantum networks,
\href{https://doi.org/10.1103/PhysRevA.80.022339}{Phys. Rev. A \textbf{80}, 022339 (2009)}.
\bibitem{Q1}
M. T. Quintino, Q. Dong, A. Shimbo, A. Soeda, and M. Murao,
Reversing unknown quantum transformations: Universal quantum circuit for inverting general unitary operations,
\href{https://doi.org/10.1103/PhysRevLett.123.210502}{Phys. Rev. Lett. \textbf{123}, 210502 (2019)}.
\bibitem{Q2}
M. T. Quintino, Q. Dong, A. Shimbo, A. Soeda, and M. Murao,
Probabilistic exact universal quantum circuits for transforming unitary operations,
\href{https://doi.org/10.1103/PhysRevA.100.062339}{Phys. Rev. A \textbf{100}, 062339 (2019)}.
\bibitem{QE}
M. T. Quintino and D. Ebler,
Deterministic transformations between unitary operations: Exponential advantage with adaptive quantum circuits and the power of indefinite causality,
\href{https://doi.org/10.22331/q-2022-03-31-679}{Quantum \textbf{6}, 679 (2022)}.
\bibitem{YSM}
S. Yoshida, A. Soeda, and M. Murao,
Reversing unknown qubit-unitary operation, deterministically and exactly,
\href{https://doi.org/10.1103/PhysRevLett.131.120602}{Phys. Rev. Lett. \textbf{131}, 120602 (2023)}.
\bibitem{Mo}
Y. Mo, L. Zhang, Y.-A. Chen, Y. Liu, T. Lin, and X. Wang,
Parameterized quantum comb and simpler circuits for reversing unknown qubit-unitary operations,
\href{https://doi.org/10.1038/s41534-025-00979-1}{npj Quantum Inf. \textbf{11}, 32 (2025)}.
\bibitem{QURA}
Y.-A. Chen, Y. Mo, Y. Liu, L. Zhang, and X. Wang,
Quantum algorithm for reversing unknown unitary evolutions,
\href{https://arxiv.org/abs/2403.04704v3}{arXiv:2403.04704v3 (2025)}.
\bibitem{Odake}
T. Odake, S. Yoshida, and M. Murao,
Analytical lower bound on query complexity for transformations of unknown unitary operations,
\href{https://doi.org/10.1103/drp2-rzzw}{Phys. Rev. Lett. \textbf{135}, 230603 (2025)}.
\bibitem{CYZ}
K. Chen, N. Yu, and Z. Zhang,
Approximation does not help in quantum unitary time-reversal,
\href{https://doi.org/10.1145/3798129.3800847}{Proc. STOC 2026, pp.~1376--1387}.
\bibitem{SU3}
Y.-A. Chen,
A catalytic algorithm for transposing unknown qutrit unitaries with tight query bounds,
\href{https://arxiv.org/abs/2610.12664v1}{arXiv:2610.12664v1 (2026)}.
\bibitem{Bisio}
A. Bisio, G. Chiribella, G. M. D'Ariano, S. Facchini, and P. Perinotti,
Optimal quantum learning of a unitary transformation,
\href{https://doi.org/10.1103/PhysRevA.81.032324}{Phys. Rev. A \textbf{81}, 032324 (2010)}.
\bibitem{Hu}
X.-D. Hu, T. Luo, and D.-B. Zhang,
Quantum algorithm for evaluating operator size with Bell measurements,
\href{https://doi.org/10.1103/PhysRevA.107.022407}{Phys. Rev. A \textbf{107}, 022407 (2023)}.
\bibitem{Cov}
G. Chiribella, G. M. D'Ariano, and P. Perinotti, Optimal covariant quantum networks,
\href{https://doi.org/10.1063/1.3131375}{AIP Conf. Proc. \textbf{1110}, 47 (2009)}.
\bibitem{Clone}
G. Chiribella, G. M. D'Ariano, and P. Perinotti, Optimal cloning of unitary transformation,
\href{https://doi.org/10.1103/PhysRevLett.101.180504}{Phys. Rev. Lett. \textbf{101}, 180504 (2008)}.
\bibitem{GYMO}
D. Grinko, S. Yoshida, M. Murao, and M. Ozols,
Sequential quantum processes with group symmetries,
\href{https://arxiv.org/abs/2510.07100v2}{arXiv:2510.07100v2 (2026)}.
\bibitem{GST}
Z. Gavorov\'a, M. Seidel, and Y. Touati, Topological obstructions to quantum computation with unitary oracles,
\href{https://doi.org/10.1103/PhysRevA.109.032625}{Phys. Rev. A \textbf{109}, 032625 (2024)}.
\bibitem{BCH}
D. Bacon, I. L. Chuang, and A. W. Harrow,
Efficient quantum circuits for Schur and Clebsch--Gordan transforms,
\href{https://doi.org/10.1103/PhysRevLett.97.170502}{Phys. Rev. Lett. \textbf{97}, 170502 (2006)}.
\bibitem{FH}
E. Feldman and M. Hillery,
Scattering theory and discrete-time quantum walks,
\href{https://doi.org/10.1016/j.physleta.2004.03.005}{Phys. Lett. A \textbf{324}, 277 (2004)}.
\bibitem{Montero}
M. Montero,
Quantum and random walks as universal generators of probability distributions,
\href{https://doi.org/10.1103/PhysRevA.95.062326}{Phys. Rev. A \textbf{95}, 062326 (2017)}.
\bibitem{AQS}
R. Adhikari, M. T. Quintino, and M. Studzi\'nski,
Optimal quantum circuits for multi-copy unitary complex conjugation,
\href{https://arxiv.org/abs/2612.18264v2}{arXiv:2612.18264v2 (2026)}.
\end{thebibliography}
\end{document}


\pdfbookmark[1]{Main theorem and contents}{front}
\begin{center}
{\LARGE\bfseries Multi-Copy Inversion of an Unknown Qubit Unitary\par}
\vspace{4pt}{\large Appendices A--E\par}
\end{center}

\noindent
For each integer \(n\ge1\), let \(Q(n)\) be the least \(k\) such that
a finite circuit of fixed causal order implements the unitary channel
of \((U^{\dagger})^{\otimes n}\) on \(n\) inputs supplied together, with at most \(k\) uncontrolled forward calls
to the unknown gate~\(U\) on every branch. The circuit must be exact and
deterministic for every \(U\in\SU\), even on inputs entangled with a
reference. Its initial ancilla state and nonquery operations are
independent of \(U\).

\begin{maintheorem}
As \(n\to\infty\),
\begin{align}
 Q(n)&\le n+\ln n+(9\pi^2\ln n)^{1/3}+O(\ln\ln n),\tag{1}\label{eq:upper}\\
 Q(n)&\ge n+\ln n+\tfrac13(\ln n)^{1/3}-\tfrac32\ln\ln n-O(1).\tag{2}\label{eq:lower}
\end{align}
\end{maintheorem}

\noindent
We prove the bounds in reverse order because the constraints on a
single query used in the lower bound also guide the construction.
Appendix~\ref{sec:cuts} shows how a query redistributes weight
between nodes of a covariant circuit. Appendix~\ref{sec:lower}
bounds the resulting increase in mean height. The individual query bounds
give the logarithmic overhead, while agreement on the weights at each
shared cut forces the cube-root term in Eq.~\eqref{eq:lower}.

In Appendix~\ref{sec:upper} all lower-spin sectors share one inversion
on \(n-2\) qubits. On the symmetric subspace two smaller inversions
surround a quantum walk (Lemma~\ref{lem:middle}). The difference in
their sizes gives the leading overhead above \(n\), with the overheads
of the two recursive calls contributing only \(O(\ln\ln n)\).
The two branches share query slots, so the larger cost
determines the recursion that proves Eq.~\eqref{eq:upper}.
Appendix~\ref{sec:construction} constructs the weights and phases
of the walk, and Appendix~\ref{sec:example} gives a ten-qubit example.

\begingroup
\small
\hypersetup{linkcolor=black}
\tableofcontents
\endgroup

\appendix
\numberwithin{equation}{section}
\section*{Notation}
\addcontentsline{toc}{section}{Notation}
\begingroup
\small
\setlength{\tabcolsep}{2pt}
\renewcommand{\arraystretch}{1.055}
\newcommand{\notgroup}[1]{\multicolumn{3}{@{}l}{\bfseries #1}\\[1pt]}
\newcommand{\notrow}[3]{\(#1\)&\leavevmode #2 & #3\\}
\noindent\begin{tabular*}{\linewidth}{@{\extracolsep{\fill}}l>{\raggedright\arraybackslash}p{80mm}r@{}}
\toprule
\notgroup{Queries and cuts}
\notrow{Q(n),\,C_n(U),\,q_n}{Optimal query count, clean inversion circuit and its query count.}{\hyperref[eq:upper]{Theorem}, Eq.~\eqref{eq:clean}}
\notrow{\delta_n=q_n-n}{Queries used by \(C_n\) beyond one per copy.}{\S\ref{sec:upper}, \S\ref{sec:collective}}
\notrow{k,\,j,\,c}{Budget, slot and completed query count. In A and B, slot \(j=c+1\) follows cut \(c<k\).}{\S\ref{sec:covariant}, \S\ref{sec:cutdecomposition}}
\notrow{\mathcal P,\mathcal F,\mathcal I_j,\mathcal O_j}{Data input and output, query input and output.}{Eqs.~\eqref{eq:slot}, \eqref{eq:ports}}
\notrow{\mathcal A_j,\,\mathcal A_{k+1}}{Memory at slot \(j\) and final environment.}{Eq.~\eqref{eq:ports}}
\notrow{W_{\mathcal X}^{\mathcal Y}(U)}{Circuit segment from port \(\mathcal X\) to port \(\mathcal Y\), including memory.}{\S\ref{sec:covariant}}
\notrow{\mathcal X_c,\,D_{\mathcal X_c}}{Output space of the known isometry at cut \(c\) and its product-group representation.}{Eq.~\eqref{eq:cutspace}}
\midrule
\notgroup{Representations and recoupling}
\notrow{\mathfrak g,\mathfrak h\in\SU}{Elements in the left--right action \(U\mapsto\mathfrak g^\dagger U\mathfrak h\).}{\S\ref{sec:covariant}}
\notrow{V_a,\,D_{a},\,A_n^{L,R}}{Spin-\(a/2\) space, its representation and the embedding of \(V_n\) into \(V_L\otimes V_R\).}{Eqs.~\eqref{eq:spin}, \eqref{eq:cg}}
\notrow{(L,R),\,(l,r)}{Node at a cut and memory block with legal inputs \((l,r\pm1)\) and outputs \((l\pm1,r)\).}{Eqs.~\eqref{eq:legal}, \eqref{eq:channels}}
\notrow{F^{lr}_{LR}}{Recoupling coefficient in row \(L\) and column \(R\), with low channels first.}{Eqs.~\eqref{eq:overlap}, \eqref{eq:F}}
\notrow{m=(l+r+1-n)/2}{High channels have \(L+R=n+2m\) and low channels have \(L+R=n+2m-2\).}{Lemma~\ref{lem:recouple}}
\notrow{\pin,\,\pout}{Projections onto the high input and high output channels.}{Eq.~\eqref{eq:square}}
\notrow{p_{\mathrm{in}}=\av{\pin},\,p_{\mathrm{out}}=\av{\pout}}{High input and output fractions in a block of positive weight, zero for absent channels.}{Eq.~\eqref{b:conditional}}
\notrow{\beta}{Scalar in \((\pout-\pin)^2=\beta I\).}{Eqs.~\eqref{eq:beta}, \eqref{eq:square}}
\midrule
\notgroup{Weights and the lower bound}
\notrow{\ket{\alpha_c(L,R)},\,w_c(L,R)}{Multiplicity vector and its squared norm (node weight).}{Eqs.~\eqref{eq:encoding}, \eqref{eq:node}}
\notrow{\ket{\alpha^{lr}_{c,R}},\,\|\ket{\phi_{lr}}\|^2}{Input vector for channel \(R\) and total weight of block \((l,r)\).}{Eqs.~\eqref{eq:weights}, \eqref{b:conditional}}
\notrow{\av{X},\,\Delta f}{Conditional expectation within a nonzero block and mean change from \(f_c\) to \(f_{c+1}\).}{Eqs.~\eqref{b:conditional}, \eqref{b:delta}}
\notrow{\LN(d)}{Harmonic number, with \(\LN(0)=0\).}{Eq.~\eqref{b:harmonic}}
\notrow{h_c^{(0)},\,h_c,\,h_c^w}{Raw height, height after correction and its mean under \(w_c\).}{Eqs.~\eqref{b:raw}, \eqref{b:corrected}, \eqref{b:mean}}
\notrow{\tlb(c),\,\Delta\tlb(c)}{Accumulated time and its increment at query \(c+1\).}{Eq.~\eqref{b:time}}
\notrow{B=\tlb(k)/2,\,\omega=B^{-1/3}}{Sum of the bounds on raw height gain and scale of the correction.}{\S\ref{sec:mean}, \S\ref{sec:heightproof}}
\midrule
\notgroup{Upper bound}
\notrow{\mathcal E_{\mathcal P}(U),\,\mathcal E_{\mathcal F}(U),\,\mathcal C(U)}{Entrance and exit encodings of \(V_n\) and the intermediate circuit.}{Eq.~\eqref{eq:middle}}
\notrow{\npq,\,\nfq}{Sizes of the recursive calls at the entrance and exit.}{Lemma~\ref{lem:middle}}
\notrow{N}{Size of the shared data register in qubits.}{Eq.~\eqref{eq:load}}
\notrow{n_0}{Threshold for the recursion, with base cases \(n<n_0\).}{Eq.~\eqref{eq:threshold}}
\notrow{\widehat h_c,\,S_c(x)}{Lag and total weight at lags \(\ge x\). In D and E, \(c\) counts steps of the walk.}{Eqs.~\eqref{eq:heightU}, \eqref{eq:mass}}
\notrow{h=\widehat h_c(l,r-1)}{Even lag of the low input, indexing a walk block.}{Eq.~\eqref{eq:blocks}}
\notrow{t=\tub(s)}{Translation time at real sampling parameter \(s\).}{Eq.~\eqref{d:time}}
\notrow{\lambda,\,v,\,p}{Width parameter, speed and probability density.}{Eqs.~\eqref{d:parameters}, \eqref{d:density}}
\bottomrule
\end{tabular*}\par
\endgroup

\section{Representations and Cut Constraints}\label{sec:cuts}

To derive necessary conditions for inversion, we restrict the circuit to
the symmetric subspace and realize the restricted channel covariantly
within the same query budget. In the realization of Grinko et al.~\cite{GYMO},
each known isometry intertwines the actions of \(\SU\times\SU\) on its
input and output spaces. Hence only the queries can change the
representation labels. We determine how one query redistributes their weights.

\subsection{Covariant Realization}\label{sec:covariant}

For each integer \(a\ge0\), let \(V_a\) be the fully symmetric subspace
of \(a\) qubits and \(D_{a}\) the spin-\(a/2\) irreducible representation
of \(\SU\) on this space, so that
\begin{equation}\label{eq:spin}
 V_a=\operatorname{Sym}^a(\mathbb C^2),\qquad
 D_{a}(U)=U^{\otimes a}|_{V_a},\qquad \dim V_a=a+1 .
\end{equation}
We take \(V_0=\mathbb C\) and write \(I_V\) for the identity on \(V\),
omitting the subscript when the space is clear.

Every circuit for multi-copy inversion must in particular implement
the channel of \(D_{n}(U^{\dagger})\) on \(V_n\). Indeed, for the inclusion
\(J:V_n\hookrightarrow(\mathbb C^2)^{\otimes n}\), we can precede and
follow the circuit by the encoding and decoding channels
\[
 \rho\longmapsto J\rho J^\dagger,\qquad
 X\longmapsto J^\dagger XJ+
       \tr\big[(I-JJ^\dagger)X\big]\,\frac{I_{V_n}}{n+1},
\]
where the second term makes the decoding channel trace preserving and
vanishes on the ideal output since \((U^{\dagger})^{\otimes n}\) preserves the
symmetric subspace.

Given a circuit that uses at most \(k\) queries, we first arrange its
calls in a fixed sequence. We dilate the known operations to isometries
and store the measurement outcomes in orthogonal states of a register.
The stored outcomes determine which qubit the controlled swaps route
to the next query port. Once the computation has finished, the data
bypass the remaining slots, each of which applies \(U\) to a fresh
auxiliary qubit. We retain the auxiliary outputs and outcome records
in the environment until the final trace. This gives \(k\) slots, with
the query in slot \(j\) acting as
\begin{equation}\label{eq:slot}
 U\otimes I_{\mathcal A_j}:
 \mathcal I_j\otimes\mathcal A_j\longrightarrow
 \mathcal O_j\otimes\mathcal A_j,\qquad 1\le j\le k ,
\end{equation}
where \(\mathcal I_j,\mathcal O_j\) are the input and output qubit
ports and \(\mathcal A_j\) is the memory. The data input \(\mathcal P\)
and output \(\mathcal F\) are copies of \(V_n\).
We write \(W_{\mathcal X}^{\mathcal Y}(U)\) for the isometry implemented
by the circuit from port \(\mathcal X\) to port \(\mathcal Y\), including
the respective memories, and omit the argument for a known isometry.

For \(0\le c\le k\), \emph{cut \(c\)} spans the known isometry after
\(c\) queries, as illustrated in Fig.~\ref{fig:slot}.
We use the left--right action
\(U\mapsto\mathfrak g^\dagger U\mathfrak h\) to choose the known isometries.
Here \(\mathfrak g,\mathfrak h\) denote group elements of \(\SU\)
throughout, with no Lie algebra representation implicit in the notation.
Applying the same rotations at every slot preserves the target after
compensating rotations at the data ports, since
\[
 \mathfrak h(\mathfrak g^\dagger U\mathfrak h)^{\dagger}\mathfrak g^\dagger
 =U^{\dagger}.
\]

\par\smallskip\noindent\begin{minipage}{\linewidth}\makeatletter\def\@captype{figure}\makeatother
\centering
\input{appendix/figures/slot}\par
\caption{The two group actions at query \(j\). The ports
\(\mathcal I_j\) and \(\mathcal O_j\) carry \(\mathfrak h\) and
\(\mathfrak g\), respectively. The query acts as the identity on
\(\mathcal A_j\). For the interior slot shown (\(1<j<k\)), the shaded
isometries satisfy Eq.~\eqref{eq:intertwine}. Their outputs, from left to
right, are \(\mathcal X_{j-1}=\mathcal I_j\otimes\mathcal A_j\) and
\(\mathcal X_j=\mathcal I_{j+1}\otimes\mathcal A_{j+1}\).}
\label{fig:slot}
\end{minipage}\par

\begin{lemma}[Covariant realization]\label{lem:covariant}
Let \(n,k\ge1\) be integers. Suppose a circuit using at most \(k\) queries
implements the channel of \(D_{n}(U^{\dagger})\) on \(V_n\) exactly and
deterministically for every \(U\in\SU\). Then there is a realization
with \(k\) slots that implements this channel when all slots contain
the same \(U\). We keep the last memory \(\mathcal A_{k+1}\) as the
environment and discard it after the final isometry.
Its known isometries
\begin{equation}\label{eq:ports}
\begin{aligned}
 W_{\mathcal P}^{\mathcal I_1}&:
 \mathcal P\longrightarrow\mathcal I_1\otimes\mathcal A_1,\\
 W_{\mathcal O_c}^{\mathcal I_{c+1}}&:
 \mathcal O_c\otimes\mathcal A_c\longrightarrow
 \mathcal I_{c+1}\otimes\mathcal A_{c+1}
 &&(1\le c<k),\\
 W_{\mathcal O_k}^{\mathcal F}&:
 \mathcal O_k\otimes\mathcal A_k\longrightarrow\mathcal F\otimes\mathcal A_{k+1}
\end{aligned}
\end{equation}
and unitary representations \(D_{\mathcal A_j}\) of \(\SU\times\SU\)
on the memories \(\mathcal A_j\), \(1\le j\le k+1\), can be chosen
so that for all \((\mathfrak g,\mathfrak h)\in\SU\times\SU\),
\begin{equation}\label{eq:intertwine}
\begin{aligned}
 W_{\mathcal P}^{\mathcal I_1}D_{n}(\mathfrak g)
 &=(\mathfrak h\otimes D_{\mathcal A_1}(\mathfrak g,\mathfrak h))
       W_{\mathcal P}^{\mathcal I_1},\\
 W_{\mathcal O_c}^{\mathcal I_{c+1}}
      (\mathfrak g\otimes D_{\mathcal A_c}(\mathfrak g,\mathfrak h))
 &=(\mathfrak h\otimes D_{\mathcal A_{c+1}}(\mathfrak g,\mathfrak h))
       W_{\mathcal O_c}^{\mathcal I_{c+1}}
       \qquad (1\le c<k),\\
 W_{\mathcal O_k}^{\mathcal F}
      (\mathfrak g\otimes D_{\mathcal A_k}(\mathfrak g,\mathfrak h))
 &=(D_{n}(\mathfrak h)\otimes D_{\mathcal A_{k+1}}(\mathfrak g,\mathfrak h))
       W_{\mathcal O_k}^{\mathcal F}.
\end{aligned}
\end{equation}
\end{lemma}

\begin{proof}
Leave the query slots open, connect the memory wires of the \(k+1\)
known operations and trace out their final environment. This gives a
deterministic comb with inputs \(\mathcal P,\mathcal O_1,\ldots,\mathcal O_k\)
and outputs \(\mathcal I_1,\ldots,\mathcal I_k,\mathcal F\). Following
the two-sided averaging arguments for cloning~\cite[Lemma~1]{clone} and
for anti-homomorphisms~\cite[Appendix~B, Eq.~(96)]{QE}, we apply
\(\mathfrak g^\dagger\) to all inputs and \(\mathfrak h\) to all outputs,
using the spin-\(n/2\) representation at \(\mathcal P,\mathcal F\).
The original comb receives \(\mathfrak g^\dagger U\mathfrak h\) in
every slot, so the identity above gives the desired channel for every
pair of rotations.

Averaging the resulting Choi operators over both groups with normalized
Haar measure preserves positivity and the partial trace equalities
characterizing deterministic combs~\cite[Theorem~5, Eq.~(40)]{CDP}.
For fixed \(U\), inserting \(U\) into all slots is linear in the Choi
operator of the comb. The average therefore implements the same target
channel for every \(U\). We order the Choi factors as listed above,
with all inputs first. Precomposition by \(\mathfrak g^\dagger\) acts
on a Choi input by \((\mathfrak g^\dagger)^{\top}=\overline{\mathfrak g}\)
in the chosen basis, and likewise for \(D_{n}(\mathfrak g^\dagger)\).
By Haar invariance the averaged Choi operator commutes with
\[
 \overline{D_{n}(\mathfrak g)\otimes\mathfrak g^{\otimes k}}
 \ \otimes\
 \big(\mathfrak h^{\otimes k}\otimes D_{n}(\mathfrak h)\big).
\]
This is the symmetry in Eq.~(43) of~\cite{GYMO} for \(k+1\) operations.

At cut \(c<k\) the first \(c+1\) known operations have received
\(\mathcal P,\mathcal O_1,\ldots,\mathcal O_c\) and emitted
\(\mathcal I_1,\ldots,\mathcal I_{c+1}\). The respective spin spaces are
\(V_n\otimes V_1^{\otimes c}\) and \(V_1^{\otimes(c+1)}\). At \(c=k\)
the two lists are \(\mathcal P,\mathcal O_1,\ldots,\mathcal O_k\) and
\(\mathcal I_1,\ldots,\mathcal I_k,\mathcal F\). In the sequential
realization of~\cite[Theorem~3, Fig.~4(b)]{GYMO}, the memory
\(\mathcal A_{c+1}\) carries intermediate representations from the
input decomposition paired with duals from the output decomposition,
with their corresponding multiplicities. We identify each dual spin
representation with the representation of the same spin by a fixed
unitary. At each step the input Clebsch--Gordan transform couples
the incoming port to the input representation stored in memory.
On the output side the dual transform intertwines the previous dual
representation with the product action on the emitted port and
the updated dual register. The remaining isometries act on multiplicity spaces on which
both groups act trivially. Retaining \(\mathcal A_{k+1}\) at the
final cut thus gives Eq.~\eqref{eq:intertwine} also for the last isometry.
\end{proof}

\subsection{Cut Decomposition}\label{sec:cutdecomposition}

At cut \(c\), the circuit prefix ends with the known isometry after
\(c\) queries. Its output space and group action are
\begin{equation}\label{eq:cutspace}
\begin{aligned}
 \mathcal X_c&=
 \begin{cases}
 \mathcal I_{c+1}\otimes\mathcal A_{c+1},&0\le c<k,\\
 \mathcal F\otimes\mathcal A_{k+1},&c=k ,
 \end{cases}\\
 D_{\mathcal X_c}(\mathfrak g,\mathfrak h)&=
 \begin{cases}
 \mathfrak h\otimes D_{\mathcal A_{c+1}}(\mathfrak g,\mathfrak h),&0\le c<k,\\
 D_{n}(\mathfrak h)\otimes D_{\mathcal A_{k+1}}(\mathfrak g,\mathfrak h),&c=k .
 \end{cases}
\end{aligned}
\end{equation}
Thus the prefix is \(W_{\mathcal P}^{\mathcal Y}(U):V_n\to\mathcal X_c\),
where \(\mathcal Y=\mathcal I_{c+1}\) for \(c<k\) and
\(\mathcal Y=\mathcal F\) for \(c=k\).
To reconstruct the prefix from its value at the identity,
we use the coherent formulation for transposition
\cite[Proposition~S2.3]{SU3} of the channel reconstruction argument
in \cite[Lemma~1, Eq.~(43)]{QE}. Indeed, applying Eq.~\eqref{eq:intertwine} at each
known isometry and \(U\mathfrak h=\mathfrak g(\mathfrak g^\dagger U\mathfrak h)\)
at each query gives
\begin{equation}\label{eq:covariance}
 W_{\mathcal P}^{\mathcal Y}(U)D_{n}(\mathfrak g)
 =D_{\mathcal X_c}(\mathfrak g,\mathfrak h)
 W_{\mathcal P}^{\mathcal Y}(\mathfrak g^\dagger U\mathfrak h).
\end{equation}
Taking \(\mathfrak g=I\) and \(\mathfrak h=U^\dagger\) reduces the
query argument on the right to \(UU^\dagger=I\) and gives
\begin{equation}\label{eq:prefix}
 W_{\mathcal P}^{\mathcal Y}(U)
 =D_{\mathcal X_c}(I,U^\dagger)W_{\mathcal P}^{\mathcal Y}(I).
\end{equation}
Under the action \(U\mapsto\mathfrak g^\dagger U\mathfrak h\) on \(\SU\),
the identity matrix has diagonal stabilizer, since
\(\mathfrak g^\dagger I\mathfrak h=I\) exactly when \(\mathfrak h=\mathfrak g\).
Taking \(U=I\) and \(\mathfrak h=\mathfrak g\) in Eq.~\eqref{eq:covariance} gives
\begin{equation}\label{eq:diagonal}
 W_{\mathcal P}^{\mathcal Y}(I)D_{n}(\mathfrak g)
 =D_{\mathcal X_c}(\mathfrak g,\mathfrak g)W_{\mathcal P}^{\mathcal Y}(I).
\end{equation}

In the product-group decomposition of \(\mathcal X_c\), call the first
and second factors left and right. A \emph{node} \((L,R)\) collects all
copies of \(V_L\otimes V_R\), on which the group acts by
\(D_{L}(\mathfrak g)\otimes D_{R}(\mathfrak h)\).
Equation~\eqref{eq:diagonal} makes the component of the prefix at \(I\)
in each copy an intertwiner for the diagonal subgroup.
For integers \(L,R\ge0\) the Clebsch--Gordan rule gives
\begin{equation}\label{eq:legal}
 \dim\operatorname{Hom}_{\SU}(V_n,V_L\otimes V_R)=
 \begin{cases}
 1,& |L-R|\le n\le L+R,\quad L+R-n\in2\mathbb Z,\\
 0,&\text{otherwise}.
 \end{cases}
\end{equation}
Call a pair \emph{legal} if this space is one-dimensional. Use the
normalized Dicke basis in each \(V_a\). For each legal pair fix a
Clebsch--Gordan isometry \(A_n^{L,R}:V_n\to V_L\otimes V_R\) with
real entries in these bases, so that for every \(\mathfrak g\in\SU\),
\begin{equation}\label{eq:cg}
 (D_{L}(\mathfrak g)\otimes D_{R}(\mathfrak g))A_n^{L,R}
 =A_n^{L,R}D_{n}(\mathfrak g).
\end{equation}

Each copy of a legal pair contributes a scalar multiple of \(A_n^{L,R}\)
to \(W_{\mathcal P}^{\mathcal Y}(I)\). For a single copy, this scalar
is the amplitude \(\alpha\) in Eq.~(5) of the main text. Collect the scalars into a vector
\(\ket{\alpha_c(L,R)}\) in the multiplicity space of the node.
These vectors are fixed once the realization and the bases are chosen.
Equation~\eqref{eq:prefix} now gives the column of maps
\begin{equation}\label{eq:encoding}
 W_{\mathcal P}^{\mathcal Y}(U)=\left(
  \big[(I_{V_L}\otimes D_{R}(U^{\dagger}))A_n^{L,R}\big]
       \otimes\ket{\alpha_c(L,R)}
 \right)_{(L,R)} ,
\end{equation}
where the column runs over the legal pairs present in \(\mathcal X_c\)
and tensoring a map with a vector appends that vector to its output.
The other components vanish by Eqs.~\eqref{eq:prefix} and~\eqref{eq:legal}.
Since each partial inversion in brackets is an isometry, the
component \(W(U)\) of the prefix in one copy satisfies
\(W(U)^\dagger W(U)=|\alpha|^2 I_{V_n}\). Thus the probability of projecting
onto all copies of a node is the same for every input state and every \(U\). We call this
probability the \emph{weight} of the node and write
\begin{equation}\label{eq:node}
 w_c(L,R)=\nrm{\ket{\alpha_c(L,R)}}^2,\qquad
 \sum_{L,R} w_c(L,R)=1 .
\end{equation}
We assign zero weight to absent labels. The normalization follows from
the isometry of the prefix and the orthogonality of the nodes. Conversely,
any finite family of fixed multiplicity vectors with this normalization
defines an isometric encoding by Eq.~\eqref{eq:encoding}.
In a circuit that starts at \((n,0)\), even a legal pair has
zero weight after \(c\) queries if \(R>c\) (Lemma~\ref{lem:cuts}).

The same weights apply on both sides of a cut. For example, let
\(P^-_{L,R}\) and \(P^+_{L,R}\) project onto all copies of \((L,R)\)
just before and after the known isometry at cut \(1\le c<k\).
By Eq.~\eqref{eq:intertwine},
\[
 P^+_{L,R}W_{\mathcal O_c}^{\mathcal I_{c+1}}
 =W_{\mathcal O_c}^{\mathcal I_{c+1}}P^-_{L,R}.
\]
Thus \(\nrm{P^+_{L,R}W_{\mathcal O_c}^{\mathcal I_{c+1}}v}
=\nrm{P^-_{L,R}v}\) for every input vector \(v\), even when the
multiplicity space changes. The same argument applies at the two ends.

\subsection{Recoupling}\label{sec:recouple}

\begin{figure}[!ht]
\centering
\input{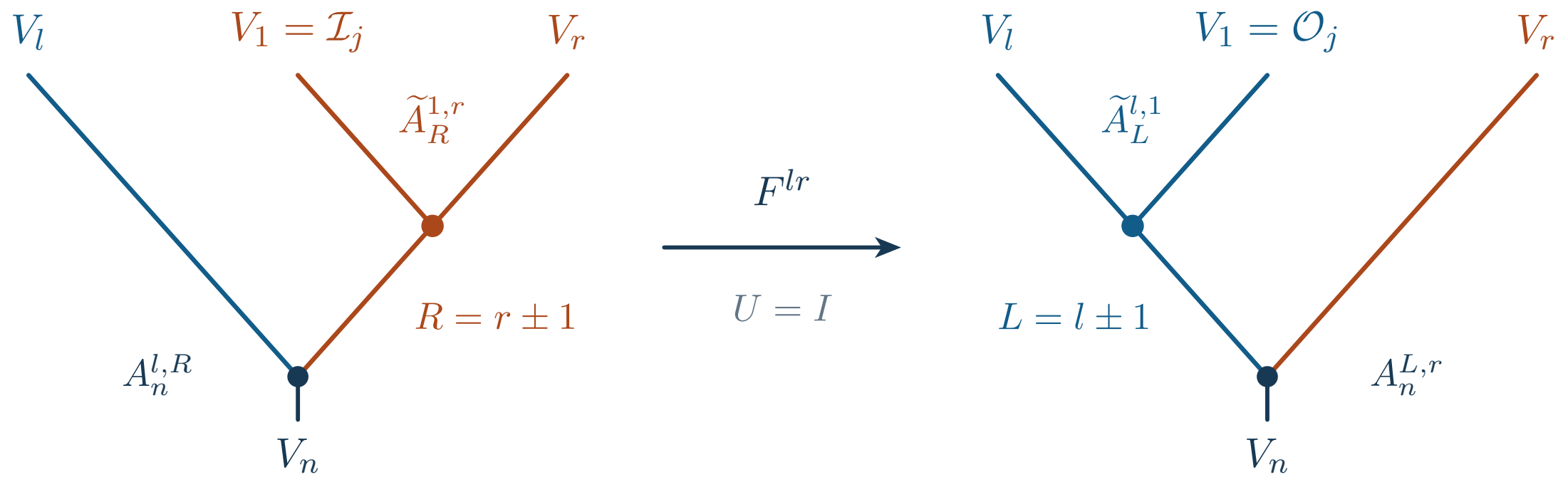}\par
\caption{The two coupling orders for a memory block \((l,r)\).
At \(\mathcal I_j\) the qubit couples with \(V_r\) to give \(V_R\),
and at \(\mathcal O_j\) it couples with \(V_l\) to give \(V_L\).
At \(U=I\) the middle legs coincide. The tilded maps embed the
coupled spin into the two factors at each inner vertex. The arrow
denotes the change of coordinates \(F^{lr}\) between the two path bases.}
\label{fig:trees}
\end{figure}

The query qubit couples to the right representation before the call
and to the left representation afterwards. To compute the resulting
change of basis, decompose the memory \(\mathcal A_j\) at slot \(j\)
under the product group. A \emph{block} \((l,r)\) collects all copies of
\(V_l\otimes V_r\) in this memory, where \(l,r\) are nonnegative
integers. In each copy we permute the factors
in Eq.~\eqref{eq:slot} to the order \(V_l\otimes V_1\otimes V_r\),
suppressing the multiplicity space on which the query acts trivially.
The middle factor \(V_1\) is \(\mathcal I_j\) before the call and
\(\mathcal O_j\) afterwards. At \(U=I\) we identify the two qubit ports
as in Fig.~\ref{fig:trees}.

For the diagonal action, equip the \emph{path space}
\(\operatorname{Hom}_{\SU}(V_n,V_l\otimes V_1\otimes V_r)\) with the
Hilbert--Schmidt inner product divided by \(n+1\). The two coupling
orders give orthonormal bases indexed by the input and output channels
\begin{equation}\label{eq:channels}
 \begin{aligned}
 R&=r\pm1,\quad R\ge0,\quad (l,R)\text{ legal} &&\text{at the input},\\
 L&=l\pm1,\quad L\ge0,\quad (L,r)\text{ legal} &&\text{at the output}.
 \end{aligned}
\end{equation}
We call the minus and plus choices the low and high channels,
respectively, and omit blocks with no paths. For the inner couplings
choose real Clebsch--Gordan isometries
\[
 \widetilde A_R^{1,r}:V_R\longrightarrow V_1\otimes V_r,
 \qquad
 \widetilde A_L^{l,1}:V_L\longrightarrow V_l\otimes V_1 .
\]
The input and output embeddings form two separate families, whose
signs can be chosen independently even when their indices coincide,
as happens for \(l=r=1\) and \(L=R\). We suppress the respective
bypass labels \(l\) and \(r\), but the sign choices may also vary
independently across blocks because distinct blocks are orthogonal summands.

In each coupling order the path maps are isometries with orthogonal
ranges that exhaust the spin-\(n/2\) component by Eq.~\eqref{eq:legal}.
Thus the change of coordinates from the input
paths to the output paths is a \(1\times1\) or \(2\times2\) real
orthogonal matrix \(F^{lr}\) for fixed \(n,l,r\). Its entry in output
row \(L\) and input column \(R\) is determined by
\begin{equation}\label{eq:overlap}
 \big[(\widetilde A_L^{l,1}\otimes I_{V_r})A_n^{L,r}\big]^\dagger
 \big[(I_{V_l}\otimes\widetilde A_R^{1,r})A_n^{l,R}\big]
 =F^{lr}_{LR} I_{V_n}.
\end{equation}
The product is scalar by Schur's lemma. In particular, expanding each
input path in the output basis gives
\begin{equation}\label{eq:trees}
 (I_{V_l}\otimes\widetilde A_R^{1,r})A_n^{l,R}
 =\sum_L F^{lr}_{LR}
      (\widetilde A_L^{l,1}\otimes I_{V_r})A_n^{L,r}.
\end{equation}
Changing the signs of inner input and output embeddings rephases
the corresponding columns and rows of \(F^{lr}\), respectively, and
the associated multiplicity coordinates. The outer embeddings
\(A_n^{L,R}\) remain fixed. We order the rows by increasing \(L\)
and the columns by increasing \(R\). In the block diagrams of
Figs.~\ref{fig:diamonds} and~\ref{fig:overlap} we draw
the high channel below the low channel on both sides to match
the row and column order of \(F^{lr}\). In Fig.~3 of the main text,
vertical position instead records the height used in the lower bound.

On the path space let \(\pin,\pout\) project onto the high input and
output paths, respectively, taking a missing path to give the zero
projection. In a block of positive weight, the fractions of that
weight in the high input and high output are
\(p_{\mathrm{in}}=\av{\pin}\) and \(p_{\mathrm{out}}=\av{\pout}\).
We extend each projection by the identity on the multiplicity space
and take its expectation after normalizing the vector of input amplitudes in that block as in
Eq.~\eqref{b:conditional}.

\begin{lemma}[Recoupling]\label{lem:recouple}
In a nonempty block \((l,r)\), put \(m=(l+r+1-n)/2\).
The labels of a node sum to \(n+2m\) on a high channel and to
\(n+2m-2\) on a low channel. Set
\begin{equation}\label{eq:beta}
 \beta=\frac{(l+r+2)^2-(n+1)^2}{4(l+1)(r+1)}
      =\frac{m(n+1+m)}{(l+1)(r+1)} .
\end{equation}
Then the two projections satisfy
\begin{equation}\label{eq:square}
 (\pout-\pin)^2=\beta I .
\end{equation}
The signs in Eq.~\eqref{eq:trees} can be chosen so that
\begin{equation}\label{eq:F}
 F^{lr}=
 \begin{cases}
 \begin{pmatrix}\sqrt{1-\beta}&-\sqrt\beta\\
                 \sqrt\beta&\sqrt{1-\beta}\end{pmatrix},
                  &1\le m\le\min(l,r),\\[4pt]
 (1),&\text{otherwise}.
 \end{cases}
\end{equation}
\end{lemma}

\begin{proof}
Equation~\eqref{eq:legal} makes \(m\) a nonnegative integer.
Substituting \(n=l+r+1-2m\) into the legality conditions for
\((l,r+1)\) and \((l,r-1)\) in Eq.~\eqref{eq:channels} gives
\(0\le m\le\min(l,r+1)\) for the high input and
\(1\le m\le\min(l+1,r)\) for the low input. Interchanging \(l,r\)
gives the output conditions. Thus both channels occur on each side
exactly when \(1\le m\le\min(l,r)\).

In this range the high input symmetrizes the query qubit with the
\(r\) right qubits and the high output symmetrizes it with the \(l\)
left qubits. In the notation of Akimoto and Hayashi
\cite[arXiv version, Eqs.~(10)--(13), (28)]{AH}, take \(d=2\),
\(M=1\), \(N_1=\min(l,r)\), \(N_2=\max(l,r)\), interchanging the two
registers if necessary. Their two-row diagram with second row of
length \(m\) has spin \((l+r+1-2m)/2=n/2\). In this spin sector the
two symmetric couplings select the high input and high output paths
of Eq.~\eqref{eq:overlap}. The squared overlap of their multiplicity
vectors is therefore
\[
 |F^{lr}_{l+1,r+1}|^2
 =\frac{\binom{l}{m}\binom{r}{m}}{\binom{l+1}{m}\binom{r+1}{m}}
 =\frac{(l+1-m)(r+1-m)}{(l+1)(r+1)}
 =1-\beta ,
\]
where the last equality uses \(l+r+1=n+2m\) and Eq.~\eqref{eq:beta}.
Choose the input signs
to make both entries in the high output row positive, then the low
output sign to make the first column positive. Orthogonality fixes the
remaining minus sign, giving Eq.~\eqref{eq:F}. In the input basis,
\(\pin=\operatorname{diag}(0,1)\) and
\(\pout=(F^{lr})^\dagger\operatorname{diag}(0,1)F^{lr}\).
Thus
\[
 \pout-\pin=
 \begin{pmatrix}
 \beta & \sqrt{\beta(1-\beta)}\\
 \sqrt{\beta(1-\beta)} &-\beta
 \end{pmatrix},
\]
whose square gives Eq.~\eqref{eq:square}.

The channel conditions leave two single-channel cases. At \(m=0\)
both paths are high and \(\beta=0\). At \(m=\min(l,r)+1\) a nonempty
block has \(l\ne r\). For \(l>r\) the input is high and the output
low, and for \(r>l\) the roles reverse. In either direction
\(n+1+m=\max(l,r)+1\), so Eq.~\eqref{eq:beta} gives \(\beta=1\).
In both single-channel cases Eq.~\eqref{eq:square} follows directly
and one sign makes the sole entry \(+1\).
\end{proof}

\subsection{Cut Constraints}\label{sec:cutconstraints}

\begin{figure}[!htb]
\centering
\input{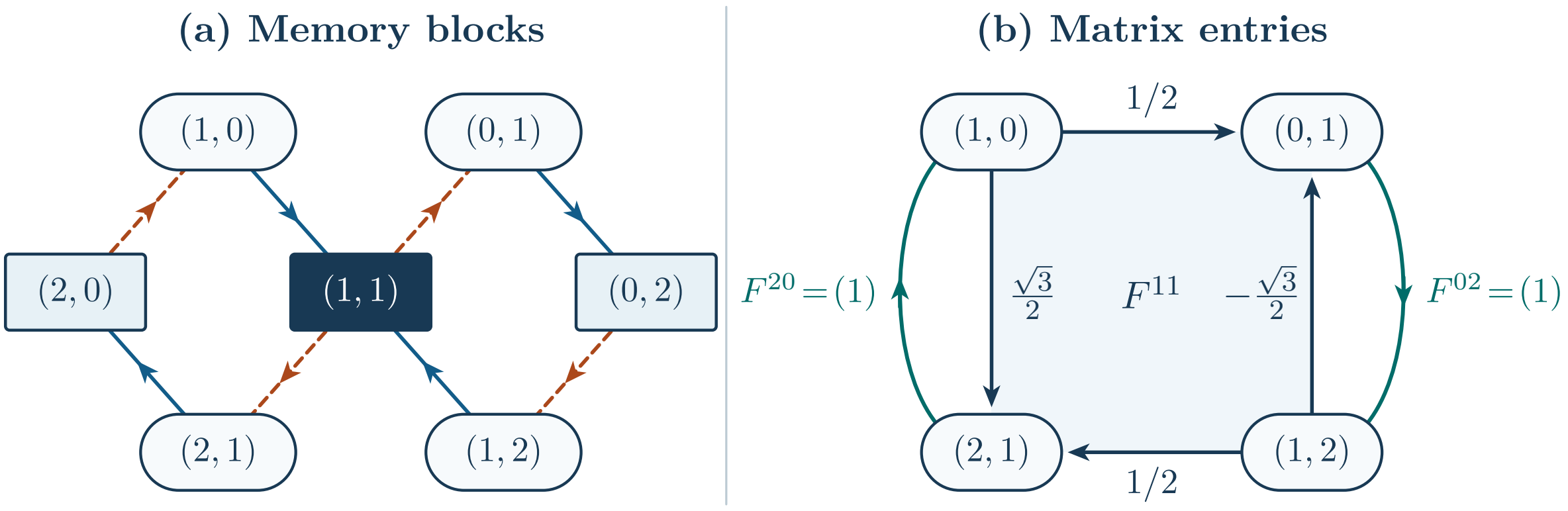}\par
\caption{The \(m=1\) blocks for \(n=1\), with connections at different cuts
superposed. (a) Solid blue arrows lead from \((l,R)\) to \((l,r)\) and
dashed orange arrows from \((l,r)\) to \((L,r)\). Low channels
(\(L+R=1\)) lie above the blocks and high channels (\(L+R=3\)) below.
(b) Each path through a block gives one arrow labelled by \(F^{lr}_{LR}\).
The square gives \(F^{11}\) with \(\beta=3/4\). The outer arcs give
the sole entries of \(F^{20}\) and \(F^{02}\).}
\label{fig:diamonds}
\end{figure}

The change of basis acts separately in each memory block.
Figure~\ref{fig:diamonds} shows how successive queries can share a node.
For \(n=1\), the low output \((0,1)\) of block \((1,1)\) can be the
sole input of \((0,2)\) at the next query. A node can also receive
outputs from several blocks, as we show below for \((2,1)\).

\begin{lemma}[Cut constraints]\label{lem:cuts}
Let \(n,k\ge1\) be integers. Suppose a circuit using at most \(k\)
queries implements the channel of \(D_{n}(U^{\dagger})\) on \(V_n\)
exactly and deterministically for every \(U\in\SU\).
In any covariant realization as in Lemma~\ref{lem:covariant}, the
node weights form probability distributions \(w_0,\ldots,w_k\) on the legal
pairs, independent of the input and \(U\), such that
\begin{equation}\label{eq:support}
 \begin{gathered}
 w_0(n,0)=1,\qquad \sum_{L,R}R\,w_k(L,R)\ge n,\\
 w_c(L,R)>0\quad\Longrightarrow\quad R\le c\ \text{ and }\ L\le 2k-n-c
 \qquad(0\le c\le k).
 \end{gathered}
\end{equation}
For each \(0\le c<k\) there are finitely many memory blocks \((l,r)\)
and, for the input channels \(R\) of each block, vectors
\(\ket{\alpha_{c,R}^{lr}}\) in a common finite-dimensional multiplicity
space for that block. At every input and output node they satisfy
\begin{equation}\label{eq:weights}
 \begin{aligned}
 w_c(l,R)&=\sum_r\nrm{\ket{\alpha_{c,R}^{lr}}}^2,\\
 w_{c+1}(L,r)&=\sum_l\left\|\sum_R F^{lr}_{LR}
     \ket{\alpha_{c,R}^{lr}}\right\|^2 ,
 \end{aligned}
\end{equation}
where the sums include only the channels in Eq.~\eqref{eq:channels},
empty sums are zero, and \(F^{lr}\) is given by Eq.~\eqref{eq:F}.
The \emph{weight of the block} \((l,r)\) is the sum of the input
contributions assigned to that block. It equals the sum of the output
contributions from the same block,
\begin{equation}\label{eq:blockweight}
 \sum_R\nrm{\ket{\alpha_{c,R}^{lr}}}^2
 =\sum_L\left\|\sum_R F^{lr}_{LR}\ket{\alpha_{c,R}^{lr}}\right\|^2 .
\end{equation}
\end{lemma}

\begin{proof}
Choose any realization satisfying Eq.~\eqref{eq:intertwine} and take the weights
in Eq.~\eqref{eq:node}. Since they are independent of \(U\), we can
compute them at \(U=I\). The initial data carry the label \((n,0)\),
which the first known isometry preserves. At cut \(c<k\), use the
multiplicity basis induced by the blocks of \(\mathcal A_{c+1}\)
and their input couplings. This choice leaves the node weights
unchanged and gives the orthogonal sum
\[
 \ket{\alpha_c(l,R)}
 =\bigoplus_{r:\,R=r\pm1}\ket{\alpha_{c,R}^{lr}}
\]
over the blocks present at this slot, giving the first equality in
Eq.~\eqref{eq:weights}. Within one block the input vectors add coherently
in each output row by Eq.~\eqref{eq:trees}. Different blocks contributing
to \((L,r)\) have orthogonal memory components, so their squared norms
add. The next known isometry preserves this sum, giving the second
equality in Eq.~\eqref{eq:weights}. Orthogonality of \(F^{lr}\) gives
Eq.~\eqref{eq:blockweight}.

For example, take \(n=1\) as in Fig.~\ref{fig:diamonds}. The node
\((2,1)\) receives the high output of \((1,1)\) and the sole output
of the \(m=2\) block \((3,1)\) outside the figure. Thus
\[
 w_{c+1}(2,1)=
 \left\|\frac{\sqrt3\ket{\alpha_{c,0}^{11}}+\ket{\alpha_{c,2}^{11}}}{2}
 \right\|^2+\nrm{\ket{\alpha_{c,2}^{31}}}^2 ,
\]
with absent contributions set to zero.

Every positive output weight requires a block with positive input
weight, and the right label of any input to that block differs by one
from the right output label. Starting from \(R=0\) gives \(R\le c\)
at cut \(c\).

To bound both the mean of \(R\) and the support of \(L\) at the final
cut, we compute the conditional law of \(R\) given \(L\). The environment
state may depend on \(U\), but we can evaluate the weights at \(U=I\),
where exactness gives
\[
 W_{\mathcal P}^{\mathcal F}(I)=I_{V_n}\otimes\ket{\zeta(I)}
\]
for a unit vector \(\ket{\zeta(I)}\) in \(\mathcal A_{k+1}\). Indeed, applying
the isometry to half of a maximally entangled state leaves the data
and reference in their original pure state. The joint output therefore
factors, and comparing the reference coefficients gives the same
environment vector for every input. Substituting in
Eq.~\eqref{eq:diagonal} yields
\(D_{\mathcal A_{k+1}}(\mathfrak g,\mathfrak g)\ket{\zeta(I)}=\ket{\zeta(I)}\).
Only sectors \(V_L\otimes V_L\) of the environment contain an invariant
vector for the diagonal subgroup. Condition on a left label \(L\) of
positive weight. The sector projection commutes with the diagonal action.
After tracing out the left and multiplicity factors, the state on the
right \(V_L\) commutes with every \(D_{L}(\mathfrak g)\), so it equals
\(I_{V_L}/(L+1)\) by Schur's lemma.

The data carry only the right action. Since the weights are input
independent, take the data state to be \(I_{V_n}/(n+1)\). The data
and environment are in a product state at \(U=I\), so the conditional
state on \(V_n\otimes V_L\) is maximally mixed. Each allowed \(V_R\)
occurs once and has dimension \(R+1\), giving
\[
 \Pr_{w_k}(R\mid L)=\frac{R+1}{(n+1)(L+1)},\qquad
 R=|n-L|,|n-L|+2,\ldots,n+L .
\]
The allowed labels are symmetric about \(R_{\rm mid}=\max(n,L)\).
Hence \(\sum_R(R-R_{\rm mid})=0\) over this range and
\[
 \mathbb E_{w_k}[R\mid L]-R_{\rm mid}
 =\frac{\sum_R(R-R_{\rm mid})(R+1)}{(n+1)(L+1)}
 =\frac{\sum_R(R-R_{\rm mid})^2}{(n+1)(L+1)}\ge0 .
\]
Averaging over \(L\) gives the mean bound in Eq.~\eqref{eq:support}.

For each such \(L\), the label \(R=n+L\) occurs with positive
conditional probability, so \(n+L\le k\). If \(w_c(L,R)>0\) at an
earlier cut, Eq.~\eqref{eq:weights} gives a positive-weight block
with \(l=L\). By Eq.~\eqref{eq:blockweight} at least one of its outputs
has positive weight, so \(w_{c+1}(L',r)>0\) for some \(L'=L\pm1\).
Applying \(L\le L'+1\) backward from cut \(k\) gives
\(L\le k-n+(k-c)\).
\end{proof}

\section{Proof of the Lower Bound}\label{sec:lower}

\subsection{Mean Height}\label{sec:mean}

Since the target channel depends on \(U\) for \(n\ge1\), at least
one query is necessary. Restrict an exact deterministic inversion circuit using at most \(k\) queries to \(V_n\)
and take the \(k\)-slot covariant realization of Lemma~\ref{lem:covariant}.
By Lemma~\ref{lem:cuts}, the final mean of \(R\)
is at least \(n\) even if the final environment depends on \(U\).
Since \(R\le k\) on the final support, we have
\[
 n\le\sum_{L,R} R\,w_k(L,R)\le k .
\]
To strengthen this bound, we assign a corrected height \(h_c(L,R)\) to each
legal pair at cut \(c\) of the full circuit so that its mean with respect to \(w_c\),
\begin{equation}\label{b:mean}
 h_c^w=\sum_{L,R}w_c(L,R)h_c(L,R),
\end{equation}
increases at each query but ends at a value bounded in terms of \(k-n\).
We use the harmonic numbers
\begin{equation}\label{b:harmonic}
 \LN(d)=\sum_{i=1}^d\frac1i\quad(d\in\mathbb Z_{\ge0}),\qquad \LN(0)=0 .
\end{equation}

By Eqs.~\eqref{eq:weights} and~\eqref{eq:blockweight}, each block of
positive weight in slot \(c+1\) has a node of positive weight on each side.
Equation~\eqref{eq:support} therefore gives \(l\le2k-n-c\) at the input
and \(r\le c+1\) at the output. Recall that \(m=(l+r+1-n)/2\)
is a nonnegative integer. For \(m\ge1\), substituting these bounds
into Eq.~\eqref{eq:beta} gives \(\beta/m\ge\Delta\tlb(c)\), where we set
\(\tlb(0)=0\) and define
\begin{equation}\label{b:time}
 \begin{aligned}
 \Delta\tlb(c)&:=\tlb(c+1)-\tlb(c)
 =\frac{n}{(c+2)(2k-n-c+1)}\\
 &=\frac{n}{2k-n+3}
   \left(\frac1{c+2}+\frac1{2k-n-c+1}\right)
 \qquad(0\le c<k).
 \end{aligned}
\end{equation}
For \(m\ge1\), Lemma~\ref{b:onequery} combines this estimate with the
projection identity~\eqref{eq:square} to show that the conditional mean
of the raw height in Eq.~\eqref{b:raw} increases by at least
\(\tfrac12\Delta\tlb(c)\). For \(m=0\), \(\beta=0\) and the increase is \(2\).
Thus \(\tfrac12\Delta\tlb(c)\) is the contribution of query \(c+1\)
to the baseline \(B=\tfrac12\tlb(k)\) in Eq.~(16) of the main text.

Summing Eq.~\eqref{b:time} over \(0\le c<k\) gives denominators \(2,\ldots,k+1\) and
\(2k-n+1,\ldots,k-n+2\), respectively. Thus, uniformly for \(0\le k-n\le2\ln n\),
\begin{equation}\label{b:total}
 \begin{aligned}
 \tlb(k)
 &=\frac{n}{2k-n+3}
 \bigl[\LN(k+1)-1+\LN(2k-n+1)-\LN(k-n+1)\bigr]\\
 &=2\ln n-\ln(k-n+1)+O(1),
 \end{aligned}
\end{equation}
where \(\LN(d)=\ln(d+1)+O(1)\) and \(n/(2k-n+3)=1+O((\ln n)/n)\).

The bound \(B\) treats the queries separately. Since consecutive
queries share \(w_c\) at their common cut, any correction to the height
at that cut enters the two mean increments with opposite signs. We use
this freedom to raise the initial height by the cube-root term while
preserving the lower bound on each increment.

\begin{lemma}[Mean height]\label{b:height}
For all sufficiently large \(n\) and every integer \(k\) with
\(0\le k-n\le2\ln n\), there are real functions \(h_0,\ldots,h_k\)
on the legal pairs, depending only on \(n,k\), such that every family
of probability distributions \(w_0,\ldots,w_k\) on these pairs satisfying
Eq.~\eqref{eq:support} and admitting the block decompositions in
Eq.~\eqref{eq:weights} with the channel conventions stated there obeys
\[
 \begin{gathered}
 h_0^w=\tfrac13(\ln n)^{1/3}+O(1),\qquad h_k^w\le k-n+\LN(k-n),\\
 h_{c+1}^w-h_c^w\ge\tfrac12\Delta\tlb(c)
 \qquad(0\le c<k).
 \end{gathered}
\]
The \(O(1)\) term is uniform in \(k\) and the weights.
The proof is in Appendix~\ref{sec:heightproof}.
\end{lemma}

\begin{proof}[Proof of Eq.~\eqref{eq:lower}]
Take \(k=Q(n)\ge1\). If \(k-n>2\ln n\), Eq.~\eqref{eq:lower} follows since
its right-hand side is \(n+\ln n+o(\ln n)\). Otherwise, Lemma~\ref{b:height} gives
\[
 k-n+\LN(k-n)\ge h_k^w
 = h_0^w+\sum_{c=0}^{k-1}(h_{c+1}^w-h_c^w)
 \ge h_0^w+\tfrac12\tlb(k).
\]
Substituting the initial height, Eq.~\eqref{b:total} and
\(\LN(k-n)=\ln(k-n+1)+O(1)\) gives Eq.~(18) of the main text,
\[
 k-n\ge\ln n+\tfrac13(\ln n)^{1/3}-\tfrac32\ln(k-n+1)-O(1).
\]
Since \(k-n\le2\ln n\), we have \(\ln(k-n+1)\le\ln\ln n+O(1)\).
\end{proof}

\subsection{Local Estimates}\label{sec:local}

We first prove a conditional mean increase of at least
\(\tfrac12\Delta\tlb(c)\) for the raw height
\begin{equation}\label{b:raw}
 h_c^{(0)}(L,R)=c-R+\LN\!\left(\frac{L+R-n}{2}\right).
\end{equation}
On the support of \(w_c\), \(c-R\) measures the shortfall from the bound
\(R\le c\) in Eq.~\eqref{eq:support}. The harmonic term distinguishes
the low and high channels.
The raw height starts at \(h_0^{(0)}(n,0)=0\).
On the two rows of the walk, it equals the lag at the corresponding
local cut plus the entrance overhead, as shown in Eq.~\eqref{eq:heightU}.

In block \((l,r)\) of slot \(c+1\), let \(\ket R\) and \(\ket L\) denote the
standard basis vectors in the input and output path coordinates, respectively.
Define the block vector
and, when it is nonzero, the normalized expectation of an operator \(X\)
on the tensor product of the input path and multiplicity spaces by
\begin{equation}\label{b:conditional}
 \ket{\phi_{lr}}=\sum_R\ket R\otimes\ket{\alpha_{c,R}^{lr}},
 \qquad
 \av{X}=\frac{\bra{\phi_{lr}}X\ket{\phi_{lr}}}{\nrm{\ket{\phi_{lr}}}^2}.
\end{equation}
We suppress \(c\) in \(\ket{\phi_{lr}}\). By Eq.~\eqref{eq:blockweight},
the denominator \(\nrm{\ket{\phi_{lr}}}^2\) is the total weight of the
block on either side of the query.
In input coordinates, omitting the identity on multiplicities, we have
\(\pin=\ket{r+1}\bra{r+1}\) if the high input exists and
\(\pout=(F^{lr})^\dagger\ket{l+1}\bra{l+1}F^{lr}\) if the high output exists.
Each missing high channel gives the zero projection.
Thus the fractions of the block's weight in the high input and output
channels are \(p_{\mathrm{in}}=\av{\pin}\) and \(p_{\mathrm{out}}=\av{\pout}\),
respectively.

For real or complex functions \(f_c\) on the legal pairs, define
\(\Delta f\) in each block of positive weight as the conditional output
mean of \(f_{c+1}\) minus the conditional input mean of \(f_c\).
Clearing the common denominator gives
\begin{equation}\label{b:delta}
 \nrm{\ket{\phi_{lr}}}^2\Delta f
 =\sum_L f_{c+1}(L,r)
   \left\|\sum_R F^{lr}_{LR}\ket{\alpha_{c,R}^{lr}}\right\|^2
 -\sum_R f_c(l,R)\nrm{\ket{\alpha_{c,R}^{lr}}}^2 .
\end{equation}
In particular, for \(f_c(L,R)=\tlb(c)\) we have \(\Delta f=\Delta\tlb(c)\)
in every such block. We omit the argument \(c\) of \(\Delta\tlb\) when
the cut is fixed.

\begin{lemma}\label{b:onequery}
Let \(k\ge n\ge1\) and \(0\le c<k\) be integers. Fix any nonempty block
\((l,r)\) with \(l\le2k-n-c\) and \(r\le c+1\).
Choose vectors \(\ket{\alpha_{c,R}^{lr}}\), not all zero, in a common
finite-dimensional multiplicity space, one for each input channel.
Use \(\sum_R F^{lr}_{LR}\ket{\alpha_{c,R}^{lr}}\) as the output vector
in channel \(L\). Then the excess \(e=\Delta h^{(0)}-\tfrac12\Delta\tlb\)
is nonnegative. With \(m=(l+r+1-n)/2\), we have
\begin{align}
 m\ne1:\qquad &\Delta\tlb\le4e,\qquad \Delta h^{(0)}\le3e ,\label{b:excess}\\
 m=1:\qquad &\bigl|z\av{\pout-\pin}\bigr|\le e/2+z^2\Delta\tlb
 \qquad(z\in\mathbb R,\ |z|\le1/2).\label{b:difference}
\end{align}
\end{lemma}

\begin{proof}
We compute the relative height of each channel by subtracting the same
reference value \(h_{\rm ref}\) on both sides of the block. When \(m=0\),
only the high channels exist, both on \(L+R=n\).
As \(R\) drops from \(r+1\) to \(r\), the cut index increases by one.
With \(h_{\rm ref}=c-r-1\), their relative
heights are \(0\) at the input and \(2\) at the output, so
\(\Delta h^{(0)}=2\).

For \(m\ge1\), take \(h_{\rm ref}=c-r+1+\LN(m-1)\), the common height of
the low channels whenever present. The label sum is \(n+2m-2\) on a low
channel and \(n+2m\) on a high channel. Hence the harmonic term increases
by \(1/m\) from low to high, while the term \(c-R\) decreases by \(2\)
on the input side alone. Substitution into Eq.~\eqref{b:raw} gives
\begin{equation}\label{b:relative}
 \begin{array}{c|cc}
   &\text{low}&\text{high}\\ \hline
   \text{input at }c     &0&-2+1/m\\
   \text{output at }c+1  &0&1/m
 \end{array}
 \qquad
 \Delta h^{(0)}
 =\left(2-\frac1m\right)p_{\mathrm{in}}+\frac1mp_{\mathrm{out}}.
\end{equation}
Only existing channels contribute. At \(m=\min(l,r)+1\),
Lemma~\ref{lem:recouple} gives \(\beta=1\) and only one channel on
each side, with \((p_{\mathrm{in}},p_{\mathrm{out}})=(1,0)\) or \((0,1)\).
Applying the triangle inequality to
\((\pout-\pin)\ket{\phi_{lr}}\) and using Eq.~\eqref{eq:square} gives
\(\sqrt{\beta}\le\sqrt{p_{\mathrm{in}}}+\sqrt{p_{\mathrm{out}}}\).
Weighted Cauchy--Schwarz bounds the square of the right-hand side
by \([(2-1/m)^{-1}+m]\Delta h^{(0)}\), giving Eq.~(15) of the main text.

Varying the relative weights of the projections gives both the
lower bound on \(\Delta h^{(0)}\) and the estimate on
\(p_{\mathrm{out}}-p_{\mathrm{in}}\) for \(m=1\).
For \(0\le u\le1\), idempotence of
the projections and Eq.~\eqref{eq:square} give
\begin{equation}\label{b:projections}
 \begin{aligned}
 (1-u)\av{\pin}+u\av{\pout}
 -\av{\bigl((1-u)\pin+u\pout\bigr)^2}
 &=u(1-u)\av{(\pout-\pin)^2}\\
 &=u(1-u)\beta .
 \end{aligned}
\end{equation}
The subtracted square has nonnegative expectation. Taking \(u=1/(2m)\)
and multiplying by \(2\), we obtain
\[
 \Delta h^{(0)}
 \ge\left(1-\frac1{2m}\right)\frac{\beta}{m}
 =\left(1-\frac1{2m}\right)\frac{n+1+m}{(l+1)(r+1)}
 \ge\left(1-\frac1{2m}\right)\Delta\tlb ,
\]
where we used Eq.~\eqref{eq:beta} and the assumed bounds on \(l,r\).
Since both denominators in the sum in Eq.~\eqref{b:time} are at least
\(2\) and \(n/(2k-n+3)\le1\), we have \(0<\Delta\tlb\le1\).
Thus \(e\ge0\) in all cases. For \(m\ge2\) and also for \(m=0\),
\(\Delta h^{(0)}\ge3\Delta\tlb/4\), at least \(3/2\) times the
baseline contribution \(\Delta\tlb/2\) of this query. Hence \(e\ge\Delta\tlb/4\)
and \(\Delta h^{(0)}=e+\Delta\tlb/2\le3e\).

For \(m=1\), Eq.~\eqref{b:relative} gives
\(\Delta h^{(0)}=\av{\pin}+\av{\pout}\), and \(\beta\ge\Delta\tlb\).
Taking \(u=1/2\pm z\) in Eq.~\eqref{b:projections} and using the smaller
of the two weighted means gives
\[
 \tfrac12\Delta h^{(0)}-\bigl|z\av{\pout-\pin}\bigr|
 \ge (1/4-z^2)\Delta\tlb .
\]
Substitute \(\Delta h^{(0)}=e+\Delta\tlb/2\) to obtain
Eq.~\eqref{b:difference}.
\end{proof}

To obtain Eq.~(19) of the main text, let \(\rho_c\) be the total weight
of blocks with \(m\ne1\) in slot \(c+1\). Sum \(\Delta\tlb(c)\le4e\)
from Eq.~\eqref{b:excess} over these blocks with weights
\(\nrm{\ket{\phi_{lr}}}^2\), omitting blocks of zero weight. Including the \(m=1\) blocks on
the right can only increase the sum, since \(e\ge0\). Dividing by two gives
\[
 \frac{\Delta\tlb(c)}{2}\rho_c\le 2\left(\mathbb E_{w_{c+1}}h_{c+1}^{(0)}-\mathbb E_{w_c}h_c^{(0)}-\frac{\Delta\tlb(c)}2\right).
\]
Here Eq.~\eqref{eq:weights} turns the weighted sum of the conditional
gains into the difference of the two node means. Summing over \(c\)
and dividing by \(B\) gives
\[
 \frac1B\sum_{c=0}^{k-1}\frac{\Delta\tlb(c)}2\,\rho_c\le\frac{\mathbb E_{w_k}h_k^{(0)}-B}{B/2}\le\frac{k-n+\LN(k-n)-B}{B/2}.
\]
The last inequality uses the final height estimate in
Eq.~\eqref{b:end} below. For \(k=n+\ln n+O((\ln n)^{1/3})\),
Eq.~\eqref{b:total} gives \(B=\ln n+O(\ln\ln n)\), so the weighted
fraction is \(O((\ln n)^{-2/3})\).

\subsection{Proof of Lemma~\texorpdfstring{\ref{b:height}}{B.1}}\label{sec:heightproof}

For \(0\le k-n\le2\ln n\) we correct \(h_c^{(0)}\) so as to add
\(\tfrac13(\ln n)^{1/3}+O(1)\) at the initial cut without increasing
the final height, while retaining the lower bound
\(\tfrac12\Delta\tlb(c)\) on each increment. We use a complex function whose amplitude on the row
\(L+R=n\) decreases from \(8\) to zero. We choose the scale
\(\omega\) so that the cubic errors \(\omega^3\Delta\tlb(c)\) in
Lemma~\ref{b:increment} sum to \(2\). Set
\[
 \omega=\left(\frac{2}{\tlb(k)}\right)^{1/3}{}=B^{-1/3},\qquad
 s_c=1+\omega^3\tlb(c),\qquad
 \kappa^{\mathrm L}=\arctan(2\omega).
\]
Then \(s_0=1\), \(s_k=3\), and Eq.~\eqref{b:total} gives
\(\omega^{-1}=(\ln n)^{1/3}+O((\ln\ln n)/(\ln n)^{2/3})\).
Take \(n\) large enough that \(0<\omega\le1\). Define
\begin{equation}\label{b:phi}
 \Phi_c(L,R)=
 \mathrm e^{\ii\kappa^{\mathrm L} h_c^{(0)}(L,R)-\ii\omega\tlb(c)}
 \begin{cases}
 (9-s_c^2-2\ii s_c\omega^2)/\cos\kappa^{\mathrm L},& L+R=n+2,\\
 9-s_c^2,& L+R\ne n+2 .
 \end{cases}
\end{equation}
For \(m=1\), the high channels lie on the exceptional row \(L+R=n+2\)
and have heights \(-1\) and \(1\) relative to \(h_{\rm ref}=c-r+1\).
Hold \(s_c,\tlb(c)\) fixed
and remove the common phase
\(\mathrm e^{\ii\kappa^{\mathrm L}h_{\rm ref}-\ii\omega\tlb(c)}\).
By the identity
\(\mathrm e^{\pm\ii\kappa^{\mathrm L}}/\cos\kappa^{\mathrm L}=1\pm2\ii\omega\),
the term \(-2\ii s_c\omega^2\) contributes \(-4s_c\omega^3\) to the real
part at the high input and \(4s_c\omega^3\) at the high output.
For these real contributions, subtracting the conditional input mean
from the conditional output mean gives
\[
 4s_c\omega^3\av{\pout+\pin}
 =4s_c\omega^3\Delta h^{(0)}
 =2s_c\omega^3\Delta\tlb+4s_c\omega^3e .
\]
The first term cancels the first-order decrease in \(9-s_c^2\) as
\(s_c\) increases by \(\omega^3\Delta\tlb\).

\begin{lemma}[Increment estimate]\label{b:increment}
Let \(n\) be sufficiently large and \(0\le k-n\le2\ln n\).
For every \(0\le c<k\) and every block and choice of vectors as in
Lemma~\ref{b:onequery}, let \(e=\Delta h^{(0)}-\tfrac12\Delta\tlb(c)\).
Then the conditional increment of \(\Phi\) in Eq.~\eqref{b:delta} satisfies
\[
 |\Delta\Phi|\le(18\omega+656\omega^2)e+\omega^3\Delta\tlb(c)
       +51\omega^2[\Delta\tlb(c)]^2 .
\]
\end{lemma}

To offset the errors in Lemma~\ref{b:increment} (proved in
Appendix~\ref{sec:incrementproof}), set
\begin{equation}\label{b:corrected}
 h_c=h_c^{(0)}+
 \frac{\operatorname{Re}\Phi_c-(3-s_c)
 -51\omega^2\bigl[1+\sum_{i=c}^{k-1}[\Delta\tlb(i)]^2\bigr]}
 {18\omega+656\omega^2}.
\end{equation}
The denominator reduces the first error bound to \(e\).
The increments of \(-(3-s_c)\) and the negative tail sum offset the
other two errors. At \(c=k\) the sum is empty and the constant subtraction
\(51\omega^2\) bounds the residual contribution from the exceptional row.

\begin{proof}[Proof of Lemma~\ref{b:height}]
We first check the endpoints of Eq.~\eqref{b:corrected}. The two
denominator sequences in Eq.~\eqref{b:time} each have distinct entries
at least \(2\). Thus \((x+y)^2\le2x^2+2y^2\) gives
\[
 \sum_{i=0}^{k-1}[\Delta\tlb(i)]^2
 \le4\sum_{d=2}^{\infty}d^{-2}=O(1).
\]
The initial weight is concentrated at \((n,0)\), where
\(h_0^{(0)}=0\) and \(\Phi_0=8\). It follows that
\begin{equation}\label{b:start}
 h_0^w=\frac{8-2-O(\omega^2)}{18\omega+656\omega^2}
 =\frac1{3\omega}+O(1)=\tfrac13(\ln n)^{1/3}+O(1).
\end{equation}
At \(c=k\), since \(s_k=3\) and \(1/\cos\kappa^{\mathrm L}=\sqrt{1+4\omega^2}\le3\),
we have \(|\Phi_k|\le18\omega^2\), so \(h_k\le h_k^{(0)}\).
On the final support \(R-L\le n\) and \(L\le k-n\) by
Eqs.~\eqref{eq:legal} and~\eqref{eq:support}. Thus
\((L+R-n)/2\le L\le k-n\), and the final mean of \(R\) gives
\begin{equation}\label{b:end}
 h_k^w{}\le\mathbb E_{w_k}h_k^{(0)}\le k-\sum_{L,R}R\,w_k(L,R)+\LN(k-n)
 \le k-n+\LN(k-n).
\end{equation}

Now fix \(0\le c<k\). As shown in Appendix~\ref{sec:mean}, every block of
positive weight satisfies the label bounds of Lemma~\ref{b:onequery}.
As \(s_{c+1}-s_c=\omega^3\Delta\tlb\) and the sum in
Eq.~\eqref{b:corrected} loses its first term \((\Delta\tlb)^2\),
Lemma~\ref{b:increment} and \(\operatorname{Re}\Delta\Phi\ge-|\Delta\Phi|\)
give, within each such block,
\[
 \Delta h=\Delta h^{(0)}+
 \frac{\operatorname{Re}\Delta\Phi+\omega^3\Delta\tlb+51\omega^2(\Delta\tlb)^2}
      {18\omega+656\omega^2}
 \ge \Delta h^{(0)}-e=\tfrac12\Delta\tlb .
\]
Summing Eq.~\eqref{b:delta} with \(f=h\) recovers the node weights
by Eq.~\eqref{eq:weights}, so
\[
 h_{c+1}^w-h_c^w
 =\sum_{l,r:\,\nrm{\ket{\phi_{lr}}}>0}\nrm{\ket{\phi_{lr}}}^2(\Delta h)_{lr}
 \ge\tfrac12\Delta\tlb(c)\sum_{l,r}\nrm{\ket{\phi_{lr}}}^2
 =\tfrac12\Delta\tlb(c).
\]
This proves all three bounds.
\end{proof}

To recover Eq.~(17) of the main text, apply the same summation
to \(\Phi\). The weighted increments telescope by
Eq.~\eqref{eq:weights}, and the total excess is
\(\mathbb E_{w_k}h_k^{(0)}-B\). Since \(\omega^3\tlb(k)=2\)
and \(\sum_c[\Delta\tlb(c)]^2=O(1)\), Lemma~\ref{b:increment} gives
\[
 8-O(\omega^2)\le\bigl|8-\mathbb E_{w_k}\Phi_k\bigr|\le 2+(18\omega+656\omega^2)(\mathbb E_{w_k}h_k^{(0)}-B)+O(\omega^2).
\]

\subsection{Proof of Lemma~\texorpdfstring{\ref{b:increment}}{B.3}}\label{sec:incrementproof}

Fix a block as in Lemma~\ref{b:onequery}. In the output mean of
Eq.~\eqref{b:phi}, keep the output probabilities and \(h_{c+1}^{(0)}(L,r)\),
replacing only \(\tlb(c+1),s_{c+1}\) by \(\tlb(c),s_c\).
This splits \(\Delta\Phi\) into a change of parameters and a change of basis.
The change of basis contributes a multiple of \(\Delta h^{(0)}=e+\tfrac12\Delta\tlb\).
Its \(\tfrac12\Delta\tlb\) term cancels the leading parameter change.
We bound the rest by Eq.~\eqref{b:difference} for \(m=1\) and Eq.~\eqref{b:excess} otherwise.

Use the same reference height on both sides of the block,
\(h_{\rm ref}=c-r-1\) for \(m=0\) and
\(h_{\rm ref}=c-r+1+\LN(m-1)\) for \(m\ge1\).
Divide all channel values by the common phase
\(\mathrm e^{\ii\kappa^{\mathrm L}h_{\rm ref}-\ii\omega\tlb(c)}\),
which leaves the modulus of the increment unchanged.
Write \(y\) for the raw height minus \(h_{\rm ref}\).
By Eq.~\eqref{b:relative} and the
\(m=0\) case, \(y\le0\) at the input and \(y\ge0\) at the output,
with \(|y|\le2\). Thus the two conditional means of \(|y|\) sum to
\(\Delta h^{(0)}\).

Put \(s=s_c\) and \(a=9-s^2\). At fixed parameters Eq.~\eqref{b:phi}
assigns the value \(a\,\mathrm e^{\ii\kappa^{\mathrm L} y}\) to each
channel, with an additional \(E(s)\,\mathrm e^{\ii\kappa^{\mathrm L} y}\)
on the row \(L+R=n+2\), where
\[
 E(s)=(9-s^2)(1/\cos\kappa^{\mathrm L}-1)-2\ii s\omega^2/\cos\kappa^{\mathrm L}.
\]
This row is high for \(m=1\) and low for \(m=2\) by Lemma~\ref{lem:recouple} (Fig.~\ref{fig:overlap}).

\par\medskip\noindent
\begin{minipage}{\linewidth}
\makeatletter\def\@captype{figure}\makeatother
\centering
\input{appendix/figures/overlap}\par
\caption{Available input channels of two memory blocks for \(n=4\).
The node \((2,4)\) is the high input of \((2,3)\) and the low input of
\((2,5)\). Its raw height is \(c-3\).
By Eq.~\eqref{b:relative}, its relative height is \((c-3)-(c-2)=-1\) in
\((2,3)\) and \((c-3)-(c-3)=0\) in \((2,5)\). After removal of the common
phase in each block, the extra terms are \(E(s)\mathrm e^{-\ii\kappa^{\mathrm L}}\)
and \(E(s)\), respectively.}\label{fig:overlap}
\end{minipage}\par
For \(1\le s\le3\), the bound
\(1/\cos\kappa^{\mathrm L}=\sqrt{1+4\omega^2}\le1+2\omega^2\le3\) gives
\[
 |E(s)|\le(8\cdot2+6\cdot3)\omega^2=34\omega^2,\qquad
 |E'(s)|\le(6\cdot2+2\cdot3)\omega^2=18\omega^2 .
\]

\subhead{Change of parameters}
On the output side, \(\tlb(c)\) increases by \(\Delta\tlb\) and \(s\)
by \(\omega^3\Delta\tlb\). In the coefficient common to all channels,
expand \(9-(s+\omega^3\Delta\tlb)^2=a-2s\omega^3\Delta\tlb-\omega^6(\Delta\tlb)^2\).
After subtracting the linear terms, the mixed term is
\(-2s\omega^3\Delta\tlb(\mathrm e^{-\ii\omega\Delta\tlb}-1)\).
Its modulus is at most \(2s\omega^4(\Delta\tlb)^2\) by
\(|\mathrm e^{-\ii x}-1|\le|x|\). Together with
\(|\mathrm e^{-\ii x}-1+\ii x|\le x^2/2\), this gives
\begin{align*}
 &\left|\mathrm e^{-\ii\omega\Delta\tlb}[9-(s+\omega^3\Delta\tlb)^2]-a
                  +(\ii\omega a+2s\omega^3)\Delta\tlb\right|\\
 &\qquad\le (a\omega^2/2+2s\omega^4+\omega^6)(\Delta\tlb)^2
 \le11\omega^2(\Delta\tlb)^2 .
\end{align*}
The remainder multiplies the output mean of \(\mathrm e^{\ii\kappa^{\mathrm L}y}\),
whose modulus is at most one. In the linear term, replacing this mean by
\(1\) costs at most \(14\omega\Delta\tlb\,\kappa^{\mathrm L}\Delta h^{(0)}\).
Indeed, \(|\ii\omega a+2s\omega^3|\le14\omega\),
\(|\mathrm e^{\ii\kappa^{\mathrm L}y}-1|\le\kappa^{\mathrm L}|y|\), and
the output mean of \(|y|\) is at most \(\Delta h^{(0)}\).
Using \(\kappa^{\mathrm L}\le2\omega\), we incur an error of at most
\[
 11\omega^2(\Delta\tlb)^2+28\omega^2\Delta\tlb\,\Delta h^{(0)}
 \le28\omega^2 e+25\omega^2(\Delta\tlb)^2
\]
when replacing this contribution by \(-(\ii\omega a+2s\omega^3)\Delta\tlb\).
Here \(\Delta h^{(0)}=e+\Delta\tlb/2\) and \(\Delta\tlb\le1\).

Since \(1\le s\le s+\omega^3\Delta\tlb=s_{c+1}\le3\), the bound on
\(|E'|\) limits the change in \(E\) to \(18\omega^5\Delta\tlb\), and
the bound on \(|E|\) limits the effect of the phase rotation to
\(34\omega^3\Delta\tlb\). Thus
\[
 |\mathrm e^{-\ii\omega\Delta\tlb}E(s+\omega^3\Delta\tlb)-E(s)|
 \le(18\omega^5+34\omega^3)\Delta\tlb\le52\omega^3\Delta\tlb .
\]
For \(m=1\) the affected output has probability \(\av{\pout}\), so
\(\Delta\tlb\av{\pout}\le\Delta\tlb\,\Delta h^{(0)}
\le e+(\Delta\tlb)^2/2\).
For \(m=2\), the probability of an output on the exceptional row is the
low-channel probability, possibly zero. Hence
\((1-\av{\pout})\Delta\tlb\le\Delta\tlb\le4e\) by Eq.~\eqref{b:excess}.
The extra error is therefore bounded by
\[
 52\omega^3\bigl(4e+(\Delta\tlb)^2/2\bigr)
 \le208\omega^2 e+26\omega^2(\Delta\tlb)^2 .
\]
In total the change of parameters differs from
\(-(\ii\omega a+2s\omega^3)\Delta\tlb\) by at most
\(236\omega^2 e+51\omega^2(\Delta\tlb)^2\).

\subhead{Change of basis for \(m=1\)}
The low-channel value at fixed parameters is \(a\). Both conditional
distributions have total mass one. Subtracting \(a\) from every channel
value therefore leaves the difference of means unchanged, even if a low
channel is absent. The remaining high-channel values are
\[
 (a+E(s))\mathrm e^{\pm\ii\kappa^{\mathrm L}}-a
 =-2\ii s\omega^2\pm(2\ii\omega a+4s\omega^3)
\]
with the plus sign at the output. By Eq.~\eqref{b:relative}, the
difference of means is
\[
 (2\ii\omega a+4s\omega^3)\Delta h^{(0)}
 -2\ii s\omega^2\av{\pout-\pin}.
\]
Adding the leading term of the parameter change replaces
\(\Delta h^{(0)}\) by \(e\), since
\[
 (2\ii\omega a+4s\omega^3)\Delta h^{(0)}
 -(\ii\omega a+2s\omega^3)\Delta\tlb
 =(2\ii\omega a+4s\omega^3)e .
\]
In Eq.~\eqref{b:difference} take \(z=\omega/(2s)\le1/2\) and multiply
by \(4s^2\omega\). This yields
\[
 2s\omega^2|\av{\pout-\pin}|\le2s^2\omega e+\omega^3\Delta\tlb .
\]
Since \(2(a+s^2)=18\) and \(4s\omega^3\le12\omega^2\), the combined
terms, excluding the error in the parameter change, have modulus at
most \((18\omega+12\omega^2)e+\omega^3\Delta\tlb\).

\subhead{Change of basis for \(m\ne1\)}
To use the same cancellation with the parameter change, we compare
the increment at fixed parameters with
\((2\ii\omega a+4s\omega^3)\Delta h^{(0)}\).
For \(m\ne1\), the bound \(\Delta h^{(0)}\le3e\) in Eq.~\eqref{b:excess}
controls the cost of including the extra real term.
Since \(0\le2\omega-\kappa^{\mathrm L}
=\int_0^{2\omega}x^2/(1+x^2)\,\mathrm dx\le8\omega^3/3\), we have
\[
 |\mathrm e^{\ii\kappa^{\mathrm L} y}-1-2\ii\omega y|
 \le\tfrac12(\kappa^{\mathrm L})^2 y^2+(2\omega-\kappa^{\mathrm L})|y|
 \le7\omega^2|y|.
\]
In the last step we used \(y^2\le2|y|\) and \(\omega^3\le\omega^2\),
so the coefficient is at most \(4+8/3<7\).
The constant terms cancel between the means. The linear terms give
\(2\ii\omega a\Delta h^{(0)}\), and the sum of the two mean remainders
in absolute value is at most \(8\cdot7\omega^2\Delta h^{(0)}\), since
the two means of \(|y|\) sum to \(\Delta h^{(0)}\).
Including the \(4s\omega^3\) term in the comparison costs at most
\(12\omega^2\Delta h^{(0)}\).

For \(m=2\), \(E(s)\) occurs at \(y=0\) on the low channels.
Its coefficient in the difference of means is
\(\av{(I-\pout)-(I-\pin)}\), even if a low channel is absent.
By Eq.~\eqref{b:relative},
\[
 |\av{\pout-\pin}|\le3\av{\pin}+\av{\pout}=2\Delta h^{(0)} .
\]
The total comparison error for \(m\ne1\) is therefore at most
\[
 (8\cdot7+12+2\cdot34)\omega^2\Delta h^{(0)}
 \le408\omega^2 e
\]
by Eq.~\eqref{b:excess}. As for \(m=1\), the two leading terms sum to
\((2\ii\omega a+4s\omega^3)e\), of modulus at most
\((16\omega+12\omega^2)e\).

Combining both cases with the error in the parameter change gives
\begin{align*}
 |\Delta\Phi|
 &\le18\omega e+\omega^3\Delta\tlb
      +(12+408+236)\omega^2 e+51\omega^2(\Delta\tlb)^2\\
 &=(18\omega+656\omega^2)e+\omega^3\Delta\tlb+51\omega^2(\Delta\tlb)^2 ,
\end{align*}
which proves Lemma~\ref{b:increment}.\hfill\(\square\)

\section{Proof of the Upper Bound}\label{sec:upper}

To prove Eq.~\eqref{eq:upper}, we separate the symmetric subspace \(V_n\)
from the lower-spin sectors using the Schur decomposition
\begin{equation}\label{eq:schur}
 (\mathbb C^2)^{\otimes n}
   =\bigoplus_{\substack{0\le a\le n\\a\equiv n\bmod 2}}V_a\otimes\mathcal M_a,
 \qquad
 \mathopen{(}U^{\dagger}\mathclose{)}^{\otimes n}
   =\bigoplus_{\substack{0\le a\le n\\a\equiv n\bmod 2}}
       D_{a}(U^{\dagger})\otimes I_{\mathcal M_a},
\end{equation}
where \(\mathcal M_a\) is the multiplicity space of the spin-\(a/2\)
representation for this \(n\). In the recursive step, the construction
on \(V_n\) uses two smaller inversion circuits, while all lower-spin
sectors share one circuit on \(n-2\) qubits.

For each \(U\), the sectors recombine coherently if they leave the same
auxiliary state and implement their inversions with a common phase.
For the recursion we restore the initial auxiliary state as in
Ref.~\cite[Definition~9]{GST} and additionally set the phase factor to one. We call a
unitary circuit \(C_n(U)\) \emph{clean} if
\begin{equation}\label{eq:clean}
 C_n(U)(I\otimes\ket{0})=(U^{\dagger})^{\otimes n}\otimes\ket{0}
 \qquad(U\in\SU),
\end{equation}
where \(\ket{0}\) is the all-zero auxiliary state. Let \(q_n\) be the fixed
number of forward queries in \(C_n(U)\) and let \(\delta_n=q_n-n\)
denote its query overhead. For every \(n\ge1\), this construction
gives \(Q(n)\le q_n=n+\delta_n\).
Replacing \(U\) by \(-U\) multiplies the two sides of Eq.~\eqref{eq:clean}
by \((-1)^{q_n}\) and \((-1)^n\), respectively.
The resulting parity condition \(q_n\equiv n\pmod2\) means that \(\delta_n\) is even.

\subsection{The Symmetric Subspace}\label{sec:symmetric}

Recall from Eq.~\eqref{eq:encoding} that only the right factor at each
node depends on \(U\). We prepare the entrance encoding by inverting the right
factors, transform it into the exit encoding and then invert the left factors.
Since \(L+R\ge n\), no node has both labels below \(n/2\).
The following lemma gives a quantum walk from nodes with small \(R\)
to nodes with small \(L\).

\begin{lemma}[Intermediate circuit]\label{lem:middle}
There exist integer-valued functions \(\npq=\npq(n)\) and \(\nfq=\nfq(n)\),
defined for all sufficiently large integers \(n\), such that
\(0<\npq<\nfq\mathrel{\le}2\npq<n\), \(\npq\equiv\nfq\pmod2\),
\(\nfq=O((\ln n)^3)\), and
\begin{equation}\label{eq:gap}
 \nfq-\npq<\ln n+(9\pi^2\ln n)^{1/3}+8 .
\end{equation}
For each such \(n\) there are two isometric encodings
\(\mathcal E_{\mathcal P}(U),\mathcal E_{\mathcal F}(U)\) of \(V_n\)
of the form in Eq.~\eqref{eq:encoding}. In each encoding the multiplicity
vectors are independent of \(U\) and their squared norms sum to one.
There is a single circuit \(\mathcal C(U)\) of known unitaries and \(n-2\npq\)
forward queries such that
\begin{equation}\label{eq:middle}
 \mathcal C(U)\mathcal E_{\mathcal P}(U)=\mathcal E_{\mathcal F}(U)
 \qquad\text{for every } U\in\SU .
\end{equation}
The nodes of positive weight satisfy
\begin{equation}\label{eq:ends}
 \begin{array}{rll}
   \text{at the entrance } \mathcal E_{\mathcal P}(U) & R\le\npq,&R\equiv\npq\pmod2,\\
   \text{at the exit } \mathcal E_{\mathcal F}(U) & L\le\nfq,&L\equiv\nfq\pmod2 .
 \end{array}
\end{equation}
\end{lemma}

We prove Lemma~\ref{lem:middle} in Appendix~\ref{sec:construction},
where we derive the distributions in the weight construction lemma of the main text
and choose relative phases to realize each transition.
The bounds in Eq.~\eqref{eq:ends} let all labels at each end share
one inversion circuit, even in superposition. Let \(N\) count its
data qubits, excluding the labels, bypass registers and work qubits.
We take \(N=\npq\) at the entrance, \(N=\nfq\) at the exit and \(N=n-2\)
for the lower-spin sectors in Section~\ref{sec:collective}.

For \(0\le a\le N\) with \(N-a\) even, we identify \(V_a\) with the
symmetric subspace of the first \(a\) qubits. Known gates controlled
by \(a\) load the data into this subspace and fill the rest with singlets
\(\ket{\Psi^-}=(\ket{01}-\ket{10})/\sqrt2\).
Since \((U\otimes U)\ket{\Psi^-}=(\det U)\ket{\Psi^-}=\ket{\Psi^-}\),
we have the following identity of maps from \(V_a\) to \((\mathbb C^2)^{\otimes N}\).
\begin{equation}\label{eq:load}
 (U^{\dagger})^{\otimes N}\big(I_{V_a}\otimes
       \ket{\Psi^-}^{\otimes(N-a)/2}\big)
   =D_{a}(U^{\dagger})\otimes\ket{\Psi^-}^{\otimes(N-a)/2}.
\end{equation}
Given a clean \(C_N(U)\), apply it once to the loaded register independently
of \(a\), then undo the loading under the same label control.
Equations~\eqref{eq:clean} and~\eqref{eq:load} give \(D_{a}(U^{\dagger})\)
simultaneously for all these labels in \(q_N\) queries.

\begin{figure}[!ht]
\centering
\includegraphics[width=\linewidth]{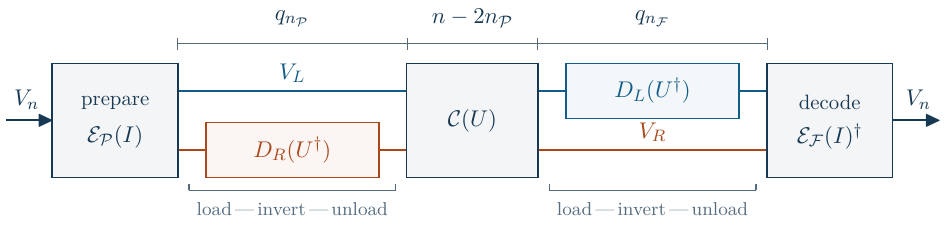}\par
\caption{Inversion on \(V_n\). The upper and lower wires show the left
and right spin factors of each summand in Eq.~\eqref{eq:symmap}.
The labels \(L,R\) range over the entrance support before \(\mathcal C(U)\)
and the exit support afterward. The label and multiplicity registers
are omitted. Each bracket groups the known loading and unloading gates
with one recursive inversion. The numbers above the circuit count
forward queries.}\label{fig:symmetric}
\end{figure}

In Fig.~\ref{fig:symmetric}, the known isometry \(\mathcal E_{\mathcal P}(I)\)
applies the Clebsch--Gordan embeddings and prepares the entrance
multiplicity vectors with their prescribed phases. Taking \(a=R\) and
\(N=\npq\) in Eq.~\eqref{eq:load} supplies the factor
\(D_{R}(U^{\dagger})\) required by Eq.~\eqref{eq:encoding}. This gives the sequence
\begin{equation}\label{eq:symmap}
\begin{aligned}
 \mathcal E_{\mathcal P}(I)
 &\xrightarrow[q_{\npq}]{\ \bigoplus_{L,R}I\otimes D_{R}(U^{\dagger})\otimes I\ }
 \mathcal E_{\mathcal P}(U)
 \xrightarrow[n-2\npq]{\ \mathcal C(U)\ }\mathcal E_{\mathcal F}(U)\\
 &\xrightarrow[q_{\nfq}]{\ \bigoplus_{L,R}D_{L}(U^{\dagger})\otimes I\otimes I\ }
 \mathcal E_{\mathcal F}(I)D_{n}(U^{\dagger})
 \xrightarrow[0]{\ \mathcal E_{\mathcal F}(I)^\dagger\ }D_{n}(U^{\dagger}).
\end{aligned}
\end{equation}
The direct sums run over the entrance and exit supports, respectively,
and the last identity in each summand acts on the multiplicity space.

Since \(\mathcal E_{\mathcal F}(U)\) already includes \(D_{R}(U^{\dagger})\),
we take \(a=L\) and \(N=\nfq\) to supply \(D_{L}(U^{\dagger})\) at the exit.
Recall that Eq.~\eqref{eq:cg} with \(\mathfrak g=U^{\dagger}\) gives
\[
 \big(D_{L}(U^{\dagger})\otimes D_{R}(U^{\dagger})\big)A_n^{L,R}
       = A_n^{L,R}D_{n}(U^{\dagger}).
\]
Thus the same \(D_{n}(U^{\dagger})\) acts before every exit embedding.
Combining the embeddings with the known exit multiplicity vectors,
including their phases, gives exactly \(\mathcal E_{\mathcal F}(I)\).
Decoding with \(\mathcal E_{\mathcal F}(I)^\dagger\) on the image of
\(\mathcal E_{\mathcal F}(I)\) clears the label and multiplicity registers
even when their contents differ from those at the entrance. All known
isometries here extend to unitaries on a common enlarged space.

\subsection{Recursion on the Full Space}\label{sec:collective}

The circuits for \(V_n\) and for the lower-spin sectors must use the
same sequence of query slots. We can match their lengths because their
query counts have the same parity.

\begin{lemma}\label{lem:collective}
Let \(n,\npq,\nfq\) be integers with \(n\ge2\), \(0<\npq<\nfq<n\),
\(2\npq<n\) and \(\npq\equiv\nfq\pmod2\).
Let \(\mathcal E_{\mathcal P}(U)\) and \(\mathcal E_{\mathcal F}(U)\)
be isometric encodings of \(V_n\) of the form in Eq.~\eqref{eq:encoding}.
In each encoding the multiplicity vectors are independent of \(U\)
and their squared norms sum to one. Every entrance node of positive weight
satisfies \(R\le\npq\) and \(R\equiv\npq\pmod2\), and every exit node
of positive weight satisfies \(L\le\nfq\) and \(L\equiv\nfq\pmod2\).
Suppose a single circuit \(\mathcal C(U)\) of known unitaries and
\(n-2\npq\) forward queries realizes Eq.~\eqref{eq:middle} for all \(U\in\SU\).
If for each \(a\in\{\npq,\nfq,n-2\}\) there is a
clean circuit \(C_a(U)\) using \(q_a\equiv a\pmod2\) queries, then
there is a clean circuit on the full \(n\)-qubit space using
\begin{equation}\label{eq:recursion}
 q_n=\max\big\{q_{n-2},\ q_{\npq}+n-2\npq+q_{\nfq}\big\},
 \qquad q_n\equiv n\pmod2 .
\end{equation}
\end{lemma}
\begin{proof}
In the Schur basis of Eq.~\eqref{eq:schur}, retain \(a\) coherently
and leave \(\mathcal M_a\) unchanged. For \(a<n\), we have
\(a\le n-2\) and \(a\equiv n-2\pmod2\), so Eq.~\eqref{eq:load}
with \(N=n-2\) lets all lower spins share \(C_{n-2}(U)\).
For \(a=n\), the two recursive calls and the intervening walk in
Eq.~\eqref{eq:symmap} use \(q_{\npq}+n-2\npq+q_{\nfq}\)
queries in succession.

By hypothesis, \(q_{n-2}\equiv n-2\equiv n\pmod2\) and
\(q_{\npq}+n-2\npq+q_{\nfq}\equiv n+\nfq-\npq\equiv n\pmod2\).
Append the unused slots to the shorter circuit in pairs. For each pair, prepare a
singlet, query its two qubits in succession and undo the preparation. Each
slot applies \(U\) unconditionally, while \(a\) controls only known
gates, including the swaps that route the selected qubit to and from
a common query port. The branches therefore share all \(q_n\)
slots in Eq.~\eqref{eq:recursion}. All sectors
now implement \(D_{a}(U^{\dagger})\) with phase factor one and
all auxiliary qubits restored to \(\ket{0}\), so the inverse Schur transform gives Eq.~\eqref{eq:clean}
even in the presence of a reference.
\end{proof}

Subtracting \(n\) from each unpadded branch cost in Eq.~\eqref{eq:recursion}
gives Eq.~(8) of the main text,
\[
 \delta_n=\max\big\{\delta_{n-2}-2,\,
       \nfq-\npq+\delta_{\npq}+\delta_{\nfq}\big\}.
\]
Indeed, \(q_{n-2}-n=\delta_{n-2}-2\), while on \(V_n\) the
terms independent of the two recursive overheads sum to
\(\npq+(n-2\npq)+\nfq-n=\nfq-\npq\).

By Eq.~\eqref{eq:gap}, \(\nfq-\npq\le\ln n+O((\ln n)^{1/3})\).
Since \(\npq<\nfq=O((\ln n)^3)\), we have
\(\ln(\npq+2)+\ln(\nfq+2)=O(\ln\ln n)\). We can therefore fix an
integer \(n_0\ge2\) so that for every \(n\ge n_0\)
Lemma~\ref{lem:middle} applies and
\begin{equation}\label{eq:threshold}
 \nfq-\npq\le2\ln(n+2),\qquad
 \ln(\npq+2)+\ln(\nfq+2)\le\tfrac12\ln(n+2).
\end{equation}
We use Lemma~\ref{lem:collective} recursively for \(n\ge n_0\). The
circuits for \(n<n_0\) also serve as the base cases for the induction
in Section~\ref{sec:querycost}.

For \(a=0\) we use the identity with \(q_0=\delta_0\mathrel{=}0\). For \(1\le a<n_0\),
we prepare the program \(\ket{\psi_U}=(U\otimes I)\ket{\Psi^-}\) with
the first query of the four-query circuit of Yoshida, Soeda and
\mbox{Murao~\cite[Theorem~1 and Eq.~(1)]{YSM}}. By Eq.~(S1) of Ref.~\cite{YSM},
the remaining three-query circuit, followed by a fixed permutation placing the data qubit first and the two program qubits next, implements the map
\[
 I_{V_1}\otimes\ket{\psi_U}\otimes\ket{0}^{\otimes4}
 \longmapsto -U^{\dagger}\otimes\ket{\psi_U}\otimes\ket{0}^{\otimes4}.
\]
We can thus reuse the same program on each of the \(a\) data qubits.
By linearity the joint output map is
\[
 (-1)^a(U^{\dagger})^{\otimes a}\otimes\ket{\psi_U}\otimes\ket{0}^{\otimes4}.
\]
As Yoshida et al.~\cite{YSM} observe, one final query gives
\((I\otimes U)\ket{\psi_U}=(U\otimes U)\ket{\Psi^-}=\ket{\Psi^-}\).
Undo the singlet preparation. For odd \(a\), apply
\(-Z=\operatorname{diag}(-1,1)\) to a work qubit in \(\ket{0}\)
to cancel the sign. This gives a clean circuit with
\(q_a=1+3a+1=3a+2\equiv a\pmod2\), or \(3+2/a\) queries per copy.
Thus \(\delta_a=2a+2\) for \(1\le a<n_0\).

\subsection{Query Complexity}\label{sec:querycost}

To estimate the two recursive overheads in the symmetric sector, we first
prove the uniform bound
\begin{equation}\label{eq:coarse}
 0\le\delta_a\le C\ln(a+2)\qquad(a\ge0).
\end{equation}
Choose \(C\ge4\) so that Eq.~\eqref{eq:coarse} holds for \(0\le a<n_0\).
For \(n\ge n_0\), assume Eq.~\eqref{eq:coarse} holds for
all smaller sizes. Since \(\nfq>\npq\), the symmetric branch alone
gives \(\delta_n\ge\nfq-\npq>0\). For the upper bound, we apply
Eq.~\eqref{eq:threshold} to the two branch overheads,
\[
\begin{aligned}
 \delta_{n-2}-2&\le C\ln n-2<C\ln(n+2),\\
 \nfq-\npq+\delta_{\npq}+\delta_{\nfq}
   &\le (\nfq-\npq)+C\big[\ln(\npq+2)+\ln(\nfq+2)\big]\\
   &\le (2+C/2)\ln(n+2).
\end{aligned}
\]
Since \(2+C/2\le C\), their maximum satisfies Eq.~\eqref{eq:coarse}
at \(a=n\), completing the induction.

With \(C\) now fixed, the bound \(\npq<\nfq=O((\ln n)^3)\)
from Lemma~\ref{lem:middle} gives
\[
 \delta_{\npq}+\delta_{\nfq}
 \le C\big[\ln(\npq+2)+\ln(\nfq+2)\big]=O(\ln\ln n).
\]
Substituting this estimate and applying Eq.~\eqref{eq:gap}, with the
constant \(8\) absorbed into the remainder, gives
\[
\begin{aligned}
 q_{\npq}+n-2\npq+q_{\nfq}
 &=n+(\nfq-\npq)+\delta_{\npq}+\delta_{\nfq}\\
 &\le n+\ln n+(9\pi^2\ln n)^{1/3}+O(\ln\ln n).
\end{aligned}
\]
Expanding only the \(q_{n-2}\) term in Eq.~\eqref{eq:recursion} and
continuing in steps of two expresses \(q_n\) as the maximum of the
symmetric-sector costs at sizes \(n,n-2,\ldots\) down to \(n_0\) or
\(n_0+1\), and one base cost \(q_{n_0-2}\) or \(q_{n_0-1}\), respectively.
Choose a fixed positive coefficient of \(\ln\ln n\) large enough to
bound the remainder for all sufficiently large \(n\). The resulting
upper bound is increasing and eventually exceeds all costs at the
finitely many remaining sizes. It therefore bounds \(q_n\) as well. Since
\(Q(n)\le q_n\), this proves Eq.~\eqref{eq:upper}.

\clearpage
\section{Proof of Lemma~\ref{lem:middle}}\label{sec:construction}

In Appendix~\ref{sec:cuts} we derived node weights from a covariant
realization of an inversion circuit. Here we prescribe the weights to
construct the intermediate circuit \(\mathcal C(U)\). We first choose
nodes satisfying Eq.~\eqref{eq:ends} at the two ends, then show how
to realize each transition in one query. The remaining task is to
choose weights that permit all these transitions while keeping
\(\nfq-\npq\) within the bound in Eq.~\eqref{eq:gap}.

\subsection{Heights in the Upper Bound}\label{sec:heights}

Assume \(2\npq<n\), \(0<\nfq-\npq\le\npq\) and \(\nfq-\npq\) is even.
In Appendices~\ref{sec:construction} and~\ref{sec:example}, \(c\) counts
queries within \(\mathcal C(U)\), and \(w_c\) gives the node weights
after \(c\) such queries. At \(c=0\), \(w_0\) is the distribution
of the entrance encoding \(\mathcal E_{\mathcal P}(U)\). In the full
circuit on the symmetric sector, the next global slot is
\(j=q_{\npq}+c+1\) for \(0\le c<n-2\npq\).

At cut \(c\) we use the two rows \(L+R\in\{n,n+2\}\) with
\(L\equiv n-\npq-c\pmod 2\). The height \(\widehat h_c(L,R)\)
is the \emph{lag} of node \((L,R)\) behind the ideal progress \(\npq+c\).
It numbers the cars in Fig.~2(b) of the main text from the front,
starting at zero. Subtracting the actual progress \((n+R-L)/2\) gives
\begin{equation}\label{eq:heightU}
 \widehat h_c(L,R)=\npq+c-\frac{n+R-L}{2}
   =h^{(0)}_{q_{\npq}+c}(L,R){}-\delta_{\npq}.
\end{equation}
The second equality follows from Eq.~\eqref{b:raw} at the global cut
\(q_{\npq}+c\), since \(\LN((L+R-n)/2)=(L+R-n)/2\) on these rows
and \(\delta_{\npq}=q_{\npq}-\npq\).
By the parity of \(L\), the height is even on the low row \(L+R=n\)
and odd on the high row \(L+R=n+2\). Solving for the labels at height \(x\) gives
\begin{equation}\label{eq:recover}
 L=n-\npq-c+2\lceil x/2\rceil,\qquad R=\npq+c-2\lfloor x/2\rfloor .
\end{equation}
We use only heights \(0\le x\le\nfq-\npq\). Over all cuts,
\(L\ge\npq\) and \(R\ge\npq-(\nfq-\npq)\ge0\). For odd \(x\),
\(2\lfloor x/2\rfloor\le\nfq-\npq-2\), so \(R\ge2\) and
\(|L-R|\le L+R-2=n\).
Thus every pair satisfies Eq.~\eqref{eq:legal}. At the entrance
\(R=\npq-2\lfloor x/2\rfloor\), and at the exit
\(L=\npq+2\lceil x/2\rceil\le\nfq\) since \(\nfq-\npq\) is even.
These formulas give the size and parity conditions in Eq.~\eqref{eq:ends}.

\subsection{Circuit Construction}\label{sec:realization}

To express conservation of weight, let \(S_c(x)\) be the total weight
of nodes with height at least \(x\in\mathbb Z\). Since
Eq.~\eqref{eq:recover} assigns a unique node to each height in the
prescribed range, successive differences recover the individual node weights,
\begin{equation}\label{eq:mass}
 \begin{aligned}
 S_c(x)&=\sum_{\widehat h_c(L,R)\ge x}w_c(L,R),\\
 w_c(L,R)&=S_c(x)-S_c(x+1)
 \quad\text{for }(L,R)\text{ in Eq.~\eqref{eq:recover}}.
 \end{aligned}
\end{equation}
Conversely, any nonincreasing \(S_c\) equal to \(1\) for \(x\le0\) and
\(0\) for \(x>\nfq-\npq\) defines a probability distribution
on these nodes, with zero weight elsewhere.

For \(0\le c<n-2\npq\) and each even \(h=0,2,\ldots,\nfq-\npq\),
take the node of height \(h\) in Eq.~\eqref{eq:recover} as the low
input \((l,r-1)\), so \(h=\widehat h_c(l,r-1)\).
This fixes \(l,r\) with \(l+r=n+1\) and \(l,r\ge1\),
so \(m=1\) and both channels occur on each side. Using
Eq.~\eqref{eq:beta} for \(\beta\), we obtain
\begin{equation}\label{eq:blocks}
 l=n-\npq-c+h,\qquad r=\npq+c+1-h,\qquad
 \beta=\frac{n+2}{(l+1)(r+1)} .
\end{equation}
The low output keeps pace with the front, so
\(\widehat h_{c+1}({l-1},r)=\widehat h_c(l,{r-1})=h\)
by Eq.~\eqref{eq:heightU}.
The high input lies one position ahead at height \(h-1\), whereas the
high output lies one position behind at height \(h+1\) (Fig.~\ref{fig:cell}).

Each height in the prescribed range occurs once on each side of the query.
The high input at \(h=0\) and the high output at \(h=\nfq-\npq\)
have zero weight because their heights lie outside this range.

\par\medskip\noindent
\begin{minipage}{\linewidth}
\makeatletter\def\@captype{figure}\makeatother
\centering
\noindent\makebox[\linewidth][c]{%
\begin{tikzpicture}[sample]
\path[use as bounding box] (0,0) rectangle (458,178);
\node[titletext] at (0,7) {(a)\enspace Nodes in block \((l,r)\)};
\node[titletext] at (239,7) {(b)\enspace Lags and matrix entries};
\draw[soft,line width=.58pt] (226,1)--(226,176);
\foreach \a/\b in {0/215,239/458}{\draw[soft,line width=.5pt] (\a,18)--(\b,18);}
\foreach \x in {58,166,290,398}{\draw[guide] (\x,24)--(\x,172);}
\foreach \y in {52,139}{
  \tracks{23}{201}{\y}
  \tracks{255}{433}{\y}
}
\node[anchor=west] at (1,52) {\(c\)};
\node[anchor=west] at (1,139) {\(c{+}1\)};
\car{58}{52}{32}{0}{0}{Low}{\((l,r-1)\)}{-20}
\car{166}{52}{32}{1}{0}{High}{\((l,r+1)\)}{-20}
\car{58}{139}{32}{1}{0}{High}{\((l+1,r)\)}{26}
\car{166}{139}{32}{0}{0}{Low}{\((l-1,r)\)}{26}
\car{290}{52}{32}{0}{0}{Low}{\(\widehat h_c=h\)}{-20}
\car{398}{52}{32}{1}{0}{High}{\(\widehat h_c=h-1\)}{-20}
\car{290}{139}{32}{1}{0}{High}{\(\widehat h_{c+1}=h+1\)}{26}
\car{398}{139}{32}{0}{0}{Low}{\(\widehat h_{c+1}=h\)}{26}
\draw[arrow,blueLow] (58,69).. controls (58,82) and (96,78).. (103,86);
\draw[arrow,orangeHigh] (166,69).. controls (166,82) and (128,78).. (121,86);
\draw[arrow,orangeHigh] (103,108).. controls (96,116) and (58,113).. (58,126);
\draw[arrow,blueLow] (121,108).. controls (128,116) and (166,113).. (166,126);
\node[fill=walkInk,text=white,rounded corners=2pt,minimum width=45pt,minimum height=20.5pt] at (112,97){\(F^{lr}\)};
\draw[arrow,orangeHigh] (281,69)--(281,126);
\draw[arrow,blueLow] (407,69)--(407,126);
\draw[arrow,orangeHigh] (384,69).. controls (384,91) and (304,104).. (304,126);
\draw[arrow,blueLow,cutout] (304,69).. controls (304,91) and (384,104).. (384,126);
\node[coeff,text=orangeHigh] at (268,97.5) {\(\sqrt{\beta}\)};
\node[coeff,text=blueLow] at (424,97.5) {\(-\sqrt{\beta}\)};
\node[coeff,text=blueLow] at (315,82) {\(\sqrt{1-\beta}\)};
\node[coeff,text=orangeHigh] at (373,82) {\(\sqrt{1-\beta}\)};
\end{tikzpicture}}\par\small
\caption{One query with \(l+r=n+1\). In both panels the columns
show progress \(r-1\) and \(r\) from left to right. In (b) the arrows
take the color of their output channel. The crossing arrows carry the
diagonal entries of \(F^{lr}\) in Eq.~\eqref{eq:F}. The low output
retains lag \(h\) because it advances one position with the front.}\label{fig:cell}
\end{minipage}\par\medskip

If the walk continues, block \((l-1,r+1)\) takes its low input
\((l-1,r)\) from block \(h\) and its high input \((l-1,r+2)\) from
block \(h-2\) [Fig.~2(a) of the main text]. At the front (\(h=0\))
the missing neighbor contributes zero weight.
Assign position \(h-c\) to block \(h\) at cut \(c\). Under this pairing,
the occupied low and high outputs of block \(h\) enter blocks \(h\)
and \(h+2\), respectively, giving steps of \(-1\) and \(+1\).
In the scattering description of Feldman and Hillery~\cite[Eqs.~(1)--(2)]{FH},
the diagonal entries \(\sqrt{1-\beta}\) of \(F^{lr}\) transmit these
directions and the off-diagonal entries \(\pm\sqrt\beta\) reverse them.
Here the representation labels fix \(\beta\), restricting the possible
output weights. We can still vary the relative phase of the inputs
to control interference at the high output. Conservation then fixes
the low output weight.

\begin{lemma}[Realization of the weights]\label{lem:realize}
Let \(n,\npq,\nfq\) be positive integers with \(2\npq<n\) and
\(0<\nfq-\npq\le\npq\), where \(\nfq-\npq\) is even.
For each \(0\le c\le n-2\npq\), let \(S_c\colon\mathbb Z\to[0,1]\)
be nonincreasing, equal to \(1\) for \(x\le0\) and \(0\) for
\(x>\nfq-\npq\). Define the weights by Eqs.~\eqref{eq:recover}
and~\eqref{eq:mass}. Suppose that for each \(0\le c<n-2\npq\),
\begin{equation}\label{eq:transport}
 S_{c+1}(h)=S_c(h-1)\qquad(h=0,2,\ldots,\nfq-\npq+2),
\end{equation}
and that for every block in Eq.~\eqref{eq:blocks} the three lengths
\begin{equation}\label{eq:triangle}
 \sqrt{\beta\,w_c(l,r-1)},\qquad
 \sqrt{(1-\beta)\,w_c(l,r+1)},\qquad
 \sqrt{w_{c+1}(l+1,r)}
\end{equation}
satisfy the triangle inequalities, allowing zero lengths. Then there are
fixed multiplicity vectors \(\ket{\alpha_c(L,R)}\) of squared norm
\(w_c(L,R)\) and a circuit of \(n-2\npq\) steps. Each step uses known
unitaries and one forward query. For every \(U\in\SU\) and
\(0\le c<n-2\npq\), step \(c+1\) maps the encoding of \(V_n\) in
Eq.~\eqref{eq:encoding} at cut \(c\) to the prescribed encoding at
cut \(c+1\). The entrance and exit satisfy Eq.~\eqref{eq:ends}.
\end{lemma}

\begin{proof}
To check the triangle inequalities directly from the tails,
we first derive two consequences of the transport condition.
For each even block index \(h\), subtracting Eq.~\eqref{eq:transport}
at \(h+2\) from the identity at \(h\) gives
\[
 S_c(h-1)-S_c(h+1)=S_{c+1}(h)-S_{c+1}(h+2).
\]
The left side sums the input weights at heights \(h-1,h\) and the
right side sums the output weights at heights \(h,h+1\). Thus block
\(h\) conserves weight. Applying Eq.~\eqref{eq:mass} at \(h+1\) and
Eq.~\eqref{eq:transport} at \(h+2\) gives the high output weight
\begin{equation}\label{eq:highout}
 w_{c+1}(l+1,r)=S_{c+1}(h+1)-S_{c+1}(h+2)=S_{c+1}(h+1)-S_c(h+1).
\end{equation}
All inputs and outputs of blocks with index at least \(h+2\) lie
at height \(h+1\) or higher, and their total weight is conserved.
Only the high output of block \(h\) can cross this threshold. Thus
Eq.~\eqref{eq:highout} recovers the weight of the \(+1\) step from
two successive tails, as in Montero~\cite[Eq.~(13)]{Montero}.

Take one copy of \(V_l\otimes V_r\) in each memory block and identify
its multiplicity space with \(\mathbb C\). Let \(\alpha_-,\alpha_+\)
be the complex coordinates of \(\ket{\alpha_{c,r-1}^{lr}}\) and
\(\ket{\alpha_{c,r+1}^{lr}}\) in Eq.~\eqref{eq:weights}, respectively.
Choose
\[
 \alpha_-=\sqrt{w_c(l,r-1)},\qquad
 \alpha_+=e^{\ii\theta_{c,h}}\sqrt{w_c(l,r+1)},\qquad
 0\le\theta_{c,h}\le\pi .
\]
As in quantum signal processing~\cite[Eqs.~(1)--(3)]{QSP}, we combine
a variable phase shift with a fixed rotation. In this block the output
amplitudes are
\[
 F^{lr}(\alpha_-,\alpha_+)^\top
 =F^{lr}\operatorname{diag}(1,e^{\ii\theta_{c,h}})
   (|\alpha_-|,|\alpha_+|)^\top .
\]
By Eq.~\eqref{eq:F}, the high output amplitude is
\(\sqrt{\beta}\,\alpha_-+\sqrt{1-\beta}\,\alpha_+\).
When both inputs are nonzero, the modulus of this amplitude
decreases continuously from the sum of the first two lengths in
Eq.~\eqref{eq:triangle} to their absolute difference as
\(\theta_{c,h}\) varies from \(0\) to \(\pi\).
The triangle inequalities therefore guarantee a phase that realizes
the third length. If either input vanishes, the sum and the absolute
difference coincide, so any phase works.
Orthogonality of \(F^{lr}\) and weight conservation then determine
the low output weight.

Combine the two input embeddings
\(\widetilde A_R^{1,r}\) in Eq.~\eqref{eq:trees} into a
unitary \(V_{r-1}\oplus V_{r+1}\to V_1\otimes V_r\). Their images are
orthogonal and span the target space. This unitary leaves no separate
record of \(R\), so the two contributions can interfere.
One forward query on \(V_1\) cancels the inverse on that factor because
\[
 \widetilde A_R^{1,r}D_{R}(U^{\dagger})
   =(U^{\dagger}\otimes D_{r}(U^{\dagger}))\widetilde A_R^{1,r}.
\]
Applying
Eq.~\eqref{eq:trees} then gives, for every \(U\in\SU\),
\[
\begin{aligned}
 &(I\otimes U\otimes I)(I\otimes\widetilde A^{1,r}_R)
       (I\otimes D_{R}(U^{\dagger}))A_n^{l,R}\\
 &\qquad=\sum_L F^{lr}_{LR}(\widetilde A^{l,1}_L\otimes I)
       (I\otimes D_{r}(U^{\dagger}))A_n^{L,r}.
\end{aligned}
\]
The adjoints of the output embeddings resolve the first two factors,
leaving \(D_{r}(U^{\dagger})\) on the third. A fixed permutation identifies
\(\bigoplus_h(V_l\otimes V_1\otimes V_r)\) with
\(V_1\otimes\bigoplus_h(V_l\otimes V_r)\), so a single unconditional
call to \(U\) acts on the common first factor as in Eq.~\eqref{eq:slot}.

At each intermediate node \((L,R)\) the output amplitude \(z\) and the
next prescribed input amplitude \(z'\) have the same modulus. Apply
\((z'/z)I_{V_L\otimes V_R}\) if \(z\ne0\) and the identity otherwise.
Each node in the prescribed height range occurs once on each side
of the cut, so these phases can be chosen independently across blocks.
The phase shifts define an isometry between the two direct
sums of \(V_L\otimes V_R\) over these common nodes. The remaining
boundary channels have zero weight.
Embedding both slot spaces in a common workspace, we extend this
isometry to a unitary. All phases are independent of \(U\). The first
input and last output amplitudes specify the two encodings, whose
endpoint bounds follow from Eq.~\eqref{eq:recover}.
\end{proof}

\subsection{Choice of Parameters}\label{sec:parameters}

At \(h=0\), Eq.~\eqref{eq:triangle} and conservation require the low
output weight to be \(1-\beta\) times the low input weight.
At \(h=\nfq-\npq\), the two contributions to the high output must
cancel, giving
\(\beta w_c(l,r-1)=(1-\beta)w_c(l,r+1)\), so the low input must carry a fraction \(1-\beta\) of the
block weight. We realize both ratios by choosing when to sample a
translating density with exponential tails.

For a density \(p\) moving toward larger heights at speed \(v>0\),
choose \(p(y)\) proportional to \(e^{-|y|/v}\) in each tail.
Whenever \(y\) and \(y-vt\) lie in the same tail, the ratio
\(p(y-vt)/p(y)\) is \(e^{-t}\) on the left and \(e^t\) on the right.
We can therefore obtain the required factor \(1-\beta\) by sampling
at times separated by \(-\ln(1-\beta)\) and taking the ratios in
opposite orders at the two ends.

Fix \(n\) sufficiently large and set \(\npq=\lceil(\ln(n+2))^3\rceil\).
For a real sampling parameter \(s\), which may be negative, define
the translation time \(t=\tub(s)\) by
\begin{equation}\label{d:time}
 \tub(s)=\ln\frac{(\npq+s+1)(n-\npq+1)}
                     {(n-\npq-s+1)(\npq+1)},
 \qquad -\npq-1<s<n-\npq+1 .
\end{equation}
This function is strictly increasing on its entire domain, since
\[
 (\tub)'(s)=\frac{1}{\npq+s+1}+\frac{1}{n-\npq-s+1}>0 .
\]
We have \(\tub(0)=0\) and
\(\tub(n-2\npq)=2\ln((n-\npq+1)/(\npq+1))\le 2\ln n\).
For \(0\le c<n-2\npq\), consider the block with even index \(h\) in
Eq.~\eqref{eq:blocks}. Substituting \(l=n-\npq-c+h\) and
\(r=\npq+c+1-h\) gives
\begin{equation}\label{d:ratio}
 e^{\tub(c-h)-\tub(c-h+1)}
 =\frac{lr}{(l+1)(r+1)}
 =1-\frac{n+2}{(l+1)(r+1)}=1-\beta ,
\end{equation}
where the second equality uses \(l+r=n+1\).
At the front (\(h=0\)) the sampling interval is therefore
\(\tub(c+1)-\tub(c)=-\ln(1-\beta)\). Summing over the walk gives
the time \(\tub(n-2\npq)\) above.

To keep both boundary thresholds in the exponential tails,
we allow for the width of the central part of the density and
its displacement \(v\tub(n-2\npq)\le 2v\ln n\) over the walk.
Choose the width parameter \(\lambda>0\), the speed \(v\), and the exit
size \(\nfq\) by
\begin{equation}\label{d:parameters}
 \lambda^3=\frac{8\pi^2\ln n}{3},\qquad
 v=\frac12+\frac{2\pi^2}{3\lambda^2}+\frac1{\ln n},\qquad
 \nfq=\npq+2\left\lceil 2+\frac{\lambda}{2}+v\ln n\right\rceil .
\end{equation}
The term \(1/\ln n\) in \(v\) supplies the margin in the upper bound
of Lemma~\ref{d:interval}. For this choice of speed as a function of
width, the stated \(\lambda\) minimizes the width-dependent part of
\(\lambda+2v\ln n\), namely \(\lambda+4\pi^2\ln n/(3\lambda^2)\).
We verify that this minimizing choice permits every transition
in Sections~\ref{sec:tails}--\ref{sec:interval-proof}.
The difference \(\nfq-\npq\) is even and
exceeds \(\lambda+2v\ln n\) by at least four and less than six
[Fig.~\ref{fig:density}(c)].
Using \(2\pi^2\ln n/(3\lambda^2)=\lambda/4\) and
\(3\lambda/2=(9\pi^2\ln n)^{1/3}\), we obtain
\begin{equation}\label{d:size}
 \nfq-\npq=2\left\lceil 3+\frac{\ln n}{2}+\frac{3\lambda}{4}\right\rceil,
 \qquad
 6\le \nfq-\npq-\ln n-(9\pi^2\ln n)^{1/3}<8 .
\end{equation}
In particular, \(\nfq=O((\ln n)^3)\) and
\((\nfq-\npq)/\npq=O((\ln n)^{-2})\), so for large \(n\)
we have \(2\npq<n\) and \(4\le\nfq-\npq<\npq/2\).
This choice of \(\npq\) keeps the relative sampling errors in
Appendix~\ref{sec:interior} of order \((\ln n)^{-2}\), smaller than
the \(1/\ln n\) margin in Lemma~\ref{d:interval}.

We take \(p\) proportional to \(u^4\) so that the square roots of the endpoint
densities in Lemma~\ref{d:interval} are proportional to \(u^2\).
The function \(u\) joins a central cosine to two exponential tails
at \(\pm z_0\). To match the logarithmic derivatives, take
\(z_0\in(0,\lambda/2)\) satisfying
\[
 \frac{\pi}{\lambda}\tan\frac{\pi z_0}{\lambda}=\frac{1}{4v}.
\]
The left side increases continuously from zero to infinity, so the
solution is unique. Define
\begin{equation}\label{d:density}
 u(z)=
 \begin{cases}
  \cos(\pi z/\lambda), & |z|\le z_0,\\
  \cos(\pi z_0/\lambda)\exp\!\bigl(-(|z|-z_0)/(4v)\bigr), & |z|>z_0,
 \end{cases}
 \qquad
 p(z)=\frac{u(z)^4}{\displaystyle\int_{\mathbb R}u(y)^4\,dy}.
\end{equation}
Since \(z_0<\lambda/2\), the function \(u\) is positive, and the matching
values and derivatives make it continuously differentiable. On the
cosine piece, \(|u'/u|\) increases with \(|z|\) up to \(1/(4v)\).
Differentiating the two formulas for \(u\) therefore gives
\begin{equation}\label{d:profile}
 |u'|\le \frac{u}{4v},\qquad |p'|\le \frac{p}{v},\qquad
 u''\ge -(\pi/\lambda)^2u
 \quad\text{on each smooth piece}.
\end{equation}

To obtain the discrete tail weights \(S_c(x)\), we translate
the density in Fig.~\ref{fig:density}(a) and sample the area to the
right of a fixed threshold \(z\), as in panel (b). At time \(t\) this
area is
\[
 \int_z^\infty p(y-vt)\,dy=\int_{z-vt}^\infty p(y)\,dy.
\]

\par\medskip\noindent
\begin{minipage}{\linewidth}
\makeatletter\def\@captype{figure}\makeatother
\centering
\begingroup
\input{appendix/figures/profiles}
\noindent\makebox[\linewidth][c]{%
\begin{tikzpicture}[sample]
\path[use as bounding box] (0,0) rectangle (458,446);
\node[titletext] at (0,7) {(a)\enspace The density \(p\) and its exponential tails};
\node[anchor=east,text=steel] at (457,7) {\(n=10^4\)};
\draw[soft,line width=.55pt] (0,18)--(457,18);
\foreach \base in {143,312}{
  \foreach \k/\txt in {0/0,1/0.2,2/0.4}{
    \pgfmathsetmacro{\Yline}{\base-48.2*\k}
    \draw[draw=soft,line width=.42pt] (34,\Yline)--(450,\Yline);
    \node[anchor=east,text=steel,font=\footnotesize] at (28,\Yline) {\(\txt\)};
  }
  \draw[steel!75,line width=.52pt] (34,{\base-104})--(34,\base)--(450,\base);
}
\fill[teal!6] \leftExp --(\joinL,143)--(40,143)--cycle;
\fill[denBlue!8] \middleCos --(\joinR,143)--(\joinL,143)--cycle;
\fill[teal!6] \rightExp --(444,143)--(\joinR,143)--cycle;
\foreach \x in {\joinL,\joinR}{
 \draw[guide,steel!72] (\x,40)--(\x,143);
}
\draw[teal,line width=1.43pt] \leftExp;
\draw[teal,line width=1.43pt] \rightExp;
\draw[denBlue,line width=1.6pt] \middleCos;
\foreach \x in {\joinL,\joinR}{
 \filldraw[fill=white,draw=walkInk,line width=1pt] (\x,\joinHeight) circle[radius=2.25pt];
}
\node[text=teal] at (114,32){\(p(y)\propto e^{y/v}\)};
\node[text=denBlue] at (242,32){\(p(y)\propto\cos^4(\pi y/\lambda)\)};
\node[text=teal] at (370,32){\(p(y)\propto e^{-y/v}\)};
\foreach \x/\lab in {82/-4,\joinL/{-z_0},242/0,\joinR/{z_0},402/4}{
  \draw[steel!85,line width=.5pt] (\x,143)--(\x,146);
  \node at (\x,154){\(\lab\)};
}
\node at (454,154){\(y\)};
\node[titletext] at (0,178) {(b)\enspace Sampling a moving density at a fixed threshold};
\draw[soft,line width=.55pt] (0,189)--(457,189);
\fill[teal!16] \shadedPath --(445.72,312)--(\threshold,312)--cycle;
\draw[steel,line width=1.05pt,dash pattern=on 4pt off 2.55pt] \initialPath;
\draw[teal,line width=1.65pt] \movedPath;
\draw[walkInk,line width=.65pt,dash pattern=on 1.7pt off 1.6pt] (\threshold,219)--(\threshold,315);
\draw[->,>=Stealth,walkInk,line width=.64pt] (205,211)--(\shiftPeak,211);
\draw[guide] (205,211)--(205,\peakY) (\shiftPeak,211)--(\shiftPeak,\peakY);
\node[text=walkInk] at (237.6,201){\(v\tub(c)\)};
\node[text=steel,anchor=east] at (157,229){\(p(y)\)};
\draw[steel,line width=.52pt] (160,229)--(177,229)--(185,235);
\node[anchor=west,text=teal] at (317,229){\(p\bigl(y-v\tub(c)\bigr)\)};
\draw[teal,line width=.52pt] (313,229)--(299,229)--(290,235);
\draw[teal,line width=.62pt] (280,291)--(316,272)--(330,272);
\fill[teal] (280,291) circle[radius=1.65pt];
\node[anchor=west,text=teal] at (335,272){\(S_c(5)=S_{c+1}(6)\)};
\node[anchor=west,text=teal] at (335,285){\(\hphantom{S_c(5)}\approx0.832\)};
\foreach \x/\lab in {69/-4,137/-2,205/0,273/2,341/4,409/6}{
  \draw[steel!85,line width=.5pt] (\x,312)--(\x,315);
  \node at (\x,323){\(\lab\)};
}
\node at (454,323){\(y\)};
\node[anchor=north,font=\small] at (\threshold,320) {\(4-\lambda/2\)};
\node[titletext] at (0,351) {(c)\enspace Length of the lag window};
\node[anchor=east,text=steel] at (457,351) {\(\nfq-\npq=26\)};
\draw[soft,line width=.55pt] (0,363)--(457,363);
\fill[denBlue!12] (12,391) rectangle (\widthEnd,417);
\fill[teal!14] (\widthEnd,391) rectangle (\driftEnd,417);
\fill[steel!10] (\driftEnd,391) rectangle (445,417);
\draw[denBlue,line width=1.03pt] (12,417)--(\widthEnd,417);
\draw[teal,line width=1.03pt] (\widthEnd,417)--(\driftEnd,417);
\draw[steel,line width=1.03pt] (\driftEnd,417)--(445,417);
\foreach \x in {\widthEnd,\driftEnd}{\draw[white,line width=1.6pt] (\x,391)--(\x,418);}
\node[text=denBlue] at (63.9,379){Width parameter};
\node[text=teal] at (235.1,379){Bound on the displacement};
\node[text=steel] at (399.7,379){Remainder};
\node[text=denBlue] at (63.9,404){\(\lambda\)};
\node[text=teal] at (235.1,404){\(2v\ln n\)};
\node[text=steel] at (399.7,404){\([4,6)\)};
\node at (63.9,430){\(6.235\)};
\node at (235.1,430){\(14.328\)};
\node at (399.7,430){\(5.437\)};
\end{tikzpicture}}
\endgroup\par\small
\begingroup
\caption{For \(n=10^4\), we have \(\npq=782\) and \(\nfq=808\).
(a) The central part of \(p\) joins the exponential tails with matching
slopes at \(\pm z_0\). (b) Translating the dashed curve by \(v\tub(c)\)
gives the solid curve at \(c=4218\). Both \(S_c(5)\) and \(S_{c+1}(6)\)
in Eq.~\eqref{d:samples} equal the shaded area extending from
\(4-\lambda/2\) to infinity. (c) The lag window in Eq.~\eqref{d:parameters}
allows for the width parameter \(\lambda\), the displacement bound
\(2v\ln n\), the boundary offsets and rounding.}\label{fig:density}
\endgroup
\end{minipage}\par

\subsection{Sampled Tails and Boundary Conditions}\label{sec:tails}

In Fig.~\ref{fig:density}(b), \(S_c(5)\) and \(S_{c+1}(6)\)
coincide because they share both the threshold and the sampling parameter \(s=c\).
To enforce Eq.~\eqref{eq:transport} for each even \(2\le h\le\nfq-\npq\), we sample the tails at heights
\(h-1\) and \(h\) at the same spatial threshold \(h-2-\lambda/2\).
At a given cut the sampling parameter \(s\) decreases by one from
\(h-1\) to \(h\). Advancing the cut by one restores the original
value of \(s\), giving \(S_{c+1}(h)=S_c(h-1)\). For the last pair we shift both samples
from \(s=c,c-1\) to \(s=c-h+1,c-h\)
to match Eq.~\eqref{d:ratio} at \(h=\nfq-\npq\).

For every cut
\(0\le c\le n-2\npq\) and every \(x\in\mathbb Z\), set
\begin{equation}\label{d:samples}
 S_c(x)=
 \begin{cases}
  1, & x\le0,\\[6pt]
  \displaystyle\int_{x-1-\lambda/2-v\tub(c)}^\infty p(y)\,dy,
    &\begin{array}{@{}l@{}}1\le x\le\nfq-\npq-2,\\x\text{ odd},\end{array}\\[12pt]
  \displaystyle\int_{x-2-\lambda/2-v\tub(c-1)}^\infty p(y)\,dy,
    &\begin{array}{@{}l@{}}1\le x\le\nfq-\npq-2,\\x\text{ even},\end{array}\\[12pt]
  \displaystyle\int_{\nfq-\npq-2-\lambda/2-v\tub(c-x)}^\infty p(y)\,dy,
    &x\in\{\nfq-\npq-1,\nfq-\npq\},\\[8pt]
  0,&x>\nfq-\npq .
 \end{cases}
\end{equation}
All arguments of \(\tub\) lie in \([\npq-\nfq,n-2\npq]\),
within the domain in Eq.~\eqref{d:time}.

\begin{lemma}[Boundary conditions]\label{d:boundary}
For all sufficiently large \(n\), the functions \(S_c\) in
Eq.~\eqref{d:samples} are nonincreasing at every cut. For every
\(0\le c<n-2\npq\) they satisfy Eq.~\eqref{eq:transport} at all
even \(0\le h\le\nfq-\npq+2\), and the lengths in
Eq.~\eqref{eq:triangle} form a degenerate triangle at both \(h=0\)
and \(h=\nfq-\npq\).
\end{lemma}

\begin{proof}
For \(0\le c<n-2\npq\) and even \(2\le h\le\nfq-\npq\), the integrals
for \(S_c(h-1)\) and \(S_{c+1}(h)\) have the same lower limit. In both, the spatial
term is \(h-2-\lambda/2\) and the argument of \(\tub\) is \(c\) if
\(h<\nfq-\npq\), or \(c-h+1\) if \(h=\nfq-\npq\). This proves
Eq.~\eqref{eq:transport} for these indices. The constant values in
Eq.~\eqref{d:samples} give the equalities at \(h=0,\nfq-\npq+2\).

Now fix any cut \(0\le c\le n-2\npq\). For each even
\(2\le h\le\nfq-\npq\), compare the lower limits for \(S_c(h-1)\)
and \(S_c(h)\).
The second exceeds the first by \(v\) times an increment of \(\tub\)
over a unit interval. Both denominators in \((\tub)'(s)\) are at least
\(\npq/2\) throughout the sampling range. Thus the increase within a
pair is at most \(4v/\npq<2\) for large \(n\), since \(v\to1/2\).
From one pair to the next, the first lower limit increases by at least two,
because the spatial threshold increases by two while the sampling time
stays fixed or decreases.
Thus \(S_c\) is nonincreasing, and the differences in
Eq.~\eqref{eq:mass} sum to
\(S_c(0)-S_c(\nfq-\npq+1)=1\).

For the two boundary blocks, take \(0\le c<n-2\npq\) again.
At \(h=0\) the high input vanishes. The low input weight \(1-S_c(1)\)
is the integral of \(p\) to the left of
\(-\lambda/2-v\tub(c)\le-\lambda/2<-z_0\). There \(p(y)\) is
proportional to \(e^{y/v}\), so \(1-S_c(1)\) is proportional to
\(e^{-\tub(c)}\). Equations~\eqref{d:ratio} and~\eqref{eq:highout} give
\[
 \begin{aligned}
 1-S_{c+1}(1)&=(1-\beta)(1-S_c(1)),\\
 w_{c+1}(l+1,r)&=S_{c+1}(1)-S_c(1)=\beta(1-S_c(1)).
 \end{aligned}
\]
The first and third lengths in Eq.~\eqref{eq:triangle} are therefore equal.

At \(h=\nfq-\npq\) the high output vanishes. Since
\(\tub(c-h)\le\tub(c-h+1)\le 2\ln n\), Eq.~\eqref{d:parameters}
implies that
both lower limits for the last pair are at least
\[
 h-2-\lambda/2-2v\ln n\ge 2+\lambda/2>z_0 .
\]
The right tail is proportional to \(e^{-y/v}\). Integrating it and
using Eq.~\eqref{d:ratio} for this block gives
\[
 \frac{S_c(h)}{S_c(h-1)}=e^{\tub(c-h)-\tub(c-h+1)}=1-\beta .
\]
Thus the low and high inputs have weights
\(S_c(h)=(1-\beta)S_c(h-1)\) and \(S_c(h-1)-S_c(h)=\beta S_c(h-1)\),
respectively. Their contributions to the high output have equal
moduli and can cancel exactly.
\end{proof}

\subsection{Interior Estimates}\label{sec:interior}

At a fixed spatial threshold \(z\), the tail grows at rate
\[
 \frac{d}{dt}\int_{z-vt}^{\infty}p(y)\,dy=vp(z-vt).
\]
In an interior block the two high-channel weights are tail increments
over time intervals of length asymptotic to \(\beta\), as we show below.
Dividing the lengths in Eq.~\eqref{eq:triangle} by \(\sqrt\beta\)
lets us compare their squares with the mass of an interval of length
two and the rates at its endpoints. The first lemma gives the margin
in this comparison, and the second bounds the sampling errors.

\begin{lemma}[Interval mass]\label{d:interval}
Let \(v\) and \(p\) be as in Eqs.~\eqref{d:parameters}
and~\eqref{d:density}, respectively. For all sufficiently large \(n\)
and every \(z\in\mathbb R\), the interval mass and endpoint rates
\[
 \mu=\int_z^{z+2}p(y)\,dy,\qquad b_-=vp(z),\qquad b_+=vp(z+2)
\]
satisfy
\begin{equation}\label{d:margin}
 (\sqrt{b_-}-\sqrt{b_+})^2+\frac{b_-+b_+}{\ln n}
 \le \mu\le
 (\sqrt{b_-}+\sqrt{b_+})^2-\frac{b_-+b_+}{\ln n}.
\end{equation}
\end{lemma}

We prove Lemma~\ref{d:interval} in Appendix~\ref{sec:interval-proof}.

\begin{lemma}[Interior weights]\label{d:weights}
Let \(w_c\) be the weights obtained from Eq.~\eqref{d:samples} by
Eq.~\eqref{eq:mass}. For each \(0\le c<n-2\npq\) and each even
\(2\le h<\nfq-\npq\), consider the block \((l,r)\) in Eq.~\eqref{eq:blocks}.
Relative to the center of the density at cut \(c\), the threshold for
\(S_c(h-1)\) is \(z=h-2-\lambda/2-v\tub(c)\).
Evaluate \(\mu,b_-,b_+\) of Lemma~\ref{d:interval} at this \(z\).
Then, uniformly in \(c,h\) as \(n\to\infty\),
\begin{equation}\label{d:discrete}
 \begin{aligned}
 w_c(l,r-1)&=\mu+O((\ln n)^{-2})(b_-+b_+),\\
 \frac{1-\beta}{\beta}w_c(l,r+1)&=b_-\bigl[1+O((\ln n)^{-2})\bigr],\\
 \frac{1}{\beta}w_{c+1}(l+1,r)&=b_+\bigl[1+O((\ln n)^{-2})\bigr].
 \end{aligned}
\end{equation}
\end{lemma}

\begin{proof}
Since \(S_c(h-1)=\int_z^\infty p(y)\,dy\), the differences in
Eqs.~\eqref{eq:mass} and~\eqref{eq:highout} give
\[
 \begin{aligned}
 w_c(l,r+1)&=S_c(h-1)-S_c(h),\\
 w_{c+1}(l+1,r)&=S_{c+1}(h+1)-S_c(h+1),\\
 w_c(l,r-1)&=S_c(h)-S_c(h+1)\\
 &=\mu-w_c(l,r+1)
     +\left[\int_{z+2}^\infty p(y)\,dy-S_c(h+1)\right].
 \end{aligned}
\]
By Eq.~\eqref{d:samples}, the high input uses \(s\in[c-1,c]\)
and the high output uses \(s\in[c,c+1]\) if \(h+2<\nfq-\npq\). In the last
interior block, where \(h+2=\nfq-\npq\), the high output instead
uses \(s\in[c-h-1,c-h]\), giving
\[
 w_{c+1}(l+1,r)=
 \int_{z+2+v[\tub(c)-\tub(c-h)]}^{z+2+v[\tub(c)-\tub(c-h-1)]}p(y)\,dy .
\]

Throughout \(c-h-1\le s\le c+1\), the factors \(n-\npq-s+1\)
and \(\npq+s+1\) are at least \(\npq/2\). Subtracting \(l+1\)
and \(r+1\) from these factors gives \(c-h-s\) and \(s-c+h-1\),
respectively. Both differences have absolute value at most \(h+1\).
Since \(h+1\le\nfq-\npq\) and
\((\nfq-\npq)/\npq=O((\ln n)^{-2})\), we have
\[
 (\tub)'(s)
 =\frac{n+2}{(n-\npq-s+1)(\npq+s+1)}
 =\beta\bigl[1+O((\ln n)^{-2})\bigr].
\]
The derivative is also the sum of the reciprocals of these factors,
so \(\beta=O(1/\npq)\) and
\(\lvert\tub(s)-\tub(c)\rvert=O((\nfq-\npq)/\npq)\).
Each sampling interval has length one in \(s\). Integrating
\(v(\tub)'(s)\) over it shows that each of the two high-channel integrals spans an interval of length
\(v\beta[1+O((\ln n)^{-2})]\). For either endpoint \(y=z,z+2\),
Eq.~\eqref{d:profile} gives
\[
 \left|\ln\frac{p(y-v(\tub(s)-\tub(c)))}{p(y)}\right|
 \le |\tub(s)-\tub(c)|=O((\ln n)^{-2}).
\]
Hence \(p\) differs from its value at the corresponding endpoint by
a relative error of \(O((\ln n)^{-2})\) throughout each interval, even
in the exponential tails. Integrating yields
\[
 w_c(l,r+1)=\beta b_-\bigl[1+O((\ln n)^{-2})\bigr],\qquad
 w_{c+1}(l+1,r)=\beta b_+\bigl[1+O((\ln n)^{-2})\bigr].
\]
Since \(1-\beta=1+O((\ln n)^{-3})\), these give the last two
estimates in Eq.~\eqref{d:discrete}.

If \(h+2<\nfq-\npq\), the bracketed term in the formula for
the low input vanishes because
\(S_c(h+1)=\int_{z+2}^{\infty}p(y)\,dy\).
When \(h+2=\nfq-\npq\), we obtain
\[
 \int_{z+2}^{\infty}p(y)\,dy-S_c(h+1)
 =\int_{z+2}^{z+2+v[\tub(c)-\tub(c-h-1)]}p(y)\,dy
 =O((\ln n)^{-2})b_+ .
\]
This integral starts at \(z+2\) and shares its upper limit with the
high output integral. The estimate follows from the same time and
density bounds. Combining it with \(w_c(l,r+1)=O(1/\npq)b_-\)
proves the first estimate in Eq.~\eqref{d:discrete}.
\end{proof}

\begin{proof}[Completion of the proof of Lemma~\ref{lem:middle}]
In each interior block the last two quantities on the left of
Eq.~\eqref{d:discrete} are the squares of the rescaled high input
contribution and high output. By Lemma~\ref{d:weights}, for either sign,
\[
 \left(\sqrt{\frac{1-\beta}{\beta}w_c(l,r+1)}
       \ \pm\sqrt{\frac{w_{c+1}(l+1,r)}{\beta}}\right)^2
 =(\sqrt{b_-}\pm\sqrt{b_+})^2+O((\ln n)^{-2})(b_-+b_+).
\]
Here \(\sqrt{1+O((\ln n)^{-2})}=1+O((\ln n)^{-2})\), and
\(2\sqrt{b_-b_+}\le b_-+b_+\) bounds the error in the cross term
for both signs.
Even after adding the error in \(w_c(l,r-1)\), the total error is
smaller than the margin \((b_-+b_+)/\ln n\) in Eq.~\eqref{d:margin}
for all sufficiently large \(n\). Thus \(w_c(l,r-1)\) lies between
the squared difference and the squared sum, which proves the triangle
inequalities in Eq.~\eqref{eq:triangle}.

Lemma~\ref{d:boundary} supplies the two boundary cases, monotonicity,
and Eq.~\eqref{eq:transport}. Thus the tails in Eq.~\eqref{d:samples}
give a distribution at each cut by Eqs.~\eqref{eq:recover}
and~\eqref{eq:mass}. These distributions depend only on \(n\) and \(c\),
and transport ensures conservation in every block. Together with
the size bound in Eq.~\eqref{d:size}, this proves the weight construction
lemma of the main text.

Lemma~\ref{lem:realize} now gives
two encodings satisfying Eq.~\eqref{eq:ends} and a circuit of
\(n-2\npq\) forward queries taking \(\mathcal E_{\mathcal P}(U)\)
exactly to \(\mathcal E_{\mathcal F}(U)\) for every \(U\in\SU\).
The sizes in Appendix~\ref{sec:parameters} satisfy Eq.~\eqref{eq:gap}
by Eq.~\eqref{d:size}.
\end{proof}

\subsection{Proof of Lemma~\ref{d:interval}}\label{sec:interval-proof}

We prove both bounds in Eq.~\eqref{d:margin} uniformly over intervals
\([z,z+2]\). For the lower bound we use the logarithmic derivative of
\(p\) to obtain a fixed positive gap relative to \(b_-+b_+\).
For the upper bound we interpolate \(u\), which is proportional to
\(p^{1/4}\), between the endpoints and integrate the fourth power
of the interpolant. The coefficient of \(\lambda^{-2}\) in the resulting
bound matches that in \(2v\). The additional \(2/\ln n\) in \(2v\)
gives the required margin.

\subhead{Lower bound}
Integrating \(v|p'|\le p\) from Eq.~\eqref{d:profile} gives
\(|b_--b_+|\le\mu\). Integrating \(|(\ln p)'|\le 1/v\) shows that
the ratio of the densities at any two points of the interval is at
most \(e^{2/v}\le e^4\). Comparing \(p\) with its two endpoint values
and using \(\sqrt{b_\pm/b_\mp}\le e^2\), we obtain
\[
 \begin{aligned}
 \mu&\ge 2e^{-4}\max\{p(z),p(z+2)\}\ge e^{-4}\frac{b_-+b_+}{v},\\
 (\sqrt{b_-}-\sqrt{b_+})^2
 &=|b_--b_+|\frac{|\sqrt{b_-}-\sqrt{b_+}|}{\sqrt{b_-}+\sqrt{b_+}}
 \le \frac{e^2-1}{e^2+1}\,\mu .
 \end{aligned}
\]
Thus
\[
 \frac{\mu-(\sqrt{b_-}-\sqrt{b_+})^2}{b_-+b_+}
 \ge\frac{2e^{-4}}{v(e^2+1)}>\frac{1}{\ln n}
\]
for all sufficiently large \(n\), since \(v\to1/2\).

\subhead{Interpolation from the endpoints}
For the upper bound, put \(g(x)=u(z+1+x)\) on \([-1,1]\) and
write \(g(\pm1)=C\pm E\). Set \(\kappa^{\mathrm U}=\pi/\lambda\),
which lies in \((0,\pi/2)\) for large \(n\). We claim that
\[
 g(x)\le C\frac{\cos(\kappa^{\mathrm U}x)}{\cos\kappa^{\mathrm U}}
          +E\frac{\sin(\kappa^{\mathrm U}x)}{\sin\kappa^{\mathrm U}} .
\]
Indeed, the derivative of \(g(x)/\cos(\kappa^{\mathrm U}x)\)
with respect to \(\tan(\kappa^{\mathrm U}x)\) is
\[
 \frac{g'(x)\cos(\kappa^{\mathrm U}x)+
       \kappa^{\mathrm U}g(x)\sin(\kappa^{\mathrm U}x)}{\kappa^{\mathrm U}} .
\]
This expression is continuous across the joins of \(u\). By
Eq.~\eqref{d:profile}, its derivative with respect to \(x\) on each
smooth piece is
\[
 \bigl(g''(x)+(\kappa^{\mathrm U})^2g(x)\bigr)
 \frac{\cos(\kappa^{\mathrm U}x)}{\kappa^{\mathrm U}}\ge0 .
\]
Thus \(g(x)/\cos(\kappa^{\mathrm U}x)\) is convex as a function of
the increasing variable \(\tan(\kappa^{\mathrm U}x)\). The chord
through its endpoint values is
\[
 \frac{C}{\cos\kappa^{\mathrm U}}
 +\frac{E}{\sin\kappa^{\mathrm U}}\tan(\kappa^{\mathrm U}x).
\]
Multiplying this upper bound by \(\cos(\kappa^{\mathrm U}x)>0\)
proves the claim.

\subhead{Integration and the second-order term}
The interpolant bounds the positive function \(g\) from above. Raising
it to the fourth power and pairing \(x\) with \(-x\) cancels the odd
powers of the sine, giving
\[
 \begin{aligned}
 \frac12\int_z^{z+2}u(y)^4\,dy
 &\le C^4\int_0^1\frac{\cos^4(\kappa^{\mathrm U}x)}{\cos^4\kappa^{\mathrm U}}\,dx
   +6C^2E^2\int_0^1\frac{\sin^2(2\kappa^{\mathrm U}x)}{\sin^2(2\kappa^{\mathrm U})}\,dx\\
 &\quad +E^4\int_0^1\frac{\sin^4(\kappa^{\mathrm U}x)}{\sin^4\kappa^{\mathrm U}}\,dx .
 \end{aligned}
\]
The first integrand is
\(1+2(\kappa^{\mathrm U})^2(1-x^2)+O((\kappa^{\mathrm U})^4)\)
uniformly for \(0\le x\le1\), since \(\cos\kappa^{\mathrm U}\) stays
bounded away from zero as \(\kappa^{\mathrm U}\to0\). Its integral is
\(1+4(\kappa^{\mathrm U})^2/3+O((\kappa^{\mathrm U})^4)\).
For the mixed term, \(\sin(2\kappa^{\mathrm U}x)\le 2\kappa^{\mathrm U}x\)
gives
\[
 3\int_0^1\frac{\sin^2(2\kappa^{\mathrm U}x)}{\sin^2(2\kappa^{\mathrm U})}\,dx
 \le \left(\frac{2\kappa^{\mathrm U}}{\sin(2\kappa^{\mathrm U})}\right)^2
 =1+\frac{4(\kappa^{\mathrm U})^2}{3}+O((\kappa^{\mathrm U})^4).
\]
The integral multiplying \(E^4\) is at most one by monotonicity of
the sine on \([0,\pi/2]\). The factor \(3\) in the mixed integral
reduces the coefficient \(6C^2E^2\) to \(2C^2E^2\). Thus the three
terms sum to at most \((C^4+2C^2E^2+E^4)\) times a common factor
\(1+4(\kappa^{\mathrm U})^2/3+O((\kappa^{\mathrm U})^4)\),
independent of \(z\). Substituting \(\kappa^{\mathrm U}=\pi/\lambda\) gives
\[
 \frac12\int_z^{z+2}u(y)^4\,dy
 \le (C^2+E^2)^2
      \left(1+\frac{4\pi^2}{3\lambda^2}+O(\lambda^{-4})\right).
\]
Since \(2(C^2+E^2)=u(z)^2+u(z+2)^2\), Eq.~\eqref{d:density} gives
\[
 (\sqrt{b_-}+\sqrt{b_+})^2
 =\frac{4v(C^2+E^2)^2}{\displaystyle\int_{\mathbb R}u(y)^4\,dy}.
\]
Canceling the normalization and substituting \(2v\) from
Eq.~\eqref{d:parameters} gives
\[
 \frac{\mu}{(\sqrt{b_-}+\sqrt{b_+})^2}
 \le\frac{1+4\pi^2/(3\lambda^2)+O(\lambda^{-4})}
          {1+4\pi^2/(3\lambda^2)+2/\ln n}
 =1-\frac{2+o(1)}{\ln n},
\]
where \(\lambda^{-4}=o(1/\ln n)\). For sufficiently large \(n\)
the ratio is therefore at most \(1-1/\ln n\).
Since the squared sum is at least \(b_-+b_+\), this proves the upper
bound in Eq.~\eqref{d:margin}.\hfill\(\square\)

\clearpage
\section{A Ten-Qubit Example}\label{sec:example}

To illustrate one recursive step at \(n=10\), choose \(\npq=4\) and \(\nfq=8\). We construct the
two-query intermediate circuit of Lemma~\ref{lem:realize} on \(V_{10}\)
(spin \(5\)). Spins \(0,\ldots,4\) share one eight-qubit inversion
as in Lemma~\ref{lem:collective}.

\begin{table}[!ht]
\small
\centering
\setlength{\tabcolsep}{1.5mm}
\renewcommand{\arraystretch}{1.11}
\begin{tabular*}{\linewidth}{@{\extracolsep{\fill}}ccccccc@{}}
\toprule
&\multicolumn{2}{c}{Entrance \((c=0)\)}&\multicolumn{2}{c}{After one query \((c=1)\)}&\multicolumn{2}{c}{Exit \((c=2)\)}\\
\cmidrule(lr){2-3}\cmidrule(lr){4-5}\cmidrule(l){6-7}
Height & \((L,R)\)&Weight &\((L,R)\)&Weight & \((L,R)\)&Weight\\
\midrule
0 & \((6,4)\)  &98& \((5,5)\)&70& \((4,6)\)&50\\
1 & \((8,4)\)  &16& \((7,5)\)&28& \((6,6)\)&20\\
2 & \((8,2)\)  &18& \((7,3)\)&12& \((6,4)\)&28\\
3 & \((10,2)\) &18& \((9,3)\)&22& \((8,4)\)&12\\
4 & \((10,0)\) &15& \((9,1)\)&33& \((8,2)\)&55\\
\bottomrule
\end{tabular*}
\caption{Node weights at the three cuts of the walk, ordered by height
(lag) \(\widehat h_c(L,R)\). An entry \(s\) for \((L,R)\)
at cut \(c\) means \(w_c(L,R)=s/165\).}\label{tab:weights}
\end{table}

\subhead{Entrance}
Apply \(\mathcal E_{\mathcal P}(I)\) to the input in \(V_{10}\).
For each entrance node \((L,R)\) in Table~\ref{tab:weights}, the corresponding
component of this map is \(A_{10}^{L,R}\) times an amplitude of modulus
\(\sqrt{s/165}\). In increasing order of height the phase factors are
\(\bigl(1,(1+2\sqrt2\,\ii)/3,1,-1,1\bigr)\).
For \(R=4,4,2,2,0\), we append \(0,0,1,1,2\) singlet pairs,
respectively. We load the right factors, apply one clean four-qubit
inversion and unload. This supplies \(D_{R}(U^{\dagger})\) by
Eq.~\eqref{eq:load}, giving \(\mathcal E_{\mathcal P}(U)\).

\par\medskip\noindent
\begin{minipage}{\linewidth}
\makeatletter\def\@captype{figure}\makeatother
\centering
\begingroup
\def\braces#1#2#3{%
  \draw[walkInk!70,line width=.64pt]
    ({#1-23},#2)--({#1-23},{#2+4})--({#1+81},{#2+4})--({#1+81},#2);
  \node[font=\small,fill=white,inner xsep=3pt] at ({#1+29},{#2+4}) {\((#3)\)};}
\def\mix#1#2#3{%
  \begin{scope}[shift={(#1,#2)}]
    \ifnum#3=4
      \draw[cancel] (-5,0)--(-5,41);
      \draw[cancel] (53,0)..controls (53,15) and (5,26).. (5,41);
    \else
      \draw[arrow,orangeHigh] (-5,0)--(-5,41);
      \ifnum#3=2
        \draw[arrow,orangeHigh] (53,0)..controls (53,15) and (5,26).. (5,41);
      \fi
    \fi
    \ifnum#3>0
      \draw[arrow,blueLow] (63,0)--(63,41);
    \fi
    \draw[arrow,blueLow,cutout] (5,0)..controls (5,15) and (53,26)..(53,41);
  \end{scope}}
\noindent\makebox[\linewidth][c]{%
\begin{tikzpicture}[sample]
\path[use as bounding box] (0,0) rectangle (458,354);
\node[anchor=west,font=\small\bfseries] at (0,7) {Progress};
\foreach \j in {0,...,6}{
  \node at ({71+58*\j},7) {\(\j\)};
  \draw[guide] ({71+58*\j},19)--({71+58*\j},324);
}
\draw[soft,line width=.65pt] (0,18)--(456,18);
\foreach \c/\y in {0/55,1/157,2/300}{
  \node[anchor=west] at (0,\y) {\(c=\c\)};
  \tracks{45+58*\c}{329+58*\c}{\y}
}
\foreach \cut/\yt/\nums in {0/55/{15,18,18,16,98},1/157/{33,22,12,28,70},2/300/{55,12,28,20,50}}{
  \foreach \mass [count=\j from 0] in \nums{
    \pgfmathtruncatemacro{\high}{mod(\j,2)}
    \pgfmathtruncatemacro{\leftL}{10-\cut-\j+\high}
    \pgfmathtruncatemacro{\rightR}{\cut+\j+\high}
    \def\nose{0}\ifnum\j=4 \def\nose{1}\fi
    \car{71+58*(\cut+\j)}{\yt}{24}{\high}{\nose}{\normalsize\bfseries\mass}{\((\leftL,\rightR)\)}{-18.6}
  }
}
\zeroAt{361}{55}{(6,6)}
\zeroAt{71}{157}{(11,1)}
\zeroAt{419}{157}{(5,7)}
\zeroAt{129}{300}{(10,2)}
\node[anchor=west,text=steel] at (0,79){Block};
\node[anchor=west,text=steel] at (0,222){Block};
\braces{71}{75}{10,1}
\braces{187}{75}{8,3}
\braces{303}{75}{6,5}
\braces{129}{218}{9,2}
\braces{245}{218}{7,4}
\braces{361}{218}{5,6}
\mix{71}{88}{4}
\mix{187}{88}{2}
\mix{303}{88}{0}
\mix{129}{231}{4}
\mix{245}{231}{2}
\mix{361}{231}{0}
\fill[jade,rounded corners=3pt] (157.5,176.5) rectangle (332.5,210);
\foreach \m in {216,274} {\draw[teal!27,line width=.45pt] (\m,180)--(\m,207);}
\draw[soft] (99,176.5)--(386.5,176.5) (99,210)--(386.5,210);
\node[anchor=west,font=\small\bfseries,text=teal] at (0,193){Phase factor};
\foreach \px in {129,361}{\node[fill=white,text=steel,inner sep=2pt] at (\px,193){\(1\)};}
\node[text=teal] at (187,193){\(\dfrac{-13+8\sqrt2\,\ii}{3\sqrt{33}}\)};
\node[text=teal] at (245,193){\(\dfrac{7+4\sqrt2\,\ii}{9}\)};
\node[text=teal] at (303,193){\(\dfrac{-2+\sqrt5\,\ii}{3}\)};
\draw[soft,line width=.55pt](0,326)--(456,326);
\fill[blueLow] (5,342) circle[radius=2.1pt];
\node[anchor=west] at (12,342){Low \(L+R=10\)};
\fill[orangeHigh] (122,339.5)--(124.6,342)--(122,344.5)--(119.4,342)--cycle;
\node[anchor=west] at (129,342){High \(L+R=12\)};
\draw[cancel](233,342)--(254,342);
\node[anchor=west] at (258,342){Cancellation};
\draw[steel!68,dash pattern=on 1.4pt off 1.4pt] (355,342) circle[radius=6pt];
\node[font=\footnotesize,text=steel] at (355,342){\(0\)};
\node[anchor=west] at (366,342){Zero weight};
\end{tikzpicture}}
\endgroup\par\small
\caption{Two queries for \(n=10\), \(\npq=4\) and \(\nfq=8\).
Each car shows \(165w_c(L,R)\). At cut \(1\), multiply each amplitude
by the factor below it. The outputs of \((8,3)\) pair with new neighbors
in the second query, \(12\) with \(28\) in \((7,4)\) and \(22\) with \(33\)
in \((9,2)\). The phase shift at \((9,3)\) makes the two contributions
to the high output of \((9,2)\) cancel.}\label{fig:ladder}

\end{minipage}\par

\subhead{Interference}
In block \((l,r)\) with \(h=\widehat h_c(l,r-1)\in\{0,2,4\}\),
the low and high inputs have heights \(h,h-1\) at cut \(c\).
The corresponding output heights are \(h,h+1\) at cut \(c+1\).
For the input entries \((a,b)\) in Table~\ref{tab:blocks}, we use
\(\alpha_-=\sqrt{a/165}\) and \(\alpha_+=e^{\ii\theta_{c,h}}\sqrt{b/165}\)
with \(0\le\theta_{c,h}\le\pi\).

\begin{table}[!ht]
\small
\centering
\setlength{\tabcolsep}{1.5mm}
\renewcommand{\arraystretch}{1.11}
\begin{tabular*}{\linewidth}{@{\extracolsep{\fill}}ccccccc@{}}
\toprule
Query \(c+1\) & \(h\) & \((l,r)\) & \(\beta\) & Input weights & Output weights & \(\cos\theta_{c,h}\)\\
\midrule
1&0&\((6,5)\)&\(2/7\)&\((98,0)\)&\((70,28)\)&---\\
 &2&\((8,3)\)&\(1/3\)&\((18,16)\)&\((12,22)\)&\(1/3\)\\
 &4&\((10,1)\)&\(6/11\)&\((15,18)\)&\((33,0)\)&\(-1\)\\
\midrule
2&0&\((5,6)\)&\(2/7\)&\((70,0)\)&\((50,20)\)&---\\
 &2&\((7,4)\)&\(3/10\)&\((12,28)\)&\((28,12)\)&\(-2/3\)\\
 &4&\((9,2)\)&\(2/5\)&\((33,22)\)&\((55,0)\)&\(-1\)\\
\bottomrule
\end{tabular*}
\caption{Weights in units of \(1/165\), with the low channel first.
A dash marks a vanishing high input. Local query \(c+1\) occupies
slot \(j=q_4+c+1\).}\label{tab:blocks}
\end{table}

For \(h=0,2,4,6\), the common values of \(165S_{c+1}(h)\) and
\(165S_c(h-1)\) are \((165,67,33,0)\) for \(c=0\) and
\((165,95,55,0)\) for \(c=1\), verifying Eq.~\eqref{eq:transport}.
Summing the last two rows of Table~\ref{tab:weights} gives
the entries \(165S_c(3)\) in the Tail column of Fig.~2(b) of the main text,
\[
 165\bigl(S_0(3),S_1(3),S_2(3)\bigr)
 =(18+15,22+33,12+55)=(33,55,67).
\]
At \(h=2\), Eq.~\eqref{eq:highout} gives
\mbox{\(165w_1(9,3)=55-33=22\)} and \mbox{\(165w_2(8,4)=67-55=12\)}.

The second row of \(F^{lr}\) gives the high output weight in units of \(1/165\),
\[
 \beta a+(1-\beta)b+2\sqrt{\beta(1-\beta)ab}\cos\theta_{c,h}.
\]
At \(h=0\) this gives \(98(2/7)=28\) and \(70(2/7)=20\).
At \(h=4\), the high output at height \(5\) must vanish.
This requires opposite phases and \(b/(a+b)=\beta\). In the
first query, \(18/33=6/11\), so all \(33\) units go to \((9,1)\).
In the second query, \(\beta=2/5\) requires
\(b=33\beta/(1-\beta)=22\) units at \((9,3)\).
Since \(\theta_{c,4}=\pi\), the high output amplitude
is \(\bigl(\sqrt{\beta a}-\sqrt{(1-\beta)b}\bigr)/\sqrt{165}=0\)
in both queries (Fig.~\ref{fig:interference}).

At \(h=2\) the choices \(\cos\theta_{0,2}=1/3\) and
\(\cos\theta_{1,2}=-2/3\) give exactly the two increases in the tail weight,
\[
 6+\frac{32}{3}+16\left(\frac13\right)=22,\qquad
 \frac{18}{5}+\frac{98}{5}+\frac{84}{5}\left(-\frac23\right)=12 .
\]
This verifies Eq.~\eqref{eq:triangle}
in all six blocks. Conservation fixes the low output weights.

To set the phases for the second query, we track both outputs of
the first query's block \((8,3)\), namely the amplitudes at
\((7,3)\) and \((9,3)\). By Eq.~\eqref{eq:F}, in that order they are
\[
 \begin{pmatrix}\sqrt{2/3}&-\sqrt{1/3}\\ \sqrt{1/3}&\sqrt{2/3}\end{pmatrix}
 \begin{pmatrix}\sqrt{18/165}\\[2pt]
  \frac{1+2\sqrt2\,\ii}{3}\sqrt{16/165}\end{pmatrix}
 =
 \begin{pmatrix}
 \frac{7-4\sqrt2\,\ii}{9}\sqrt{12/165}\\[2pt]
 \frac{13+8\sqrt2\,\ii}{3\sqrt{33}}\sqrt{22/165}
 \end{pmatrix}.
\]
The other three occupied nodes have positive real amplitudes.
Before the second query, apply the following phase shifts to the
two inputs to block \((7,4)\) in Fig.~\ref{fig:ladder}.
\[
 \frac{7-4\sqrt2\,\ii}{9}\sqrt{\frac{12}{165}}
 \ \xrightarrow{\ (7+4\sqrt2\,\ii)/9\ }\ \sqrt{\frac{12}{165}},
 \qquad
 \sqrt{\frac{28}{165}}\ \xrightarrow{\ (-2+\sqrt5\,\ii)/3\ }\
 \frac{-2+\sqrt5\,\ii}{3}\sqrt{\frac{28}{165}} .
\]
This gives \(\cos\theta_{1,2}=-2/3\). At \((9,3)\), multiply by
\((-13+8\sqrt2\,\ii)/(3\sqrt{33})\) to obtain \(-\sqrt{22/165}\),
the high input to \((9,2)\). Leave \((9,1)\) and \((5,5)\) unchanged.
The low input at \((9,1)\) thus retains amplitude \(\sqrt{33/165}\),
so the two inputs to \((9,2)\) have the opposite phases needed for cancellation.

\par\medskip\noindent
\begin{minipage}{\linewidth}
\makeatletter\def\@captype{figure}\makeatother
\centering
\input{appendix/figures/interference}\par
\caption{High outputs of blocks \((8,3)\), \((7,4)\) and \((9,2)\).
The blue and orange arrows represent \(\sqrt{\beta}\,\alpha_-\)
and \(\sqrt{1-\beta}\,\alpha_+\). The dashed arrow gives their sum,
and the horizontal dashed line marks the positive real axis. The first
sum is the amplitude at \((9,3)\). The last pair is offset vertically
to show cancellation.}\label{fig:interference}
\end{minipage}\par

\subhead{Exit}
Only block \((7,4)\) gives nontrivial exit phases. At \((6,4)\) and
\((8,4)\), respectively, the amplitudes are
\[
 F^{74}
 \begin{pmatrix}\sqrt{12/165}\\[2pt]
  \frac{-2+\sqrt5\,\ii}{3}\sqrt{28/165}\end{pmatrix}
 =
 \begin{pmatrix}
  \frac{5-\sqrt5\,\ii}{\sqrt{30}}\sqrt{28/165}\\[2pt]
  \frac{-5+7\sqrt5\,\ii}{3\sqrt{30}}\sqrt{12/165}
 \end{pmatrix}.
\]
The other three occupied exit nodes have positive real amplitudes.
The left labels \(4,6,6,8,8\) require \(2,1,1,0,0\) singlet pairs.
We load the left factors, apply one clean eight-qubit inversion and
unload. By Eq.~\eqref{eq:load} this supplies \(D_{L}(U^{\dagger})\)
on each left factor. Together with the right action it gives
\[
 \big(D_{L}(U^{\dagger})\otimes D_{R}(U^{\dagger})\big)A_{10}^{L,R}
     =A_{10}^{L,R}D_{10}(U^{\dagger}).
\]
Undoing \(\mathcal E_{\mathcal F}(I)\), including its known exit phases,
clears the ancillas and leaves \(D_{10}(U^{\dagger})\). This sector uses
\(q_4+2+q_8\) queries.

For \(a=0,2,4,6,8\), append \((8-a)/2\) singlet pairs to \(V_a\)
and share one eight-qubit inversion. Since \(q_4\) is even, we group
the remaining \(q_4+2\) slots into pairs. For each pair, prepare a
singlet, query its two qubits in succession and undo the preparation. All sectors preserve Schur multiplicities
and return the ancillas to zero with phase \(+1\). The inverse Schur
transform completes the inversion.

With \(q_4=14\) and \(q_8=26\) from Appendix~\ref{sec:collective},
the two branches in this example share \(14+2+26=42\) query slots.
Since \(n=10\) falls below the threshold in Eq.~\eqref{eq:threshold},
the algorithm uses the base circuit directly, with
\(q_{10}=3\cdot10+2=32\).

\begingroup
\phantomsection

\endgroup